\documentclass[11pt]{article}
\usepackage{jheppub}
\usepackage[T1]{fontenc}
\usepackage{amsmath,amssymb,mathtools,mathrsfs,bm}
\usepackage{booktabs,microtype}
\usepackage{tikz}
\usetikzlibrary{arrows.meta}
\definecolor{momentumone}{RGB}{0,113,128}
\definecolor{momentumtwo}{RGB}{173,48,65}
\definecolor{momentumthree}{RGB}{56,71,90}
\numberwithin{equation}{section}
\hypersetup{bookmarksdepth=3}
\newcommand{\ii}{\mathrm{i}}
\newcommand{\dd}{\mathrm{d}}
\newcommand{\vol}{\operatorname{vol}}
\newcommand{\tj}[6]{\begin{pmatrix}#1&#2&#3\\#4&#5&#6\end{pmatrix}}
\newcommand{\sj}[6]{\left\{\begin{matrix}#1&#2&#3\\#4&#5&#6\end{matrix}\right\}}

\newcommand{\cc}{\eta_{\mathrm{cc}}}
\let\fulltableofcontents\tableofcontents
\renewcommand{\tableofcontents}{\begingroup\small\fulltableofcontents\endgroup}
\renewcommand{\afterTocSpace}{\smallskip}
\renewcommand{\afterTocRuleSpace}{\bigskip\bigskip\clearpage}
\makeatletter
\gdef\@fpheader{}
\makeatother

\title{Four-Gluon Amplitudes in Global de Sitter Spacetime}
\author[a,b]{Tomasz R. Taylor}
\author[c]{\hskip -1mm, Bin Zhu}
\affiliation[a]{Department of Physics, Northeastern University, Boston, MA 02115, USA}
\affiliation[b]{Faculty of Physics, University of Warsaw, ul. Pasteura 5, 02-093 Warsaw, Poland}
\affiliation[c]{School of Physics, Nankai University, Weijin Road 94, Tianjin 300071, P.R. China}
\emailAdd{taylor@neu.edu}
\emailAdd{bzhu@nankai.edu.cn}

\abstract{%
We study four-gluon scattering processes in Yang-Mills theory in global de Sitter spacetime, with the gluon states in the Hilbert space of de Sitter symmetry group representations. At the tree level, the scattering amplitudes obey similar selection rules and conservation laws as their counterparts in  Minkowski spacetime. All nonvanishing amplitudes describe the processes with MHV helicity configurations. They are functions of integer (or half-integer) quantum numbers and are finite for all values allowed by the selection rules. The MHV amplitudes have a simple form, similar to the conformal block decomposition of four-point functions in conformal field theory. We show that in the flat limit of infinite de Sitter radius, they reproduce standard MHV amplitudes.}

\begin{document}
\maketitle
\section{Introduction and summary}
In this work, we study four-gluon scattering amplitudes in global, $SO(1,4)$-symmetric de Sitter spacetime. 
With the Hilbert space  decomposed as the sum of $SU(2)\times SU(2)'$
representations, one-gluon states populate the ``discrete series'' representations with helicities $\lambda=\pm 1$~\cite{Dixmier:1961fbm,RiosFukelman:2023klo,Lindsay:2025chz,Penedones:2023Hilbert}, in  the following angular momentum states  of $SU(2)\times SU(2)'$:
\begin{equation*}
 \Big|j=\frac{k-1-\lambda}{2},\nu\Big\rangle \,\Big|
j'=\frac{k-1+\lambda}{2}, \nu'\Big\rangle\ ,
\end{equation*}
with integer $k>1$. Here, $\nu$ and $\nu'$ are the standard ``magnetic'' quantum numbers. 

In a series of papers~\cite{Taylor:2024vdc,Taylor:2025deepIR,Taylor:2026ase}, we developed a formalism for computing the scattering amplitudes in global de Sitter spacetime. It is based on the perturbative expansion of the generalized Dyson's formula. We have recently applied it to three-gluon amplitudes and obtained  simple expressions involving $SU(2)\times SU(2)'$-invariant $3j$ symbols (Clebsch-Gordan coefficients). Although these amplitudes vanish due to the constraints imposed by de Sitter invariance on gluon quantum numbers, they will become the ``seeds'' of four-gluon amplitudes discussed in this paper.

At the very beginning, we admit that our computations are very tedious and complicated. They lead, however, to simple expressions and conclusions. For that reason, we decided to state our main result already here, in the introduction, and then explain how the paper is organized. As in the flat spacetime, Yang-Mills amplitudes contain gauge group factors and can be expressed in terms of the ``partial'' amplitudes \cite{Taylor:2017sph} associated to arbitrarily chosen basis of (Chan-Paton) group factors. We find that all  $12\to 34$ amplitudes obey the universal conservation law $k_1+k_2=k_3+k_4$. For the partial amplitude with the same helicity $\lambda=1$ of two incoming and two outgoing gluons (i.e.\ the MHV configuration), associated to the canonical Chan-Paton factor, we obtain
\begin{equation}
 \begin{aligned}
 A(1234)={}&\frac{g^2 k_1k_2k_3k_4}{2\pi|k_1-k_4|}
 \sum_{J=J_0}^{s-1-\lambda}\sum_{J'=J_0}^{s-1+\lambda}
 (2J+1)(2J'+1)\\
 &\quad\times
 \tj{j_1}{j_2}{J}{\nu_1}{\nu_2}{-M}
 \tj{j_1'}{j_2'}{J'}{\nu_1'}{\nu_2'}{-N}\sqrt{\frac{\mathsf w_{J_<}}{\mathsf w_{J_>}}}\tj{j_3}{j_4}{J}{-\nu_3}{-\nu_4}{M}
 \tj{j_3'}{j_4'}{J'}{-\nu_3'}{-\nu_4'}{N},
 \end{aligned}
 \label{i1}
\end{equation}
where the sum extends over all $J$ and $J'$ allowed by the angular momentum conservation law, with
\begin{equation}
     J_<:=\min(J,J'),\quad J_>:=\max(J,J'),\quad J_0={{\rm max}[|k_1-k_2|,|k_3-k_4|]\over 2}\ .
\end{equation}
and
\begin{equation}
 \mathsf w_J=(J-J_0+1)_{|k_1-k_4|}
              (J+J_0-|k_1-k_4|+1)_{|k_1-k_4|},\end{equation}
where $(\cdots)_n$ denotes the Pochhammer symbol. Furthermore, $s=(k_1+k_2)/2=(k_3+k_4)/2$.\footnote{Eq.(\ref{i1}) holds for $k_1\neq k_4$. For $k_1=k_4$, an even simpler formula is written in section 4.}

The amplitude (\ref{i1}) bears a striking resemblance to the conformal block decomposition of the four-point functions in CFT~\cite{Dolan:2003hv}, with $(J,J')$ labelling the kernels connecting initial and final states.
This simple expression is our main result and  central point of this paper.

The paper is organized as follows. In section 2, we summarize Yang-Mills theory in global de Sitter spacetime. We describe the properties of harmonic forms which determine the gluon wavefunctions in Coulomb gauge. In section 3, we construct the gauge field propagators. In addition to the transverse mode propagator, in order to reproduce the Coulomb interactions of nonabelian sources, we introduce an instantaneous propagator of the temporal component. In section 4, we use the perturbative expansion of Dyson's scattering operator to construct four-gluon amplitudes. They receive contributions from the three-point vertices connected by the transverse and instantaneous propagators and from the four-gluon contact terms. We show that the sum of ``signed'' frequencies $\omega=\epsilon k$, where $\epsilon =\pm 1$ for incoming/outgoing particles, must be zero. This constraint is the de Sitter version of the energy conservation law in flat spacetime, although we do not expect it to hold beyond the tree approximation because it is due to the conformal invariance of classical Yang-Mills theory. It excludes the processes with four incoming or outgoing gluons, and when supplemented by a group-theoretical argument, it also excludes the processes with only one incoming or outgoing particle. We show that all nonvanishing amplitudes describe $12\to 34$ processes with MHV helicity configurations. In section 5, we express de Sitter MHV amplitudes in terms of $SU(2)\times SU(2)'$ invariants and obtain compact expressions, including Eq.(\ref{i1}). We show that they satisfy Kleiss-Kuijf and BCJ-like relations. This section is very technical and can be omitted in the first reading. In section 6, we describe the general framework for studying the flat limit of de Sitter scattering amplitudes, by introducing normal coordinates and considering high frequency wavepackets with spatial supports much smaller than the de Sitter radius. In section 7, we study the flat limit of three-gluon amplitudes and connect them to the flat MHV amplitudes with complexified momenta. In section 8, we show that in the flat limit,  the amplitude (\ref{i1}) reproduces the well-known four-gluon MHV amplitude. In section 9, we outline the motivation that led us to the present work and explain how de Sitter Yang-Mills theory avoids the infrared problems encountered in flat spacetime.  The paper contains three appendices. While appendices A and C are devoted to technical details, appendix B explains how the Ward identities of de Sitter boost symmetries are satisfied by the scattering amplitudes.

\section{Basics of Yang--Mills in global de Sitter}
\label{sec:basics}

In global conformal time, de Sitter spacetime of radius $\ell$ has metric
\begin{equation}
 \dd s^2=\frac{\ell^2}{\cos^2t}
  \left(-\dd t^2+\dd\Omega_3^2\right),
 \qquad -\frac\pi2<t<\frac\pi2.
 \label{eq:metric}
\end{equation}
We focus on tree-level Yang--Mills theory, which is conformally invariant.
This means that the amplitudes that follow from the prescription in \cite{Taylor:2024vdc,Taylor:2026ase} are equivalent to those on the unit Einstein cylinder.
In Hopf coordinates $x=(\chi,\theta,\varphi)$ on the three-sphere~\cite{Lehoucq:2002E},
\begin{equation}
 \begin{gathered}
 \dd\widehat s^2=-\dd t^2+\dd\Omega_3^2,
 \qquad
 \dd\Omega_3^2=\dd\chi^2+\cos^2\chi\,\dd\theta^2
                         +\sin^2\chi\,\dd\varphi^2,\\
 0\le\chi\le\pi/2,\qquad 0\le\theta,\varphi \le 2\pi,
 \qquad
 \dd V=\sin\chi\cos\chi\,\dd\chi\,\dd\theta\,\dd\varphi,
 \qquad V_{S^3}:=\vol(S^3)=2\pi^2.
 \label{eq:hopf}
 \end{gathered}
\end{equation}
The Yang--Mills action is given by
\begin{equation}
 \begin{gathered}
 S_{\rm YM}=-\frac14\int\dd t\,\dd V\,
                F^a_{\mu\nu}F^{a\mu\nu},
 \qquad
 F^a_{\mu\nu}=2\nabla_{[\mu}A^a_{\nu]}
                  +g f^{abc}A^b_\mu A^c_\nu,\\
 [T^a,T^b]=\ii f^{abc}T^c,
 \qquad \operatorname{tr}(T^aT^b)=\frac12\delta^{ab}.
 \label{eq:action}
 \end{gathered}
\end{equation}
We impose Coulomb gauge, $\nabla^iA_i^a=0$.
For the external modes, we impose an additional constraint $A_0^a=0$.

In this gauge, the external gluon wavefunctions are specified by the coexact one-forms $E^\lambda_{klm}$ of ref.~\cite{Taylor:2026ase}, given explicitly in appendix~\ref{app:harmonics}.
They obey the following curl, norm and conjugation conventions:
\begin{equation}
 \begin{gathered}
 \delta E^\lambda_{klm}=0,\qquad
 *\dd E^\lambda_{klm}=\lambda k E^\lambda_{klm},
 \qquad k\ge2,\quad \lambda=\pm1,\\
 \int_{S^3}(E^\lambda_{klm})^*\wedge *E^{\lambda'}_{k'l'm'}
 =k\,\delta_{kk'}\delta_{\lambda\lambda'}\delta_{ll'}\delta_{mm'},
 \qquad
 (E^\lambda_{klm})^*=(-1)^mE^\lambda_{k,-l,-m}.
 \label{eq:modes}
 \end{gathered}
\end{equation}
Here $*$ is the spatial Hodge star and $\delta$ is the adjoint of $\dd$.
The helicity $\lambda=\pm1$ of the vector harmonic is the sign of its curl eigenvalue on $S^3$.
The modes form representations of $SU(2)\times SU(2)'$, with the labels
\begin{equation}
 j=\frac{k-1-\lambda}{2},\qquad
 j'=\frac{k-1+\lambda}{2},\qquad
 \nu=\frac{l+m}{2},\qquad \nu'=\frac{l-m}{2}.
 \label{eq:spins}
\end{equation}
The two helicity sectors belong to the massless spin-one de Sitter representations of refs.~\cite{Dixmier:1961fbm,RiosFukelman:2023klo,Lindsay:2025chz,Penedones:2023Hilbert}.
For each external gluon $i$, the wavefunction factorizes as
\begin{equation}
 \begin{gathered}
 A_i(t,x)=e^{-\ii\omega_it}\mathcal E_i(x),\qquad
 \mathcal E_i=
 \begin{cases}
 E^{\lambda_i}_{k_il_im_i},&\epsilon_i=+1,\\
 (E^{\lambda_i}_{k_il_im_i})^*,&\epsilon_i=-1,
 \end{cases}\\
 \omega_i=\epsilon_i k_i,\qquad
 \epsilon_i=+1\ \text{incoming},\quad
 \epsilon_i=-1\ \text{outgoing}.
 \label{eq:external}
 \end{gathered}
\end{equation}
We call $\omega_i=\epsilon_i k_i$ the signed frequency of leg $i$.

Let $\mathcal M_n$ denote the full $n$-gluon amplitude for the external waves in \eqref{eq:external}.
Following ref.~\cite{Taylor:2017sph}, we write $\mathcal M_n$ in terms of the color-ordered amplitudes $A$ as
\begin{equation}
 \mathcal M_n
 =2^{n/2}\sum_{\sigma\in S_{n-1}}
  \operatorname{tr}\!\left(
   T^{a_1}T^{a_{\sigma(2)}}\cdots T^{a_{\sigma(n)}}\right)
  A(1,\sigma(2),\ldots,\sigma(n)).
 \label{eq:joint-trace-decomposition}
\end{equation}
The sum permutes legs $2,\ldots,n$ with leg $1$ fixed, and $A$ includes the factor $g^{n-2}$.
The group generators are normalized as in \eqref{eq:action}.

In \cite{Taylor:2026ase}, we computed the three-point gluon amplitudes in all possible helicity configurations.
The amplitudes are expressed in terms of the following spatial cubic intertwiner and time integrand:
\begin{equation}
 \begin{aligned}
 I_{123}&=\int_{S^3}\mathcal E_1\wedge\mathcal E_2\wedge\mathcal E_3,\\
 V_3(t)&=-\ii g f^{a_1a_2a_3}
    (\lambda_1k_1+\lambda_2k_2+\lambda_3k_3)
    I_{123}e^{-\ii(\omega_1+\omega_2+\omega_3)t}.
 \label{eq:cubic}
 \end{aligned}
\end{equation}
The overlap $I_{123}$ is given in \eqref{eq:vector-overlap} as a product of two Wigner $3j$ symbols.
For three legs $i,j,\alpha$, the triangle rules for the $SU(2)$ and $SU(2)'$ spins in \eqref{eq:spins} imply the necessary bound
\begin{equation}
    |k_i-k_j|+1\le k_\alpha\le k_i+k_j-1 \, . \label{eq:triinequi}
\end{equation}
This bound excludes zero total signed frequency, which would require one level to equal the sum of the other two.
The three spins in each $3j$ symbol must sum to an integer, so $k_i+k_j+k_\alpha$ and hence the total signed frequency are even.
Integrating the cubic vertex from past to future infinity therefore gives
\begin{equation}
 \ii\mathcal M_3=\int_{-\pi/2}^{\pi/2}V_3(t)\,\dd t=0
 \quad\text{on the physical constraints}.
 \label{eq:three-zero}
\end{equation}
Although three-point amplitudes vanish, four-point exchange sews two nonzero time integrands and can produce nonzero four-point amplitudes, as we will see below.

\section{Propagators}
\label{sec:propagator}

To derive the propagators used in the four-point calculation, we expand the Yang--Mills action to quadratic order.

In Coulomb gauge we write the gauge potential as $A=A_0\,\dd t+A_i^{\rm T}\,\dd x^i$. 
Here $A_i^{\rm T}$ is the transverse spatial field, satisfying $\nabla^i A_i^{\rm T}=0$, and $A_0$ is the temporal component, a scalar on $S^3$.
We set $A_0=0$ for the external waves in section~\ref{sec:basics} and retain it in the action here.

We write the scalar Laplacian and the Hodge Laplacian on spatial one-forms as
\begin{equation}
 \begin{gathered}
 \Delta_0=\nabla^i\nabla_i,\qquad
 \Delta_{\rm H}=\delta\dd+\dd\delta,\\
 (\Delta_{\rm H}A)_i=-\nabla^j\nabla_j A_i+2A_i.
 \end{gathered}
 \label{eq:spatial-laplacians}
\end{equation}
We denote the metric on the unit three-sphere by $\gamma_{ij}$.
The curvature term $2A_i$ follows from $R_{ij}=2\gamma_{ij}$.
After some integrations by parts, the quadratic part from the Yang-Mills action is given by
\begin{equation}
 S_2=\frac12\sum_a\int\dd t\,\dd V\,
 \left[\dot A_i^{a\,\mathrm{T}}\dot A^{a\,\mathrm{T}\,i}
       -A^{a\,\mathrm{T}\,i}\bigl(\Delta_{\rm H}A^{a\,\mathrm{T}}\bigr)_i
       +A_0^a(-\Delta_0)A_0^a\right].
 \label{eq:quadratic}
\end{equation}
The transverse field has a kinetic term.
The temporal component enters $S_2$ only through spatial derivatives.

We expand the transverse field in the vector harmonics of \eqref{eq:modes}.
To simplify the notation, we write
\begin{equation}
 \alpha=(\lambda_\alpha,k_\alpha,l_\alpha,m_\alpha),\qquad
 E_\alpha:=E^{\lambda_\alpha}_{k_\alpha l_\alpha m_\alpha},
 \label{eq:internal-vector-labels}
\end{equation}
with $E_{\alpha i}$ its $i$th coordinate component.
The transverse field has the mode expansion
\begin{equation}
 A_i^{a\,\rm T}(t,x)=\sum_\alpha
 \frac{1}{\sqrt2\,k_\alpha}
 \left[a_\alpha^aE_{\alpha i}(x)e^{-\ii k_\alpha t}
       +a_\alpha^{a\dagger}E^*_{\alpha i}(x)e^{\ii k_\alpha t}\right],
 \qquad [a_\alpha^a,a_\beta^{b\dagger}]
 =\delta^{ab}\delta_{\alpha\beta}, 
 \label{eq:field-expansion}
\end{equation}
where the sum $\sum_\alpha$ runs over $\lambda_\alpha=\pm1$, $k_\alpha=2,3,\ldots$ and the magnetic labels allowed by \eqref{eq:spins}.
Each canonically normalized external gluon contributes a factor $1/(\sqrt{2}\,k_i)$.

Taking the vacuum expectation value of the time-ordered field product in the cylinder vacuum gives the transverse propagator.
We denote its time-dependent factor for a harmonic of frequency $k$ by $D_k(t,t')$:
\begin{equation}
 \begin{aligned}
 G_{ij}^{ab,\rm T}(t,x;t',x')
 &=\delta^{ab}\sum_\alpha E_{\alpha i}(x)
                     E^*_{\alpha j}(x')D_{k_\alpha}(t,t'),\\
 D_k(t,t')&=\lim_{\varepsilon\to0^+}
 \int_{-\infty}^{\infty}\frac{\dd\omega}{2\pi}
 \frac{\ii e^{-\ii\omega(t-t')}}
      {k(\omega^2-k^2+\ii\varepsilon)}
 =\frac{e^{-\ii k|t-t'|}}{2k^2}.
 \label{eq:transverse-propagator}
 \end{aligned}
\end{equation}
$D_k$ satisfies the following Green's function equation:
\begin{equation}
    (\partial_t^2+k^2)D_k(t,t')=-\frac{\ii}{k}\delta(t-t').
\end{equation}
The harmonic sum resolves the identity on transverse fields:
\begin{equation}
 \delta_i^{{\rm T}\,j}(x,x')
 =\sum_\alpha\frac{E_{\alpha i}(x)E_\alpha^{*j}(x')}{k_\alpha}.
 \label{eq:transverse-check}
\end{equation}

Next, we turn to the instantaneous part.
It comes from the fact that gluons carry color and generate a bilinear color density $\rho^a$ that sources the temporal field.
To see this, we write down the quadratic action of $A_0$ and the cubic coupling to two transverse gluons:
\begin{equation}
 \begin{gathered}
 L[A_0]=\frac12\int\dd V\,A_0^a(-\Delta_0)A_0^a
       +g\int\dd V\,A_0^a\rho^a+\cdots,\\
 \rho^a=f^{abc}A_i^{b\,\rm T}\dot A^{c\,\rm T i},\qquad
 Q^a(t):=\int_{S^3}\rho^a(t,x)\,\dd V.
 \label{eq:coulomb-action}
 \end{gathered}
\end{equation}
At the displayed order, varying $A_0$ gives the spatial Poisson equation with source $-g\rho^a$:
\begin{equation}
 (-\Delta_0)A_0^a(t,x)=-g\rho^a(t,x).
 \label{eq:temporal-poisson}
\end{equation}
We need to solve this equation on $S^3$ at each time.
Since $S^3$ has no boundary, the spatial integral of a Laplacian vanishes.
Integrating \eqref{eq:temporal-poisson} therefore gives
\begin{equation}
 0=\int_{S^3}(-\Delta_0)A_0^a\,\dd V
   =-g\int_{S^3}\rho^a\,\dd V=-gQ^a.
 \label{eq:global-gauss-compatibility}
\end{equation}
This is the global Gauss constraint: the Poisson source on $S^3$ must have zero spatial average.

To identify the mode that enforces the global Gauss constraint $Q^a(t)=0$, we split $A_0^a$ into its spatial average and a field with zero spatial average.
\begin{equation}
 \begin{gathered}
 c^a(t):=\frac1{V_{S^3}}\int_{S^3}A_0^a(t,x)\,\dd V,\qquad
 A_0^a(t,x)=c^a(t)+A_{0,\perp}^a(t,x),\\
 \int_{S^3}A_{0,\perp}^a(t,x)\,\dd V=0.
 \label{eq:global-variable}
 \end{gathered}
\end{equation}
Here $\perp$ means orthogonal to the constant scalar harmonic $Y_{000}$.
The constant field enters \eqref{eq:coulomb-action} through $gc^aQ^a$.
Varying $c^a$ imposes the global constraint \eqref{eq:global-gauss-compatibility} on physical states.
We evaluate amplitudes with explicit external color indices at $c=0$, while we keep $c$ generic during the boost variation in appendix~\ref{app:boost-source}.

To solve for $A_{0,\perp}^a$, we define the spatial-average operator by
\begin{equation}
 P_0f:=\frac1{V_{S^3}}\int_{S^3}f\,\dd V.
 \label{eq:spatial-average-projector}
\end{equation}
Applying $1-P_0$ to \eqref{eq:temporal-poisson} gives the equation for the zero-average field:
\begin{equation}
 (-\Delta_0)A_{0,\perp}^a=-g(1-P_0)\rho^a
 =-g\left(\rho^a-\frac{Q^a}{V_{S^3}}\right).
 \label{eq:temporal-gauss}
\end{equation}
To solve \eqref{eq:temporal-gauss}, we expand in the orthonormal scalar harmonics $Y_\zeta$ of appendix~\ref{app:scalar}, with $\zeta=(p_\zeta,l_\zeta,m_\zeta)$. We have
\begin{equation}
 \begin{aligned}
 G_0(x,x')
 &=\sum_{\zeta:\,p_\zeta>0}
       \frac{Y_\zeta(x)Y_\zeta^*(x')}{\kappa_\zeta},
 &\kappa_\zeta&=p_\zeta(p_\zeta+2),\\
 -\Delta_0G_0(x,x')
 &=\delta_{S^3}(x,x')-\frac1{V_{S^3}},
 &P_0G_0&=0.
 \label{eq:scalar-green}
 \end{aligned}
\end{equation}
Having solved for the Green's function, we find that the zero-average field can be written as
\begin{equation}
    A_{0,\perp}^a(t,x)
 =-g\int_{S^3}\dd V'\,G_0(x,x')\rho^a(t,x')+O(g^2).
\end{equation}
Completing the square in \eqref{eq:coulomb-action} gives the quartic Coulomb action
\begin{equation}
 \begin{aligned}
 S_{4{\rm C}}&=\int_{-\pi/2}^{\pi/2}\dd t\,L_{\rm C}(t)\\
 &=-\frac{g^2}{2}\int_{-\pi/2}^{\pi/2}\dd t
   \int_{S^3}\dd V\int_{S^3}\dd V'\,
   \rho^a(t,x)G_0(x,x')\rho^a(t,x').
 \end{aligned}
 \label{eq:coulomb-elimination}
\end{equation}
The temporal field is sourced at order $g$.
Substituting it back into the action gives a quartic gluon interaction at order $g^2$.

Joining two $gA_0^a\rho^a$ vertices with the temporal propagator reproduces the Coulomb interaction in \eqref{eq:coulomb-elimination}.
In the quadratic action \eqref{eq:quadratic}, the operator for $A_0^a$ is $-\Delta_0$.
Its inverse on fields of zero spatial average is the Green's function $G_0(x,x')$ in \eqref{eq:scalar-green}.
Since $-\Delta_0$ acts independently at each time and for each color, this spatial inverse is multiplied by $\delta(t-t')$ and $\delta^{ab}$.
Therefore, we obtain the instantaneous exchange
\begin{equation}
 G_{00}^{ab}(t,x;t',x')
 =\ii\delta^{ab}\delta(t-t')G_0(x,x'),
 \qquad G_{0i}=G_{i0}=0.
 \label{eq:g00}
\end{equation}
The quadratic action contains no coupling between $A_0$ and $A_i^{\rm T}$, so the mixed propagators vanish.

\section{Four-point amplitudes}
\label{sec:four-point}

Transverse exchange, instantaneous Coulomb exchange and the quartic vertex together contribute to the four-point gluon amplitudes.
In this section, we determine the allowed chirality assignments of four-point amplitudes and obtain the closed-form amplitudes below.

\subsection{Interaction vertices and spatial projections}
\label{sec:assembly}

We begin by expanding the Yang--Mills action \eqref{eq:action} to cubic and quartic order:
\begin{subequations}\label{eq:vertices}
\begin{align}
 S_3&=-\frac g2 f^{abc}\int\dd t\,\dd V\,
            (2\nabla_{[\mu}A^a_{\nu]})A^{b\mu}A^{c\nu},
 \label{eq:cubic-action}\\
 S_4&=-\frac{g^2}{4}f^{abc}f^{ade}\int\dd t\,\dd V\,
                          A_\mu^bA_\nu^c A^{d\mu}A^{e\nu}.
 \label{eq:quartic-action}
\end{align}
\end{subequations}
For the four-point amplitudes, there are three contributions. 1) Two three-point vertices from (\ref{eq:cubic-action}) connected by a transverse propagator. 2) Two three-point vertices from (\ref{eq:cubic-action}) connected by an instantaneous propagator. 3) Contact diagrams from (\ref{eq:quartic-action}). We shall discuss their contributions individually.


To discuss the exchange diagrams, we denote a pairing by $ij|kl$, with external legs $i,j$ at one vertex and $k,l$ at the other. In this subsection, we focus on the spatial integrals. We will move to the time integrals later. For the spatial integrals, we need to use
the curl eigenvalue of leg $i$ and the sum of curl eigenvalues in the spatial cubic coupling 
\begin{equation}
 h_i=\lambda_i k_i,\qquad
 v_{ij|\alpha}=h_i+h_j+\lambda_\alpha k_\alpha.
 \label{eq:curl-vertex-eigenvalues}
\end{equation}
For transverse exchange through a vector harmonic $E_\alpha$, the spatial overlaps at the $ij$ and $kl$ vertices are
\begin{equation}
 I_{ij|\alpha}=\int_{S^3}\mathcal E_i\wedge\mathcal E_j\wedge E_\alpha^*,
 \qquad
 I_{\alpha|kl}=\int_{S^3}E_\alpha\wedge\mathcal E_k\wedge\mathcal E_l.
 \label{eq:pair-vector-overlaps}
\end{equation}
As we have shown in ref.~\cite{Taylor:2026ase}, the cubic vertex \eqref{eq:cubic}  gives the spatial factor $v_{ij|\alpha}I_{ij|\alpha}$ at the $ij$ vertex and $v_{kl|\alpha}I_{\alpha|kl}$ at the $kl$ vertex.

For instantaneous Coulomb exchange, the temporal field couples to the color density in \eqref{eq:coulomb-action}.
Projecting the two external pairs onto a scalar harmonic $Y_\zeta$ gives the overlaps
\begin{equation}
 S_{ij|\zeta}=\int_{S^3}Y_\zeta^*(\mathcal E_i\cdot\mathcal E_j)\,\dd V,
 \qquad
 S_{\zeta|kl}=\int_{S^3}Y_\zeta(\mathcal E_k\cdot\mathcal E_l)\,\dd V.
 \label{eq:pair-scalar-overlaps}
\end{equation}
The time derivative in the color density can act on either external gluon at each vertex.
The scalar overlaps enter as $(\omega_j-\omega_i)S_{ij|\zeta}$ at the $ij$ vertex and $(\omega_l-\omega_k)S_{\zeta|kl}$ at the $kl$ vertex.
Appendix~\ref{app:overlaps} expresses the vector overlaps in terms of Wigner $3j$ symbols and the scalar overlaps in terms of $3j$ and $6j$ symbols.

To combine the four-point contact vertex with exchange contributions, we express its spatial overlap in the same harmonic bases.
The contact term involves the bilinear one-form $B_{ij}$ on $S^3$.
One can easily show that its divergence is proportional to the scalar $H_{ij}$:
\begin{equation}
 B_{ij}=*(\mathcal E_i\wedge\mathcal E_j),\qquad
 H_{ij}=\mathcal E_i\cdot\mathcal E_j,
 \qquad \nabla\cdot B_{ij}=(h_i-h_j)H_{ij}.
 \label{eq:pair-fields}
\end{equation}
Although each external mode is transverse, $B_{ij}$ generally has both a transverse part and a gradient part.
These are its coexact and exact components in the Hodge decomposition on $S^3$.
Using the norms in \eqref{eq:modes} and \eqref{eq:scalar-normalization}, we obtain
\begin{equation}
 B_{ij}=\sum_\alpha\frac{I_{ij|\alpha}}{k_\alpha}E_\alpha
        -\sum_{\zeta:\,p_\zeta>0}
          \frac{h_i-h_j}{\kappa_\zeta}S_{ij|\zeta}\,\dd Y_\zeta.
 \label{eq:hodge-pair}
\end{equation}
The transverse and gradient parts are orthogonal under the spatial integral.
The contact overlap therefore splits into two sums:
\begin{equation}
 \int_{S^3}B_{ij}\cdot B_{kl}\,\dd V
 =\sum_\alpha\frac{I_{ij|\alpha}I_{\alpha|kl}}{k_\alpha}
  +\sum_{\zeta:\,p_\zeta>0}
   \frac{(h_i-h_j)(h_k-h_l)}{\kappa_\zeta}
                   S_{ij|\zeta}S_{\zeta|kl}.
 \label{eq:contact-split}
\end{equation}
The spatial overlaps also restrict the allowed magnetic labels.
For each outgoing gluon, the conjugation rule in \eqref{eq:modes} gives a phase $(-1)^{m_i}$ and reverses both magnetic labels in \eqref{eq:spins} while preserving helicity.
The total phase and the magnetic labels entering the overlaps are therefore
\begin{equation}
 \cc=\prod_{i:\epsilon_i=-1}(-1)^{m_i},\qquad
 \mu_i=\epsilon_i\nu_i,\qquad
 \mu_i'=\epsilon_i\nu_i'.
 \label{eq:outgoing}
\end{equation}
The $\theta$ and $\varphi$ integrals impose magnetic conservation in the two $SU(2)$ factors,
\begin{equation}
 \sum_i\mu_i=0,\qquad \sum_i\mu_i'=0.
 \label{eq:magnetic-selection}
\end{equation}
The two vertices must also satisfy the triangle inequalities for the intermediate spins.
These restrictions make the harmonic sums finite and determine which terms enter the time integrations.

\subsection{Time integrations and frequency support}
\label{sec:time-integration}

We next perform the time integrations.
For the pairing $ij|kl$, we write the signed frequencies at the two vertices and their sum as
\begin{equation}
 \begin{gathered}
 \Omega_L:=\Omega_{ij}=\omega_i+\omega_j,\qquad
 \Omega_R:=\Omega_{kl}=\omega_k+\omega_l,\\
 K:=\Omega_L+\Omega_R=\sum_{r=1}^4\omega_r.
 \end{gathered}
 \label{eq:channel-frequencies}
\end{equation}
The external phases at the two vertices are $e^{-\ii\Omega_Lt}$ and $e^{-\ii\Omega_Rt'}$.
The transverse propagator $D_k(t,t')$ in \eqref{eq:transverse-propagator} already includes time ordering.
The corresponding time integral is
\begin{equation}
 \begin{aligned}
 \mathcal J_k(\Omega_L,\Omega_R)
 &=\int_{-\pi/2}^{\pi/2}\dd t\int_{-\pi/2}^{\pi/2}\dd t'\,
             e^{-\ii\Omega_Lt}D_k(t,t')e^{-\ii\Omega_Rt'}.
 \label{eq:time-definitions}
 \end{aligned}
\end{equation}
The contact diagram contains the time integral:
\begin{equation}
     T(K)=\int_{-\pi/2}^{\pi/2}e^{-\ii Kt}\,\dd t
       =\frac{2\sin(\pi K/2)}{K},\qquad T(0)=\pi. \label{eq:T(K)}
\end{equation}
Finally, the instantaneous propagator \eqref{eq:g00} sets its two vertex times equal and gives the same factor $T(K)$ as the contact vertex:
\begin{equation}
 \int_{-\pi/2}^{\pi/2}\dd t\int_{-\pi/2}^{\pi/2}\dd t'\,
 e^{-\ii\Omega_Lt}\delta(t-t')e^{-\ii\Omega_Rt'}=T(K).
 \label{eq:instantaneous-time-integral}
\end{equation}

The spatial selection rules constrain the frequencies in these integrals.
A nonzero vector overlap requires $k_i+k_j+k_\alpha\in2\mathbb Z$, while a nonzero scalar overlap requires $k_i+k_j+p_\zeta\in2\mathbb Z$ by \eqref{eq:scalar-overlap}.
They imply that $K$ has to be an even integer.
For nonzero even $K$, \eqref{eq:T(K)} gives $T(K)=0$.
Thus both contact and instantaneous exchange vanish in this case.

It remains to evaluate transverse exchange.
We split the double integral into the regions $t>t'$ and $t<t'$ and use \eqref{eq:transverse-propagator} in each region.
For $\Omega_R\ne k$, integrating over the first region gives
\begin{equation}
 \begin{aligned}
 \mathcal J_k^{>}(\Omega_L,\Omega_R)
 &=\frac1{2k^2}\int_{-\pi/2}^{\pi/2}\dd t\,e^{-\ii(\Omega_L+k)t}
       \int_{-\pi/2}^{t}\dd t'\,e^{-\ii(\Omega_R-k)t'}\\
 &=\frac{T(K)-e^{\ii(\Omega_R-k)\pi/2}T(\Omega_L+k)}
              {-2\ii k^2(\Omega_R-k)}.
 \end{aligned}
 \label{eq:time-ordered-region}
\end{equation}
Exchanging the two vertex times gives the other region, so
\begin{equation}
 \mathcal J_k(\Omega_L,\Omega_R)
 =\mathcal J_k^{>}(\Omega_L,\Omega_R)
  +\mathcal J_k^{>}(\Omega_R,\Omega_L).
 \label{eq:time-ordered-sum}
\end{equation}
When a denominator vanishes, we take the limit before imposing the integer frequencies.
At the allowed integer levels, the vector-overlap parity rule gives $k+\Omega_L,k+\Omega_R\in2\mathbb Z$.
We denote $\mathcal J_k$ evaluated at these levels by $\mathcal J_k^{\rm phys}$.
The result is
\begin{equation}
 \mathcal J_k^{\rm phys}(\Omega_L,\Omega_R)=
 \begin{cases}
 -\dfrac{\ii\pi}{k(k^2-\Omega_L^2)},&K=0,\ |\Omega_L|\ne k,\\[5pt]
 \dfrac{\pi^2}{4k^2}-\dfrac{\ii\pi}{4k^3},&K=0,\ |\Omega_L|=k,\\[6pt]
 \dfrac{\ii\pi(-1)^{K/2}}{2k^2K}
 \left[\operatorname{sgn}(\Omega_L)\delta_{k,|\Omega_L|}
       +\operatorname{sgn}(\Omega_R)\delta_{k,|\Omega_R|}\right],&K\ne0.
 \end{cases}
 \label{eq:time-kernel}
\end{equation}
The resonant case from the second line in (\ref{eq:time-kernel}) has  $K=0$, $|\Omega_L|=k$. For this case, one spatial cubic overlap vanishes by the triangle inequalities (\ref{eq:triinequi}).
So the resonant exchange gives zero after including the spatial overlaps.
The same argument applies to the last line of \eqref{eq:time-kernel} for $K\neq0$.
Together with the vanishing contact and instantaneous terms, we have
\begin{equation}
 \text{When} \quad K\ne0\quad\Longrightarrow\quad\mathcal M_4=0.
 \label{eq:frequency-selection}
\end{equation}
So only the first line of (\ref{eq:time-kernel}) enters the transverse exchange contribution.

\subsection{Complete channels and chirality selection}
\label{sec:selection}
\label{sec:integrated-channels}

For each pairing $ij|kl$, we group transverse exchange and instantaneous Coulomb exchange with the part of the quartic vertex that carries the same color factor.
We define $\mathcal F_{ij|kl}$ by writing their contribution to $\ii\mathcal M_4$ as $\ii f^{a_i a_j b}f^{b a_k a_l}\mathcal F_{ij|kl}$.
We call $\mathcal F_{ij|kl}$ the \emph{complete channel} for the pairing $ij|kl$.
The color factors for the pairings $12|34$, $13|24$ and $14|23$ are, respectively,
\begin{equation}
 \begin{gathered}
 c_s=f^{a_1a_2b}f^{ba_3a_4},\quad
 c_t=f^{a_1a_3b}f^{ba_2a_4},\quad
 c_u=f^{a_1a_4b}f^{ba_2a_3},\quad c_s-c_t+c_u=0.
 \label{eq:colors}
 \end{gathered}
\end{equation}
The Jacobi identity gives $c_u=c_t-c_s$, leaving two independent color factors~\cite{DelDuca:1999rs}.
By \eqref{eq:action}, $-2c_s=4\operatorname{tr}([T^{a_1},T^{a_2}][T^{a_3},T^{a_4}])$.
Exchanging legs $2$ and $3$ gives the corresponding trace for $-2c_t$.
Summing over the three pairings, expanding the commutators and matching the coefficients of the $1234$ and $1324$ traces to \eqref{eq:joint-trace-decomposition} gives
\begin{equation}
 \begin{aligned}
 \mathcal M_4&=c_s\mathcal F_{12|34}
             +c_t\mathcal F_{13|24}+c_u\mathcal F_{14|23}\\
             &=-2\bigl[c_sA(1,2,3,4)+c_tA(1,3,2,4)\bigr],\\
 A(1,2,3,4)&=-\tfrac12\bigl(\mathcal F_{12|34}-\mathcal F_{14|23}\bigr),\\
 A(1,3,2,4)&=-\tfrac12\bigl(\mathcal F_{13|24}+\mathcal F_{14|23}\bigr).
 \label{eq:ddm}
 \end{aligned}
\end{equation}

We now compute $\mathcal F_{ij|kl}$ for a general pairing.
Combining the three diagram contributions with the time integrals of section~\ref{sec:time-integration} gives
\begin{equation}
 \begin{aligned}
 \mathcal F_{ij|kl}={}&\ii g^2\sum_\alpha
 I_{ij|\alpha}I_{\alpha|kl}v_{ij|\alpha}v_{kl|\alpha}
 \mathcal J_{k_\alpha}(\Omega_{ij},\Omega_{kl})\\
 &+g^2T(K)\sum_{\zeta:\,p_\zeta>0}
 \frac{S_{ij|\zeta}S_{\zeta|kl}}{\kappa_\zeta}
 (\omega_j-\omega_i)(\omega_l-\omega_k)\\
 &-g^2T(K)\int_{S^3}B_{ij}\cdot B_{kl}\,\dd V.
 \end{aligned}
 \label{eq:channel-assembly}
\end{equation}
The three lines are the transverse, instantaneous and contact contributions, respectively.
The contact term contains both projections in \eqref{eq:contact-split}.

The frequency selection \eqref{eq:frequency-selection} allows us to use the constraint $K=0$.
On this support, $\Omega_{kl}=-\Omega_{ij}$.
Substituting $T(0)=\pi$, the nonresonant case of \eqref{eq:time-kernel}, and the contact decomposition gives
\begin{equation}
 \begin{aligned}
 \mathcal F_{ij|kl}={}&\pi g^2
 \sum_\alpha\frac{I_{ij|\alpha}I_{\alpha|kl}}{k_\alpha}
 \left[\frac{v_{ij|\alpha}v_{kl|\alpha}}
               {k_\alpha^2-\Omega_{ij}^2}-1\right]\\
 &+\pi g^2\sum_{\zeta:\,p_\zeta>0}
 \frac{S_{ij|\zeta}S_{\zeta|kl}}{\kappa_\zeta}
 \left[(\omega_j-\omega_i)(\omega_l-\omega_k)
                   -(h_i-h_j)(h_k-h_l)\right].
 \label{eq:complete-channel}
 \end{aligned}
\end{equation}
The first bracket combines transverse exchange with the transverse contact projection.
The second combines instantaneous exchange with the gradient contact projection.

Exchanging the two legs within a pair changes the sign of its vector overlap in \eqref{eq:complete-channel}.
The scalar overlap is symmetric under this exchange, and the frequency and curl differences for that pair change sign.
Therefore
\begin{equation}
 \mathcal F_{ji|kl}=-\mathcal F_{ij|kl},\qquad
 \mathcal F_{ij|lk}=-\mathcal F_{ij|kl},\qquad
 \mathcal F_{kl|ij}=\mathcal F_{ij|kl}.
 \label{eq:channel-permutations}
\end{equation}
In cyclic order $1234$ the second planar channel is $41|23$, and $\mathcal F_{41|23}=-\mathcal F_{14|23}$ explains the relative minus sign in \eqref{eq:ddm}.
The color factors transform with the same signs.
This guarantees that the full amplitude has the correct permutation symmetry.

Let us recall the tree-level gluon amplitudes in flat space.
The all-plus and single-minus helicity amplitudes vanish~\cite{Taylor:2017sph}.
The first nonzero tree-level amplitudes have MHV helicity configurations~\cite{Parke:1986gb}.
Here, we will see that the same structure appears in gluon amplitudes in global de Sitter spacetime.

First, we shall clarify what we mean by chirality in four-dimensional de Sitter.
For a single external gluon, write the wave in \eqref{eq:external} as $A=e^{-\ii\omega t}\mathcal E$.
Its linearized field strength is the two-form 
\begin{equation}
F:=\dd_4 A \, ,
\end{equation}
where $\dd_4$ is the spacetime exterior derivative.
The chirality $\sigma$ of $F$ depends on the helicity $\lambda$ and the incoming or outgoing sign $\epsilon$.
With orientation $\vol_4=\dd t\wedge\vol_{S^3}$, we fix the four-dimensional Hodge star by
\begin{equation}
 \star_4(\dd t\wedge E)=-*E,\qquad
 \star_4(*E)=\dd t\wedge E.
 \label{eq:spacetime-hodge-convention}
\end{equation}
Here $E$ is a spatial one-form.
Using the curl equation \eqref{eq:modes} with eigenvalue $h=\lambda k$, we obtain
\begin{equation}
 F=e^{-\ii\omega t}
       \left(-\ii\omega\dd t\wedge\mathcal E+h*\mathcal E\right),
 \qquad \star_4F=\ii\sigma F,\qquad
 \sigma=\epsilon\lambda.
 \label{eq:chirality}
\end{equation}
Two incoming and two outgoing legs with the same helicity therefore have two fields of each chirality, an MHV assignment.

When all $\sigma_i=\sigma$, we have $h_i=\sigma\omega_i$.
On the support $K=0$, this gives $h_i+h_j=\sigma\Omega_{ij}$ and $h_k+h_l=-\sigma\Omega_{ij}$.
Substitution into the two brackets of \eqref{eq:complete-channel} gives
\begin{equation}
 \begin{aligned}
 \frac{(\lambda_\alpha k_\alpha+\sigma\Omega_{ij})
       (\lambda_\alpha k_\alpha-\sigma\Omega_{ij})}
       {k_\alpha^2-\Omega_{ij}^2}-1&=0,\\
 (\omega_j-\omega_i)(\omega_l-\omega_k)
                      -(h_i-h_j)(h_k-h_l)&=0.
 \label{eq:equal-chirality}
 \end{aligned}
\end{equation}
Both brackets vanish, so each complete channel is zero for equal chirality.

For a single opposite chirality, we use the conformal-symmetry argument in appendix~\ref{app:single-opposite}.
In this sector, the amplitude obeys homogeneous conformal Ward identities and can connect only equivalent irreducible conformal representations.
The incoming and outgoing two-gluon states share no such representation, so
\begin{equation}
 A(1234)=A(1324)=0.
 \label{eq:one-minus}
\end{equation}
Equivalently, the complete channels satisfy $\mathcal F_{12|34}=\mathcal F_{14|23}=-\mathcal F_{13|24}$.
The one-in/three-out configuration is also excluded on $K=0$.
For the unique incoming leg $r$, energy conservation requires $k_r=\sum_{i\ne r}k_i$.
A rotational singlet requires $j_r\le\sum_{i\ne r}j_i$ and $j'_r\le\sum_{i\ne r}j'_i$.
Adding these inequalities and using $j_i+j'_i=k_i-1$ from \eqref{eq:spins} gives
\begin{equation}
 k_r-1\le\sum_{i\ne r}(k_i-1)=k_r-3,
 \label{eq:one-in-three-out-exclusion}
\end{equation}
which is impossible.
The same argument excludes three incoming and one outgoing leg, for either choice of helicity on each leg.
We therefore turn to the two-in/two-out MHV amplitudes.

\subsection{MHV amplitudes}
\label{sec:mhv}

The spacetime integrations in \eqref{eq:complete-channel} leave sums of $3j$ and $6j$ symbols, with coefficients given in appendix~\ref{app:harmonic-data}.
We now evaluate the internal harmonic sums and obtain closed expressions for the MHV amplitudes with common helicity.

As an example, we use the following two-in/two-out configuration $\epsilon=(+,+,-,-)$, with $K=0$.
Define the half-sum and half-differences
\begin{equation}
 s=\frac{k_1+k_2}{2}=\frac{k_3+k_4}{2},\qquad
 a=\frac{k_1-k_2}{2},\qquad b=\frac{k_3-k_4}{2}.
 \label{eq:mhv-parameters}
\end{equation}

The spatial sums in \eqref{eq:complete-channel} already organize the external states by angular momentum.
Each cubic overlap contains a product of two $3j$ symbols (appendix~\ref{app:overlaps}).
In the $12|34$ channel, contracting the internal magnetic labels joins the two vertices into a four-state singlet.
For one $SU(2)$ factor, legs 1 and 2 couple to spin $J$, while legs 3 and 4 couple to the same spin.
The primed factor gives an independent pair spin $J'$.

The ordered amplitudes combine different pairings in \eqref{eq:ddm}.
We express them in the same $12|34$ singlet basis.
We present the results here and give a detailed derivation in Section~\ref{sec:channel-derivation}.

Let $M=\mu_1+\mu_2$ and $N=\mu'_1+\mu'_2$.
We impose \eqref{eq:magnetic-selection}.
With the standard Clebsch--Gordan normalization~\cite{Varshalovich:1988}, the singlet for each $SU(2)$ factor and their product are
\begin{equation}
 \begin{aligned}
 \mathcal P_{12\mid34}^J(\boldsymbol j,\boldsymbol\mu)
 &=(-1)^{J-M+j_1-j_2+j_3-j_4}\sqrt{2J+1}
   \tj{j_1}{j_2}{J}{\mu_1}{\mu_2}{-M}
   \tj{j_3}{j_4}{J}{\mu_3}{\mu_4}{M},\\
 \mathcal T^{12\mid34}_{JJ'}
 &=\mathcal P_{12\mid34}^J(\boldsymbol j,\boldsymbol\mu)\,
   \mathcal P_{12\mid34}^{J'}(\boldsymbol j',\boldsymbol\mu').
 \label{eq:invariant}
 \end{aligned}
\end{equation}
Here $2J+1$ is the number of magnetic states in a spin-$J$ representation.
The pair-spin ranges are
\begin{equation}
 \begin{aligned}
 \max(|j_1-j_2|,|j_3-j_4|)&\le J\le
          \min(j_1+j_2,j_3+j_4),\\
 \max(|j'_1-j'_2|,|j'_3-j'_4|)&\le J'\le
          \min(j'_1+j'_2,j'_3+j'_4).
 \label{eq:invariant-ranges}
 \end{aligned}
\end{equation}
The tensors in \eqref{eq:invariant} give the part of the amplitudes fixed by symmetry.
This separation of symmetry-fixed angular dependence from dynamical coefficients is analogous to a conformal-block decomposition of a four-point correlator.
The dynamical parts are then given by the kernel coefficients, which we denote by $\mathcal K^{(1234)}_{JJ'}$ and $\mathcal K^{(1324)}_{JJ'}$,
\begin{equation}
 \begin{pmatrix}A(1234)\\A(1324)\end{pmatrix}
 =-\frac{g^2\cc k_1k_2k_3k_4}{2\pi}
   \sum_{J,J'}\mathcal T^{12\mid34}_{JJ'}
        \begin{pmatrix}\mathcal K^{(1234)}_{JJ'}(s;a,b)\\
                       \mathcal K^{(1324)}_{JJ'}(s;a,b)\end{pmatrix},
 \label{eq:ordered-kernels}
\end{equation}
where we have extracted a common normalization factor.
In the following subsections, we shall show the compact formulas for the kernel coefficients.

\subsubsection{Common helicity}
\label{sec:common}

First take $\lambda_i=\lambda=\pm1$.
The four-dimensional chiralities are $(\lambda,\lambda,-\lambda,-\lambda)$, and the general range \eqref{eq:invariant-ranges} becomes
\begin{equation}
 J_0:=\max(|a|,|b|),\qquad
 J_0\le J\le s-1-\lambda,\qquad
 J_0\le J'\le s-1+\lambda.
 \label{eq:common-ranges}
\end{equation}
We first evaluate $A(1234)$, the difference of channels with the factor $-1/2$ in \eqref{eq:ddm}.
In the chosen $12|34$ basis, the second channel must be expressed in terms of the same singlet tensors.
Its signed pair frequency is $\Omega_{14}=k_1-k_4$.
We also define $\Omega_{13}$, which enters the other color ordering.
\begin{equation}
 \begin{gathered}
 \Omega_{13}=a-b=k_1-k_3,\qquad
 \Omega_{14}=a+b=k_1-k_4 \, .
 \label{eq:transfer}
 \end{gathered}
\end{equation}
To shorten the notation, we denote the smaller and larger pair spins by $J_<$ and $J_>$:
\begin{equation}
     J_<:=\min(J,J'),\quad J_>:=\max(J,J').
\end{equation}

We first consider $k_1\ne k_4$, which corresponds to nonzero transfer.
Combining the two channels in $A(1234)$ and evaluating the internal harmonic sums gives the following closed expression for $\mathcal K^{(1234)}_{JJ'}$:
\begin{equation}
 \begin{aligned}
 \mathsf w_J&=(J-J_0+1)_{|\Omega_{14}|}
              (J+J_0-|\Omega_{14}|+1)_{|\Omega_{14}|},\\
 (x)_n&=\prod_{r=0}^{n-1}(x+r),\\
 \mathcal K^{(1234)}_{JJ'}(s;a,b)
 &=-\frac{(-1)^{J-J'}\sqrt{(2J+1)(2J'+1)}}{|\Omega_{14}|}
             \sqrt{\frac{\mathsf w_{J_<}}{\mathsf w_{J_>}}}.
 \label{eq:common-nonzero}
 \end{aligned}
\end{equation}
The complex conjugates of the harmonics on legs 3 and 4 contribute the phase $\cc=(-1)^{m_3+m_4}$.
Conservation of the magnetic labels gives $m_3+m_4=M-N$.
With $j_i+j'_i=k_i-1$ and $k_1+k_2=k_3+k_4$, the product of $\cc$ and the phases in the singlet tensors and the kernel is
\begin{equation}
 \begin{aligned}
 &\cc\,(-1)^{J-M+j_1-j_2+j_3-j_4}
       (-1)^{J'-N+j'_1-j'_2+j'_3-j'_4}(-1)^{J-J'}\\
 &\qquad=(-1)^{2(J-N+\Omega_{14})}=1.
 \end{aligned}
 \label{eq:common-phase-cancellation}
\end{equation}
Here $J-N$ and $\Omega_{14}$ are integers on the allowed spin ranges.
The first color-ordered amplitude for common helicity and nonzero transfer is therefore
\begin{equation}
 \begin{aligned}
 A(1234)={}&\frac{g^2 k_1k_2k_3k_4}{2\pi|\Omega_{14}|}
 \sum_{J=J_0}^{s-1-\lambda}\sum_{J'=J_0}^{s-1+\lambda}
 (2J+1)(2J'+1)\sqrt{\frac{\mathsf w_{J_<}}{\mathsf w_{J_>}}}\\
 &\quad\times
 \tj{j_1}{j_2}{J}{\mu_1}{\mu_2}{-M}
 \tj{j_3}{j_4}{J}{\mu_3}{\mu_4}{M}
 \tj{j_1'}{j_2'}{J'}{\mu_1'}{\mu_2'}{-N}
 \tj{j_3'}{j_4'}{J'}{\mu_3'}{\mu_4'}{N}.
 \end{aligned}
 \label{eq:common-amplitude}
\end{equation}
Sections~\ref{sec:channel-common} and \ref{sec:channel-zero} derive the common-helicity kernels for nonzero and zero transfer, respectively.

When $k_1=k_4$, the pair frequency $\Omega_{14}$ vanishes, so \eqref{eq:common-nonzero} cannot be used directly.
Evaluating this case separately, we find the finite kernel below:
\begin{equation}
 \begin{aligned}
 \mathcal K^{(1234)}_{JJ'}(s;a,-a)
 =(-1)^{J-J'}\sqrt{(2J+1)(2J'+1)}\Big[
 &H_{J_>+|a|}+H_{J_>-|a|}-H_{s+a}-H_{s-a}\\
 &+\frac12+\frac{s}{s^2-a^2}\Big].
 \end{aligned}
 \label{eq:common-zero}
\end{equation}
where $H_n$ is the $n$th harmonic number:
\begin{equation}
     H_n=\sum_{r=1}^n\frac1r,\qquad H_0=0.
     \label{eq:harmonic-numbers}
\end{equation}

A particular choice of external modes illustrates how to evaluate the two remaining sums.
Choose the external states $(k_1,l_1,m_1)=(k_3,l_3,m_3)=(u,u-1,-\lambda)$ and $(k_2,l_2,m_2)=(k_4,l_4,m_4)=(v,1-v,\lambda)$, with integer $u,v\ge2$.
Evaluating the two invariant sums gives
\begin{equation}
 A(1234)=\frac{g^2 u^2v^2}{2\pi(u+v-2)}.
 \label{eq:paired-example}
\end{equation}

\paragraph*{An example with nonzero transfer.}
We now consider another choice of external modes for which both sums can be evaluated explicitly.
All four gluons have helicity $\lambda_i=+1$, with legs 1 and 2 incoming and legs 3 and 4 outgoing.
For an integer $n\ge2$, we choose the state labels $(k_i,l_i,m_i)$ listed below.
\begin{equation}
 \begin{array}{c@{\quad}|@{\quad}c@{\quad}c@{\quad}c}
 i&k_i&l_i&m_i\\ \hline
 1&n+2&n+1&-1\\
 2&n&1-n&1\\
 3&n+1&n&-1\\
 4&n+1&2-n&1
 \end{array}
 \label{eq:common-summed-labels}
\end{equation}
Substituting these levels into \eqref{eq:mhv-parameters} gives $s=n+1$, $a=1$ and $b=0$.
The incoming labels give $M=N=1$.
On legs 3 and 4 we use $(\mu_i,\mu_i')=(-\nu_i,-\nu_i')$, with phase $\cc=(-1)^{m_3+m_4}=1$ from \eqref{eq:outgoing}.
The transfer is therefore $\Omega_{14}=1$, and the weight in \eqref{eq:common-nonzero} reduces to $\mathsf w_J=J(J+1)$.
The allowed ranges are $1\le J\le n-1$ and $1\le J'\le n+1$.

Next, we evaluate the four $3j$ symbols in \eqref{eq:common-amplitude}.
To simplify the notation, we write each pair in the following form, with integer $r\ge2$:
\begin{equation}
 \begin{aligned}
 T_J^{(r)}
 &:=\tj{r/2}{(r-2)/2}{J}{r/2}{-(r-2)/2}{-1}
     \tj{(r-1)/2}{(r-1)/2}{J}{-(r-1)/2}{(r-3)/2}{1}\\
 &=(-1)^{r-J}\sqrt{rJ(J+1)}\,
   \frac{(r-2)!(r-1)!}{(r-1-J)!(r+J)!},
 \qquad 1\le J\le r-1.
 \end{aligned}
 \label{eq:common-summed-threej}
\end{equation}
The second line follows because the factorial sum for each $3j$ symbol contains only one term.
The unprimed pair in \eqref{eq:common-amplitude} is $T_J^{(n)}$, while the primed pair is $T_{J'}^{(n+2)}$.
Every allowed pair $J,J'$ contributes, giving $n^2-1$ nonzero terms in the double sum.

To perform the double sum, we first separate the dependence on $J$ and $J'$.
We do this by writing the square-root factor as an integral of two Jacobi polynomials.
For $a=1,b=0$, combining the integral representation \eqref{eq:channel-common-integral} with the Jacobi form \eqref{eq:channel-jacobi-basis} gives
\begin{equation}
 \begin{aligned}
 \sqrt{\frac{J_<(J_<+1)}{J_>(J_>+1)}}
 ={}&(-1)^{J+J'}\sqrt{\frac{(J+1)(J'+1)}{JJ'}}\\
 &\times\int_0^1(1-x)P_{J-1}^{(1,1)}(2x-1)
                         P_{J'-1}^{(1,1)}(2x-1)\,\dd x.
 \end{aligned}
 \label{eq:common-summed-weight}
\end{equation}
Inside the integral, one polynomial depends on $J$ and the other on $J'$.
We can therefore perform the two sums separately.
We denote each sum by
\begin{equation}
 \mathcal U_r(x):=\sum_{J=1}^{r-1}(-1)^J(2J+1)
       \sqrt{\frac{J+1}{J}}\,T_J^{(r)}P_{J-1}^{(1,1)}(2x-1).
 \label{eq:common-summed-profile}
\end{equation}
Using this definition and \eqref{eq:common-summed-weight}, we can write the amplitude \eqref{eq:common-amplitude} as
\begin{equation}
 A(1234)=\frac{g^2 n(n+2)(n+1)^2}{2\pi}
       \int_0^1(1-x)\mathcal U_n(x)\mathcal U_{n+2}(x)\,\dd x.
 \label{eq:common-summed-moment}
\end{equation}

It remains to evaluate $\mathcal U_r(x)$ in the equation above.
For this purpose, we compare its coefficients with those in the expansion of $x^m$ in the same Jacobi polynomials, where $m\ge0$ is an integer.
The coefficient of each polynomial is obtained by projecting $x^m$ onto it with weight $x(1-x)$ and dividing by its norm.
Integrating Rodrigues' formula by parts $d$ times gives the first integral below.
The second is the Jacobi norm \cite{NIST:DLMF}:
\begin{equation}
 \begin{aligned}
 \int_0^1 x^{m+1}(1-x)P_d^{(1,1)}(2x-1)\,\dd x
 &=\frac{(d+1)m!(m+1)!}{(m-d)!(m+d+3)!},\qquad 0\le d\le m,\\
 \int_0^1 x(1-x)\bigl[P_d^{(1,1)}(2x-1)\bigr]^2\,\dd x
 &=\frac{d+1}{(2d+3)(d+2)}.
 \end{aligned}
 \label{eq:common-summed-projection}
\end{equation}
The boundary terms in the first integral vanish because $x^{d+1}(1-x)^{d+1}$ and the derivatives needed in the integrations by parts vanish at both endpoints.
Dividing by the second integral gives the expansion
\begin{equation}
 x^m=\sum_{d=0}^m
 \frac{(2d+3)(d+2)m!(m+1)!}{(m-d)!(m+d+3)!}
 P_d^{(1,1)}(2x-1).
 \label{eq:common-summed-monomial}
\end{equation}
We can now compare this expansion with \eqref{eq:common-summed-profile}.
Substituting the factorial expression \eqref{eq:common-summed-threej} and setting $m=r-2$ and $d=J-1$ gives the same coefficients, apart from the common factor $(-1)^r\sqrt r$.
We therefore obtain
\begin{equation}
 \mathcal U_r(x)=(-1)^r\sqrt r\,x^{r-2},\qquad
 \mathcal U_n(x)\mathcal U_{n+2}(x)=\sqrt{n(n+2)}\,x^{2n-2}.
 \label{eq:common-summed-profiles}
\end{equation}
Finally, substituting these two polynomials into \eqref{eq:common-summed-moment} leaves a single elementary integral:
\begin{equation}
 \begin{aligned}
 A(1234)
 &=\frac{g^2 n(n+2)(n+1)^2\sqrt{n(n+2)}}{2\pi}
       \int_0^1x^{2n-2}(1-x)\,\dd x\\
 &=\frac{g^2 (n+2)(n+1)^2\sqrt{n(n+2)}}{4\pi(2n-1)}.
 \end{aligned}
 \label{eq:common-summed-amplitude}
\end{equation}

\subsubsection{Relations between color orderings}
\label{sec:color-ordering-relations}

For fixed external states, the four-point Kleiss--Kuijf (KK) relation is~\cite{DelDuca:1999rs,Kleiss:1988ne}
\begin{equation}
 A(1234)+A(1324)+A(1243)=0.
 \label{eq:four-point-kk}
\end{equation}
In our channel conventions, exchanging outgoing legs 3 and 4 in \eqref{eq:ddm} and using \eqref{eq:channel-permutations} gives
\begin{equation}
 A(1243)=\tfrac12\bigl(\mathcal F_{12|34}+\mathcal F_{13|24}\bigr).
 \label{eq:ordered-1243-channels}
\end{equation}
Together with the two ordered combinations in \eqref{eq:ddm}, this makes the cancellation in \eqref{eq:four-point-kk} explicit.

For common helicity, exchanging legs 3 and 4 preserves the helicity assignment and sends $b\to-b$.
The singlet tensors in \eqref{eq:invariant} acquire the column-exchange phase $(-1)^{j_3+j_4-J+j'_3+j'_4-J'}=(-1)^{2s-2-J-J'}$.
Expanding \eqref{eq:four-point-kk} in the same $12|34$ basis therefore leads to the following relation:
\begin{equation}
 \begin{gathered}
 \eta^{(34)}_{JJ'}:=(-1)^{2s-2-J-J'},\\
 \mathcal K^{(1324)}_{JJ'}(s;a,b)=
 -\mathcal K^{(1234)}_{JJ'}(s;a,b)
 -\eta^{(34)}_{JJ'}\mathcal K^{(1234)}_{JJ'}(s;a,-b).
 \label{eq:common-second}
 \end{gathered}
\end{equation}
The phase $\eta^{(34)}_{JJ'}$ comes from exchanging the two outgoing columns.
It remains in the reflected term after the common phase cancellation in \eqref{eq:common-phase-cancellation}.
Under $b\to-b$, the pair frequency $\Omega_{14}=a+b$ becomes $\Omega_{13}=a-b$.
The reflected kernel therefore uses \eqref{eq:common-nonzero} when $\Omega_{13}\ne0$ and \eqref{eq:common-zero} when $\Omega_{13}=0$.

Substituting the common-helicity kernels into \eqref{eq:common-second} gives the second color-ordered amplitude explicitly.
We also give the result with legs $1,3$ coupled to spins $U,V$ in $SU(2)\times SU(2)'$ and legs $2,4$ coupled to the same spins.
For this pairing, let $M_{13}=\mu_1+\mu_3$, $N_{13}=\mu'_1+\mu'_3$, and $d=|\Omega_{14}|/2$.
For $|\Omega_{13}|>0$,
\begin{equation}
 \begin{aligned}
 \widetilde{\mathsf w}_J={}&(J-J_0+1)_{|\Omega_{13}|}
                (J+J_0-|\Omega_{13}|+1)_{|\Omega_{13}|},\\[3pt]
 A(1324)={}&-A(1234)-\frac{g^2 k_1k_2k_3k_4}{2\pi|\Omega_{13}|}
 \sum_{J=J_0}^{s-1-\lambda}\sum_{J'=J_0}^{s-1+\lambda}\\
 &\quad\times(-1)^{2s-2-J-J'}(2J+1)(2J'+1)
          \sqrt{\frac{\widetilde{\mathsf w}_{J_<}}{\widetilde{\mathsf w}_{J_>}}}\\
 &\quad\times
 \tj{j_1}{j_2}{J}{\mu_1}{\mu_2}{-M}
 \tj{j_3}{j_4}{J}{\mu_3}{\mu_4}{M}
 \tj{j_1'}{j_2'}{J'}{\mu_1'}{\mu_2'}{-N}
 \tj{j_3'}{j_4'}{J'}{\mu_3'}{\mu_4'}{N}\\[3pt]
 ={}&-\frac{g^2 k_1k_2k_3k_4}{2\pi}(-1)^{m_1+m_4}
 \sum_{U=|\Omega_{13}|/2}^{s-1-\lambda-d}\sum_{V=|\Omega_{13}|/2}^{s-1+\lambda-d}
 (2U+1)(2V+1)F^{13}_{UV}\\
 &\quad\times
 \tj{j_1}{j_3}{U}{\mu_1}{\mu_3}{-M_{13}}
 \tj{j_2}{j_4}{U}{\mu_2}{\mu_4}{M_{13}}
 \tj{j_1'}{j_3'}{V}{\mu_1'}{\mu_3'}{-N_{13}}
 \tj{j_2'}{j_4'}{V}{\mu_2'}{\mu_4'}{N_{13}}.
 \end{aligned}
 \label{eq:common-second-amplitude-nonzero}
\end{equation}
At $\Omega_{13}=0$, one has $a=b$ and $J_0=|a|$.
The corresponding finite expression is
\begin{subequations}\label{eq:common-second-amplitude-zero}
\begin{equation*}
 \begin{aligned}
 A(1324)={}&-A(1234)-\frac{g^2 k_1k_2k_3k_4}{2\pi}\\
 &\quad\times\sum_{J=|a|}^{s-1-\lambda}\sum_{J'=|a|}^{s-1+\lambda}
 (-1)^{2s-2-J-J'}(2J+1)(2J'+1)\\
 &\quad\times\left[H_{s+a}+H_{s-a}-H_{J_>+|a|}-H_{J_>-|a|}
                         -\frac12-\frac{s}{s^2-a^2}\right]\\
 &\quad\times
 \tj{j_1}{j_2}{J}{\mu_1}{\mu_2}{-M}
 \tj{j_3}{j_4}{J}{\mu_3}{\mu_4}{M}
 \tj{j_1'}{j_2'}{J'}{\mu_1'}{\mu_2'}{-N}
 \tj{j_3'}{j_4'}{J'}{\mu_3'}{\mu_4'}{N}\\[3pt]
 ={}&-\frac{g^2 k_1k_2k_3k_4}{2\pi}(-1)^{m_1+m_4}
 \sum_{U=0}^{s-1-\lambda-d}\sum_{V=0}^{s-1+\lambda-d}
 (2U+1)(2V+1)F^{13}_{UV}\\
 &\quad\times
 \tj{j_1}{j_3}{U}{\mu_1}{\mu_3}{-M_{13}}
 \tj{j_2}{j_4}{U}{\mu_2}{\mu_4}{M_{13}}
 \tj{j_1'}{j_3'}{V}{\mu_1'}{\mu_3'}{-N_{13}}
 \tj{j_2'}{j_4'}{V}{\mu_2'}{\mu_4'}{N_{13}}.
 \end{aligned}
 \tag{\theparentequation}
\end{equation*}
In the first equality of each expression, $A(1234)$ is evaluated at its own transfer $\Omega_{14}$.
In the $13|24$ sum, multiplying the singlet and kernel phases by $\cc$ gives $(-1)^{m_1+m_4}$, since $M_{13}-N_{13}=m_1-m_3$.

To write $F^{13}_{UV}$ for $\lambda=+1$, set $\rho=s-1$ and define
\begin{equation}
 \begin{aligned}
 W_r(j)&=(r-j-d)_{2d}(r+j+1-d)_{2d},\\
 E_r(j)&=\begin{cases}
  1/(2d), & d>0,\\
  C_s(a)-H_{r-j-1}-H_{r+j}, & d=0,
 \end{cases}\\
 C_s(a)&=H_{s+a}+H_{s-a}-\frac12-\frac{s}{s^2-a^2}.
 \end{aligned}
 \label{eq:common-second-13-weights}
\end{equation}
The constant $C_s(a)$ is fixed by the zero-transfer channel in \eqref{eq:channel-zero-constant}.
With the singlet normalization of \eqref{eq:invariant}, the $13|24$ kernel and the coefficient $F^{13}_{UV}$ in the two amplitudes are
\begin{equation}
 \begin{aligned}
 \mathcal K^{13}_{UV}&=(-1)^{U-V}\sqrt{(2U+1)(2V+1)}\,F^{13}_{UV},\\
 F^{13}_{UV}&=
 \begin{cases}
 \displaystyle\sqrt{\frac{W_{\rho+2}(V)}{W_\rho(U)}}
       \bigl[E_\rho(U)+D_{UV}\bigr],& V\ge U,\\[7pt]
 \displaystyle\sqrt{\frac{W_\rho(U)}{W_{\rho+2}(V)}}
       \bigl[E_{\rho+2}(V)+D_{UV}\bigr],& V<U.
 \end{cases}
 \end{aligned}
 \label{eq:common-second-13-coefficient}
\end{equation}
For $\lambda=-1$, the two $SU(2)$ factors exchange roles, so one transposes the coefficient for $\lambda=+1$.
The correction $D_{UV}$ vanishes for $|U-V|\ge2$.
On the remaining diagonals, put $p=\rho-U+d$ and $q=\rho+U+1-d$.
For the allowed pair spins we find
\begin{equation}
 \begin{aligned}
 D_{U,U+1}&=-\frac{(q)_3}{p(2U+1)_3},\qquad
 D_{U,U-1}=-\frac{(p)_3}{q(2U-1)_3},\\
 D_{U,U}&=\frac{(q)_2}{2U+1}
 \left[\frac{q-2U-1}{2U(p+1)}-\frac{q-2U}{(2U+2)p}\right],
 \qquad U>0,\\
 D_{00}&=\frac{(q)_2}{(p)_2}
 \left[\frac12-\frac{s(2s-1)}{s^2-d^2}\right],\qquad U=0.
 \end{aligned}
 \label{eq:common-second-13-diagonals}
\end{equation}
\end{subequations}
The last line applies when $\Omega_{13}=0$, the only case in which both pair spins can vanish.

The difference from \eqref{eq:common-amplitude} follows from keeping legs $1,2$ incoming and legs $3,4$ outgoing in both orderings.
For $A(1234)$ the $12|34$ basis couples the two incoming gluons together and the two outgoing gluons together.
The two Jacobi polynomials in the overlap have the same weight, so orthogonality removes the polynomial remainder in \eqref{eq:channel-common-polynomial-division} and leaves a single square-root ratio.
For $A(1324)$ each pair in the $13|24$ basis contains one incoming and one outgoing gluon.
In the variable $z=x/(1-x)$ the left Jacobi weight equals $(1+z)^4$ times the right weight, and the polynomial degrees for $\lambda=+1$ obey $n_R-n_L=2+U-V$.
The remainder drops out if $n_R\le n_L$ using the left weight, or if $n_R\ge n_L+4$ after moving $(1+z)^4$ onto the left polynomial.
Only the three diagonals $V=U,U\pm1$ can therefore receive the corrections in \eqref{eq:common-second-13-diagonals}.

For the same paired magnetic states as in \eqref{eq:paired-example}, with integer $u,v\ge2$, the sums over $J$ and $J'$ can again be performed.
The second color-ordered amplitude is
\begin{equation}
 A(1324)=-\frac{g^2u^2v^2}{2\pi}
 \left[H_u+H_v-H_{u+v-3}-\frac12-\frac{u+v}{2uv}\right].
 \label{eq:paired-example-second}
\end{equation}

\paragraph*{A BCJ-like relation.}

Our gluon amplitudes also satisfy an analogue of the Bern--Carrasco--Johansson (BCJ) relation~\cite{Bern:2008qj}.

The pair $i,j$ carries the signed frequency $\Omega_{ij}=\omega_i+\omega_j$ and angular momentum under $SU(2)\times SU(2)'$.
Let $\mathbf L_i$ and $\mathbf R_i$ generate these two rotations on leg $i$.
Their quadratic Casimirs are $j_i(j_i+1)$ and $j_i'(j_i'+1)$.
The pair kinetic operator combines these spatial angular momenta with the signed frequency and plays the role of a channel invariant:
\begin{equation}
 \mathbb Q_{ij}
 =2(\mathbf L_i+\mathbf L_j)^2
  +2(\mathbf R_i+\mathbf R_j)^2-\Omega_{ij}^2.
 \label{eq:bcj-pair-definition}
\end{equation}
For the two-in/two-out MHV assignments, with $\epsilon=(+,+,-,-)$ and $K=0$, we obtain
\begin{equation}
 \begin{aligned}
 &\mathbb Q_{12}A(1234)-\mathbb Q_{13}A(1324)\\
 &\qquad=-\frac{g^2k_1k_2k_3k_4}{\pi}
 \bigl(\delta^{\rm mode}_{13}\delta^{\rm mode}_{24}
       -\delta^{\rm mode}_{14}\delta^{\rm mode}_{23}\bigr) \, ,
 \end{aligned}
 \label{eq:bcj-amplitudes}
\end{equation}
where
\begin{equation}
    \delta^{\rm mode}_{ij}
=\delta_{\lambda_i,\lambda_j}\delta_{k_i,k_j}
 \delta_{l_i,l_j}\delta_{m_i,m_j} \, .
\end{equation}
In Section~\ref{sec:channel-bcj}, we show how this relation is obtained.

\subsubsection{One-Killing amplitudes}
\label{sec:one-killing}

A particularly simple case occurs when one external gluon is at the lowest level $k=2$.
Its spatial profile is dual to a Killing vector on $S^3$, and its angular momentum restricts the harmonic sums to a few terms.
We choose this to be incoming leg 1.
All four legs have helicity $\lambda=+1$, and we choose the other three modes with $m_r=-l_r$.
The external labels are
\begin{equation}
 \begin{gathered}
 k_1=2,\qquad l_1=q,\qquad m_1=-q,\qquad q=0,\pm1,\\
 k_r=2n_r,\qquad m_r=-l_r,\qquad r=2,3,4,
 \label{eq:one-killing-labels}
 \end{gathered}
\end{equation}
where $n_r\ge1$ and $l_r$ are integers with $|l_r|\le n_r$.
For $\epsilon=(+,+,-,-)$, frequency and magnetic conservation require $n_2=n_3+n_4-1$ and $q+l_2=l_3+l_4$.
For these external modes, the double sum in \eqref{eq:common-amplitude} reduces to at most three terms.
For $n_4>1$, substituting these labels into \eqref{eq:common-amplitude} gives
\begin{equation}
 \begin{aligned}
 A(1234)={}&-\frac{4g^2(-1)^{n_2}n_2n_3n_4}{\pi(n_4-1)}
       \tj{n_2-1}{n_3-1}{n_4-1}{0}{0}{0}\\
 &\times\Bigg[
 (2n_2-1)^{3/2}
 \tj{1}{n_2}{n_2-1}{q}{l_2}{-q-l_2}
 \tj{n_2-1}{n_3}{n_4}{q+l_2}{-l_3}{-l_4}\\
 &\qquad +(2n_2+1)\sqrt{\frac{2n_3-1}{2n_4-1}}
 \tj{1}{n_2}{n_2}{q}{l_2}{-q-l_2}
 \tj{n_2}{n_3}{n_4}{q+l_2}{-l_3}{-l_4}\\
 &\qquad +(2n_2+3)\sqrt{\frac{n_3(2n_3-1)}{n_2n_4(2n_4-1)}}
 \tj{1}{n_2}{n_2+1}{q}{l_2}{-q-l_2}
 \tj{n_2+1}{n_3}{n_4}{q+l_2}{-l_3}{-l_4}
 \Bigg].
 \end{aligned}
 \label{eq:one-killing-ordered-nonzero}
\end{equation}
All three Killing polarizations $q=0,\pm1$ are included through the magnetic entries of the $3j$ symbols.

At $n_4=1$, frequency conservation requires $n_3=n_2$.
The zero-transfer kernel \eqref{eq:common-zero} gives the finite expression
\begin{equation}
 \begin{aligned}
 A(1234)={}&-\frac{2g^2n_2}{\pi}\Bigg[
 -(6n_2^2+3n_2-1)
 \tj{1}{n_2}{n_2-1}{q}{l_2}{-q-l_2}
 \tj{n_2-1}{n_2}{1}{q+l_2}{-l_3}{-l_4}\\
 &\qquad +(n_2-1)(2n_2+1)
 \tj{1}{n_2}{n_2}{q}{l_2}{-q-l_2}
 \tj{n_2}{n_2}{1}{q+l_2}{-l_3}{-l_4}\\
 &\qquad +(3n_2+1)(2n_2+3)
 \tj{1}{n_2}{n_2+1}{q}{l_2}{-q-l_2}
 \tj{n_2+1}{n_2}{1}{q+l_2}{-l_3}{-l_4}
 \Bigg].
 \end{aligned}
 \label{eq:one-killing-ordered-zero}
\end{equation}

These amplitudes will be useful for studying soft theorems in de Sitter spacetime.
We leave this investigation for future work.

The closed-form expressions for the four-gluon amplitudes in this section apply when all four gluons have the same helicity.
Mixed-helicity processes with $\lambda_1=-\lambda_2$ for the incoming pair and $\lambda_3=-\lambda_4$ for the outgoing pair also satisfy the MHV selection rule.
The corresponding amplitudes have less compact expressions but can be derived by a channel calculation similar to the one in the next section.

\section{A channel derivation of the four-gluon kernels}
\label{sec:channel-derivation}

We now derive the closed MHV kernels for common helicity directly from the complete channels of section~\ref{sec:four-point}.
Applying the pair kinetic operator $\mathbb Q_{14}$ removes the exchange denominator and gives a finite matrix equation for the ordered amplitude.
We solve this equation at nonzero and zero transfer, then derive the BCJ-like relation.
Appendix~\ref{app:channel-details} gives the local channel identities and recoupling formulas used below.

\subsection{From complete channels to the kernel equation}
\label{sec:channel-source}

We take all four gluons to have positive helicity, with $\lambda_i=+1$ and $\epsilon=(+,+,-,-)$.
Equation~\eqref{eq:ddm} expresses $A(1234)$ in terms of the direct channel $12|34$ and the crossed channel $14|23$.
We want its coefficients in the $12|34$ invariant basis in (\ref{eq:ordered-kernels}).
The direct channel $\mathcal F_{12|34}$ is already adapted to this basis, while the crossed channel $\mathcal F_{14|23}$ is written in  $14|23$ basis.

We simplify the crossed channel by applying its kinetic operator \eqref{eq:bcj-pair-definition}:
\begin{equation}
 \mathbb Q_{14}A(1234)
 =-\tfrac12\bigl(\mathbb Q_{14}\mathcal F_{12|34}
  -\mathbb Q_{14}\mathcal F_{14|23}\bigr).
 \label{eq:channel-ordered-physical-equation}
\end{equation}
We use $s,a,b$ from \eqref{eq:mhv-parameters}, for which
\begin{equation}
 \begin{gathered}
 \Omega_{14}=a+b,\qquad \Omega_{13}=a-b,\\
 k_1k_2k_3k_4=(s^2-a^2)(s^2-b^2).
 \end{gathered}
 \label{eq:channel-channel-parameters}
\end{equation}
For a pair $ij$ in its own coupling basis, with left and right spins $U,U'$, the operator $\mathbb Q_{ij}$ has eigenvalue
\begin{equation}
 2U(U+1)+2U'(U'+1)-\Omega_{ij}^2
 =\begin{cases}
 k_\alpha^2-\Omega_{ij}^2,&\text{transverse vector},\\
 \kappa_\zeta-\Omega_{ij}^2,&\text{scalar harmonic}.
 \end{cases}
 \label{eq:channel-pair-spectrum}
\end{equation}
The vector value follows from the spins in \eqref{eq:spins}.
For a scalar, $U=U'=p_\zeta/2$ gives $\kappa_\zeta=p_\zeta(p_\zeta+2)$, as in \eqref{eq:scalar-green}.

We apply $\mathbb Q_{14}$ to the complete channel $\mathcal F_{14|23}$ from \eqref{eq:complete-channel}.
For positive helicity, $h_i=k_i$.
Writing the internal curl eigenvalue as $c_\alpha=\lambda_\alpha k_\alpha$, the vector numerator and scalar bracket in (\ref{eq:complete-channel}) become
\begin{equation}
 \begin{aligned}
 &(c_\alpha+k_1+k_4)(c_\alpha+k_2+k_3)
                   -(c_\alpha^2-\Omega_{14}^2)\\
 &\qquad=4s c_\alpha+4(s^2+ab),\\
 &(\omega_4-\omega_1)(\omega_3-\omega_2)
                   -(k_1-k_4)(k_2-k_3)=4(s^2+ab).
 \end{aligned}
 \label{eq:channel-common-numerators}
\end{equation}
The Hodge identity \eqref{eq:hodge-pair} converts the transverse vector sum into a full contraction and a scalar Green-function term. After some algebra, one finds
\begin{equation}
 \begin{aligned}
 \frac{\mathbb Q_{14}\mathcal F_{14|23}}{\pi g^2}
 ={}&4s\langle B_{14},CB_{23}\rangle\\
 &+4(s^2+ab)\bigl[
       \langle B_{14},B_{23}\rangle
       +\langle H_{14},(1-P_0)H_{23}\rangle\bigr].
 \end{aligned}
 \label{eq:channel-common-local-channel}
\end{equation}
Here $B_{ij},H_{ij}$ are the pair fields of \eqref{eq:pair-fields}, $C=*\dd$ is curl, and $\langle X,Y\rangle$ denotes the spatial bilinear integral
\begin{equation}
    \langle X,Y\rangle:=\int_{S^3}X\cdot Y\,\mathrm dV.
 \label{eq:channel-curl-and-pairing}
\end{equation}

We now expand both channels in the common $12|34$ basis so that we can compute the kernel coefficient in (\ref{eq:ordered-kernels}).
For either channel, define
\begin{equation}
 \mathcal F_{ij|kl}=\frac{g^2\cc}{\pi}
       \sum_{JJ'}f^{ij|kl}_{JJ'}\mathcal T_{JJ'}.
 \label{eq:channel-array-normalization}
\end{equation}
The factor $-1/2$ in the channel difference \eqref{eq:ddm} is already included in the prefactor of \eqref{eq:ordered-kernels}, so the kernel satisfies
\begin{equation}
 k_1k_2k_3k_4\,\mathcal K^{(1234)}_{JJ'}
       =f^{12|34}_{JJ'}-f^{14|23}_{JJ'}.
 \label{eq:channel-ordered-array}
\end{equation}
We first work with $a\ge|b|$.
The allowed spins are $J_0\le J\le s-2$ and $J_0\le J'\le s$, with $J_0=\max(|a|,|b|)$.

To compute the direct-channel coefficients $f=f^{12|34}$, we use $h_1+h_2=h_3+h_4=2s$.
One can show that the complete channel $\mathcal F_{12|34}$ can be written as
\begin{equation}
 \begin{aligned}
 \frac{\mathcal F_{12|34}}{\pi g^2}
 &=4s\langle B_{12},(C-2s)^{-1}P_{\rm T}B_{34}\rangle
       -8ab\langle H_{12},G_0H_{34}\rangle\\
 &=4s\langle B_{12},(C-2s)^{-1}B_{34}\rangle \, ,
 \end{aligned}
 \label{eq:channel-direct-resolvent}
\end{equation}
where $P_{\rm T}$ is the transverse projector.

In the $12|34$ basis, curl has eigenvalue $J'(J'+1)-J(J+1)$.
We abbreviate the scalar-overlap polynomial by
\begin{equation}
 D_J=[s^2-J(J+1)]^2-s^2.
 \label{eq:channel-source-polynomial}
\end{equation}
The neighboring overlaps contain the factor
\begin{equation}
 t_J(a,b)=\frac{\sqrt{(J^2-a^2)(J^2-b^2)}}
                  {J\sqrt{(2J-1)(2J+1)}}.
 \label{eq:channel-band-parameters}
\end{equation}
Substituting the harmonic overlaps shown in appendix \ref{app:overlaps} into \eqref{eq:channel-direct-resolvent} gives the following non-vanishing entries
\begin{equation}
 \begin{aligned}
 f_{JJ}&=-\frac{abD_J}{J(J+1)},\\
 f_{J,J+1}&=-s(s+J+1)[(s+J+1)^2-1]t_{J+1},\\
 f_{J,J-1}&=-s(s-J)[(s-J)^2-1]t_J .
 \end{aligned}
 \label{eq:channel-common-direct-bands}
\end{equation}
 At $J=0$, the scalar inverse excludes the constant mode and $f_{00}=0$.
%

We next apply $\mathbb Q_{14}$ to these direct-channel coefficients.
The matrices $T_L$ and $T_R$ represent the left and right $SU(2)$ Casimirs of the crossed pair $14$ in the direct $12|34$ basis.
In the $14|23$ basis, these Casimirs are diagonal, with eigenvalues $U(U+1)$ and $U'(U'+1)$.
Let $R_{JU}={}_{12|34}\langle J|U\rangle_{14|23}$ be the overlap of normalized singlets in one $SU(2)$ factor.
Changing basis gives
\begin{equation}
 T_L=R_L\,\operatorname{diag}[U(U+1)]\,R_L^{\mathsf T},
 \qquad
 T_R=R_R\,\operatorname{diag}[U'(U'+1)]\,R_R^{\mathsf T}.
 \label{eq:channel-casimir-recoupling}
\end{equation}
The matrix $T_L$ acts on the left pair spin $J$, while $T_R$ acts on the right pair spin $J'$.
We compute the entries in one $SU(2)$ factor, with external spins
\begin{equation}
 (j_1,j_2,j_3,j_4)=
 \left(\frac{\rho-1+a}{2},\frac{\rho-1-a}{2},
       \frac{\rho-1+b}{2},\frac{\rho-1-b}{2}\right).
 \label{eq:channel-rho-spins}
\end{equation}
The representation labels in \eqref{eq:spins} give $\rho=s-1$ for $T_L$ and $\rho=s+1$ for $T_R$.
Thus $T_L=T_{s-1}^{a,b}$ and $T_R=T_{s+1}^{a,b}$, with direct pair spin ranging from $J_0=\max(|a|,|b|)$ to $\rho-1$.
We write $|J,m\rangle_{ij}$ for the coupled state of pair $ij$.
Coupling the two direct pairs to total spin zero gives
\begin{equation}
 |J\rangle
 =\frac{1}{\sqrt{2J+1}}
  \sum_{m=-J}^{J}(-1)^{J-m}
  |J,m\rangle_{12}|J,-m\rangle_{34}.
 \label{eq:channel-direct-singlet}
\end{equation}
This is the normalized $12|34$ singlet in \eqref{eq:invariant}.
With $\mathbf L_i$ acting on leg $i$, the crossed Casimir has matrix elements
\begin{equation}
 (T_\rho^{a,b})_{JL}
 =\langle J|(\mathbf L_1+\mathbf L_4)^2|L\rangle.
 \label{eq:channel-crossed-matrix-element}
\end{equation}
Only $2\mathbf L_1\cdot\mathbf L_4$ can change the pair spin.
Each vector acts on one direct pair and can change its total spin by at most one, so the matrix is tridiagonal.

The direct pairs have total angular momenta $\mathbf J_{12}=\mathbf L_1+\mathbf L_2$ and $\mathbf J_{34}=\mathbf L_3+\mathbf L_4$.
For $J>0$, the diagonal part of $\mathbf L_1$ within a spin-$J$ pair subspace is proportional to $\mathbf J_{12}$.
Taking the scalar product with $\mathbf J_{12}$ fixes the coefficient through $2\mathbf L_1\cdot\mathbf J_{12}=\mathbf J_{12}^2+\mathbf L_1^2-\mathbf L_2^2$.
The same argument applies to $\mathbf L_4$ in pair $34$.
Using \eqref{eq:channel-rho-spins}, their diagonal matrix elements are
\begin{equation}
 \begin{aligned}
 {}_{12}\langle J,m|L_{1z}|J,m\rangle_{12}
 &=\frac{J(J+1)+\rho a}{2J(J+1)}\,m,\\
 {}_{34}\langle J,m|L_{4z}|J,m\rangle_{34}
 &=\frac{J(J+1)-\rho b}{2J(J+1)}\,m.
 \end{aligned}
 \label{eq:channel-pair-diagonal-projections}
\end{equation}
On the four-leg singlet, $\mathbf J_{12}+\mathbf J_{34}=0$, so $\mathbf J_{12}\cdot\mathbf J_{34}=-J(J+1)$.
The diagonal entry therefore becomes
\begin{equation}
 \begin{aligned}
 (T_\rho^{a,b})_{JJ}
 ={}&j_1(j_1+1)+j_4(j_4+1)\\
 &-\frac{[J(J+1)+\rho a][J(J+1)-\rho b]}{2J(J+1)}.
 \end{aligned}
 \label{eq:channel-crossed-diagonal-projection}
\end{equation}

For the neighboring entry, we need the transition between pair spins $J-1$ and $J$.
Expanding the pair states in Clebsch--Gordan coefficients gives
\begin{equation}
 {}_{12}\langle J,m|L_{1z}|J-1,m\rangle_{12}
 =\frac{\sqrt{(\rho^2-J^2)(J^2-a^2)(J^2-m^2)}}
             {2J\sqrt{(2J-1)(2J+1)}}.
 \label{eq:channel-pair-spin-transition}
\end{equation}
For $L_{4z}$ in pair $34$, the transition coefficient is obtained by replacing $a$ with $b$ and inserting a minus sign.
Indeed, $L_{3z}+L_{4z}$ is the total pair generator and has no matrix element between different pair spins.
Between total singlets, rotational invariance makes the three Cartesian contractions equal, so
\begin{equation}
 (T_\rho^{a,b})_{J,J-1}
 =2\langle J|\mathbf L_1\cdot\mathbf L_4|J-1\rangle
 =6\langle J|L_{1z}L_{4z}|J-1\rangle.
 \label{eq:channel-singlet-vector-contraction}
\end{equation}
The normalized singlet coefficients in \eqref{eq:channel-direct-singlet} supply a factor $-1/\sqrt{(2J-1)(2J+1)}$ in each term of the magnetic sum.
Its sign cancels the minus sign from $L_{4z}$.
The remaining sum is
\begin{equation}
 \sum_{m=-(J-1)}^{J-1}(J^2-m^2)
 =\frac{J(2J-1)(2J+1)}{3}.
 \label{eq:channel-transition-magnetic-sum}
\end{equation}
Substituting this sum and the external spins into the neighboring and diagonal entries gives
\begin{equation}
 \begin{aligned}
 (T_\rho^{a,b})_{JJ}
 &=\frac{\rho^2}{2}+\frac{a^2+b^2-2}{4}
     -\frac{J(J+1)}2+\frac{ab\rho^2}{2J(J+1)},\\
 (T_\rho^{a,b})_{J,J-1}
 &=(T_\rho^{a,b})_{J-1,J}
   =\frac{\rho^2-J^2}{2}\,t_J(a,b).
 \end{aligned}
 \label{eq:channel-crossed-matrix-entries}
\end{equation}
At $J=0$, which requires $a=b=0$, each direct pair is a singlet and the cross contraction vanishes.
The diagonal entry is then $j_1(j_1+1)+j_4(j_4+1)=(\rho^2-1)/2$.
Entries outside the allowed spin ranges are zero.

One can also derive \eqref{eq:channel-crossed-matrix-entries} from \eqref{eq:channel-casimir-recoupling} using the Wigner $6j$ expression for the recoupling matrix~\cite{Varshalovich:1988}
\begin{equation}
 R_{JU}=(-1)^{j_2+j_3+2j_4+U}\sqrt{(2J+1)(2U+1)}
 \left\{\begin{matrix}j_1&j_2&J\\j_3&j_4&U\end{matrix}\right\}.
 \label{eq:channel-racah-basis}
\end{equation}
The phase follows the normalized singlets in \eqref{eq:invariant}.
The crossed spin $U$ must be allowed in both pairs $14$ and $23$.

The action on the direct-channel coefficients is therefore
\begin{equation}
 \mathbb Q_{14}f=2T_Lf+2fT_R-\Omega_{14}^2f.
 \label{eq:channel-crossed-action-on-array}
\end{equation}

We now return to $\mathbb Q_{14}\mathcal F_{14|23}$ in \eqref{eq:channel-common-local-channel} and express its spatial contractions in the same basis.
We first take nonzero transfer, $\Omega_{14}=k_1-k_4\ne0$.
Energy conservation gives $k_2-k_3=-\Omega_{14}\ne0$.
Orthogonality then gives $P_0H_{23}=0$, so the constant-scalar term in \eqref{eq:channel-common-local-channel} vanishes.
The vector and scalar contractions have the same coefficient.
We define their combined coefficients $M_{JJ'}$ by
\begin{equation}
 \begin{aligned}
 &\langle B_{14},B_{23}\rangle+\langle H_{14},H_{23}\rangle\\
 &\qquad=\frac{\cc}{\pi^2}\sum_{J,J'}M_{JJ'}\mathcal T^{12\mid34}_{JJ'}.
 \end{aligned}
 \label{eq:channel-combined-array-definition}
\end{equation}
To evaluate these coefficients, we use the cross-product identity
\begin{equation}
 \langle B_{14},B_{23}\rangle+\langle H_{14},H_{23}\rangle
 =\langle H_{12},H_{34}\rangle-\langle B_{12},B_{34}\rangle.
 \label{eq:channel-combined-contractions}
\end{equation}
The direct scalar contraction $\langle H_{12},H_{34}\rangle$ has coefficients $D_J\delta_{JJ'}/2$, while \eqref{eq:channel-direct-resolvent} determines the vector overlap.
Together they give
\begin{equation}
 \begin{aligned}
 M_{JJ'}={}&\frac{D_J}{2}\delta_{JJ'}\\
 &+\frac{2s+J(J+1)-J'(J'+1)}{4s}\,f_{JJ'}.
 \end{aligned}
 \label{eq:channel-combined-array}
\end{equation}

We now evaluate the remaining curl contraction.
Let $Z^\times$ and $Z$ denote the coefficients of $\langle H_{14},H_{23}\rangle$ in the crossed and direct bases, respectively.
In the normalization of \eqref{eq:channel-combined-array-definition}, we have
\begin{equation}
 \begin{aligned}
 \langle H_{14},H_{23}\rangle
 &=\frac{\cc}{\pi^2}\sum_{J,J'}Z_{JJ'}\mathcal T^{12\mid34}_{JJ'},\\
 \langle B_{14},B_{23}\rangle
 &=\frac{\cc}{\pi^2}\sum_{J,J'}(M-Z)_{JJ'}\mathcal T^{12\mid34}_{JJ'}.
 \end{aligned}
 \label{eq:channel-scalar-vector-arrays}
\end{equation}
The second line follows by subtracting the scalar contraction from the definition of $M$ in \eqref{eq:channel-combined-array-definition}.
The change of basis is $Z=R_LZ^\times R_R^{\mathsf T}$.
A scalar harmonic of degree $p$ has $U=U'=p/2$.
The left and right Casimir eigenvalues therefore agree wherever $Z^\times$ is nonzero.
Using \eqref{eq:channel-casimir-recoupling} gives
\begin{equation}
 \begin{aligned}
 T_LZ
 &=R_L\operatorname{diag}[U(U+1)]Z^\times R_R^{\mathsf T}\\
 &=R_LZ^\times\operatorname{diag}[U'(U'+1)]R_R^{\mathsf T}
 =ZT_R.
 \end{aligned}
 \label{eq:channel-scalar-intertwiner-proof}
\end{equation}
The changes of basis include the full allowed spin ranges, so the identity also holds for rectangular arrays and for the constant scalar.
Curl has eigenvalue $U'(U'+1)-U(U+1)$ on transverse harmonics by \eqref{eq:spins}.
Curl vanishes on gradient harmonics, for which $U=U'$, so the same expression applies.
Its insertion therefore acts on the overlap coefficients by right multiplication with $T_R$ minus left multiplication with $T_L$:
\begin{equation}
 \begin{aligned}
 \langle B_{14},CB_{23}\rangle
 &=\frac{\cc}{\pi^2}\sum_{J,J'}
   \bigl[(M-Z)T_R-T_L(M-Z)\bigr]_{JJ'}\mathcal T^{12\mid34}_{JJ'}\\
 &=\frac{\cc}{\pi^2}\sum_{J,J'}
   (MT_R-T_LM)_{JJ'}\mathcal T^{12\mid34}_{JJ'}.
 \end{aligned}
 \label{eq:channel-curl-array}
\end{equation}
The second line uses \eqref{eq:channel-scalar-intertwiner-proof}, so the scalar contribution cancels.
Substituting this curl contraction and \eqref{eq:channel-combined-array-definition} into \eqref{eq:channel-common-local-channel}, and cancelling the common normalization, gives
\begin{equation}
 \mathbb Q_{14}f^{14|23}
 =4s(MT_R-T_LM)+4(s^2+ab)M.
 \label{eq:channel-crossed-source-array}
\end{equation}

Subtracting \eqref{eq:channel-crossed-source-array} from the direct-channel contribution \eqref{eq:channel-crossed-action-on-array} gives the source
\begin{equation}
 \begin{aligned}
 k_1k_2k_3k_4\,\mathcal S
 \equiv{}&2T_L(f+2sM)+2(f-2sM)T_R\\
 &-\Omega_{14}^2f-4(s^2+ab)M.
 \end{aligned}
 \label{eq:channel-source-definition}
\end{equation}
We have all the expressions on the right hand side. Once we combine them,  all the off diagonal entries cancel very nicely. We find
\begin{align}
 \mathbb Q_{14}\mathcal K^{(1234)}&=\mathcal S,
 \qquad \Omega_{14}\ne0,
 \label{eq:channel-common-equation}\\
 \mathcal S_{JJ'}&=[4J(J+1)-4s^2-2]\delta_{JJ'}.
 \label{eq:channel-source-target-arrays}
\end{align}

For common helicity, the spin differences in each crossed pair are fixed by $\Omega_{14}/2$.
The angular-momentum triangle conditions therefore give $U,U'\ge|\Omega_{14}|/2$.
For nonzero transfer, every eigenvalue obeys
\begin{equation}
 2U(U+1)+2U'(U'+1)-\Omega_{14}^2
 \ge2|\Omega_{14}|>0.
 \label{eq:channel-common-uniqueness}
\end{equation}
The operator $\mathbb Q_{14}$ has no null vector, so the kernel equation has a unique solution.
At zero transfer, the crossed pairs can couple to $U=U'=0$, and the operator annihilates this constant-scalar component.
Its coefficient must then be fixed from the original channel, as we do in section~\ref{sec:channel-zero}.

\subsection{The common-helicity kernels}
\label{sec:channel-common-kernels}

\subsubsection{Nonzero transfer}
\label{sec:channel-common}

The complete channels give the kernel equation \eqref{eq:channel-common-equation}.
We now solve it by representing the same finite Casimir matrices as differential operators on rotation functions.
This allows us to determine all coefficients from overlaps with a single weight function.
We continue to use $a\ge|b|$ and first take $\Omega_{14}>0$.
Introduce $x=\cos^2(\vartheta/2)$ and the normalized rotation functions given by the Wigner $d$ matrix
\begin{equation}
 \begin{gathered}
 d^J_{mn}(\vartheta)=\langle J,m|e^{-\ii\vartheta J_y}|J,n\rangle,
 \qquad \phi_J^{m,n}(x)=\sqrt{2J+1}\,d^J_{mn}(\vartheta),\\
 \int_0^1\phi_J^{m,n}(x)\phi_L^{m,n}(x)\,\dd x=\delta_{JL}.
 \end{gathered}
 \label{eq:channel-rotation-basis}
\end{equation}
Here $x$ is an auxiliary angular variable.
We choose the rotation functions with magnetic labels
\begin{equation}
    m=a, \quad n=b
\end{equation}
where $a$ and $b$ are related to the signed pair frequencies $\Omega_{13}$ and $\Omega_{14}$ as in \eqref{eq:transfer}.
For these magnetic labels, the Wigner $d$-functions can be written in terms of Jacobi polynomials in our phase convention:
\begin{equation}
 \begin{aligned}
 d^J_{ab}(\vartheta)
 &=(-1)^{a-b}N_J(a,b)\,
 x^{(a+b)/2}(1-x)^{(a-b)/2}
 P_{J-a}^{(a-b,a+b)}(2x-1),\\
 N_J(a,b)^2
 &=\frac{\Gamma(J+a+1)\Gamma(J-a+1)}
         {\Gamma(J+b+1)\Gamma(J-b+1)}.
 \end{aligned}
 \label{eq:channel-jacobi-basis}
\end{equation}
To shorten the notation, we write $\phi_J=\phi_J^{a,b}$ below.
The rotation functions obey the standard $SU(2)$ Casimir equation
\begin{equation}
 \mathscr D=-\partial_x[x(1-x)\partial_x]
       +\frac{\Omega_{14}^2}{4x}+\frac{\Omega_{13}^2}{4(1-x)},
 \qquad \mathscr D\phi_J=J(J+1)\phi_J.
 \label{eq:channel-differential-casimir}
\end{equation}
To represent multiplication by $x$ in the same basis, define
\begin{equation}
 X_{LJ}:=\int_0^1\phi_L(x)\,x\,\phi_J(x)\,\dd x.
 \label{eq:channel-x-matrix-definition}
\end{equation}
Orthonormality then gives the expansion
\begin{equation}
 x\phi_J=\sum_L X_{LJ}\phi_L.
 \label{eq:channel-x-basis-expansion}
\end{equation}
The three-term recurrence for the Jacobi polynomials in \eqref{eq:channel-jacobi-basis}, with the normalization in \eqref{eq:channel-rotation-basis}, gives
\begin{equation}
 X_{JJ}=\frac12\left(1+\frac{ab}{J(J+1)}\right),\qquad
 X_{J,J-1}=\frac{t_J}{2}.
 \label{eq:channel-multiplication-matrix}
\end{equation}
All entries with $|J-L|>1$ vanish, so only admissible terms with $L=J-1,J,J+1$ contribute to \eqref{eq:channel-x-basis-expansion}.
At $J=a=b=0$, the diagonal entry is $X_{00}=1/2$.

We now construct the differential operators representing the crossed-pair Casimirs $T_L$ and $T_R$ in \eqref{eq:channel-crossed-action-on-array}.
They correspond to $\mathscr T_{s-1}$ and $\mathscr T_{s+1}$, respectively, and must satisfy
\begin{equation}
 \mathscr T_\rho\phi_J
   =\sum_{L=J_0}^{\rho-1}(T_\rho^{a,b})_{LJ}\phi_L,
 \qquad \rho=s-1,\ s+1.
 \label{eq:channel-matrix-function-dictionary}
\end{equation}
The two values of $\rho$ give the row and column ranges of the physical coefficient array.
We construct $\mathscr T_\rho$ from $\mathscr D$ and multiplication by $x$.
For a function $\psi(x)$, operator composition means
\begin{equation}
 (\mathscr D\circ x)\psi=\mathscr D(x\psi),\qquad
 (x\circ\mathscr D)\psi=x(\mathscr D\psi).
 \label{eq:channel-operator-composition}
\end{equation}
Applying $\mathscr D$ to the expansion \eqref{eq:channel-x-basis-expansion} multiplies the coefficient $X_{LJ}$ by $L(L+1)$.
When $\mathscr D$ acts before multiplication by $x$, the factor is $J(J+1)$.
The matrix element of $\mathscr D\circ x+x\circ\mathscr D$ is therefore $[J(J+1)+L(L+1)]X_{LJ}$.
Matching these entries to \eqref{eq:channel-crossed-matrix-entries} gives
\begin{equation}
 \begin{aligned}
 \mathscr T_\rho
 &=\rho^2x-\tfrac12(\mathscr D\circ x+x\circ\mathscr D)
                 +\frac{\Omega_{14}^2-2}{4}\\
 &=\partial_x[x^2(1-x)\partial_x]+(\rho^2-1)x
                 -\frac{\Omega_{13}^2x}{4(1-x)}.
 \end{aligned}
 \label{eq:channel-differential-crossed-casimir}
\end{equation}
The second line follows by expanding the derivatives.

Now we can construct a weighted overlap that satisfies \eqref{eq:channel-common-equation}.
Uniqueness will then identify it with the physical kernel.
We look for a scalar weight $w(x)$ such that
\begin{equation}
 \mathcal K^{(1234)}_{JJ'}
       =\int_0^1\phi_J(x)w(x)\phi_{J'}(x)\,\dd x.
 \label{eq:channel-weight-ansatz}
\end{equation}
Using \eqref{eq:channel-matrix-function-dictionary}, the left-hand side of the kernel equation becomes
\begin{equation}
 \begin{aligned}
 (\mathbb Q_{14}\mathcal K)_{JJ'}
 &=\int_0^1\! \dd x\,\bigl[
 2(\mathscr T_{s-1}\phi_J)w\phi_{J'}\\
 &\qquad+2\phi_Jw(\mathscr T_{s+1}\phi_{J'})
 -\Omega_{14}^2\phi_Jw\phi_{J'}\bigr].
 \end{aligned}
 \label{eq:channel-weighted-matrix-equation}
\end{equation}
Integrating the first term by parts moves $\mathscr T_{s-1}$ onto $w\phi_{J'}$.
The source is the overlap of $\phi_J$ with $(4\mathscr D-4s^2-2)\phi_{J'}$, by orthonormality.
We can therefore find the weight by requiring, for an arbitrary function $\psi(x)$,
\begin{equation}
 2\mathscr T_{s-1}(w\psi)+2w\mathscr T_{s+1}\psi
       -\Omega_{14}^2w\psi=(4\mathscr D-4s^2-2)\psi.
 \label{eq:channel-weight-operator-equation}
\end{equation}
We check the boundary term after determining $w$.
Matching the coefficients of $\psi''$ gives
\begin{equation}
 4x^2(1-x)w(x)=-4x(1-x),\qquad w(x)=-\frac1x.
 \label{eq:channel-weight-matching}
\end{equation}
The coefficients of $\psi'$ and $\psi$ also agree, giving the differential identity
\begin{equation}
 2\mathscr T_{s-1}\!\left(-\frac{\psi}{x}\right)
 -\frac2x\mathscr T_{s+1}\psi+\frac{\Omega_{14}^2}{x}\psi
 =(4\mathscr D-4s^2-2)\psi.
 \label{eq:channel-common-differential-identity}
\end{equation}
To justify the integration by parts, set $\psi=\phi_{J'}$ and first integrate over $\delta\le x\le1-\delta$.
We then take $\delta\to0^+$.
Using the Jacobi form \eqref{eq:channel-jacobi-basis}, the boundary term vanishes at $x=0$ as $x^{\Omega_{14}}$ and at $x=1$ as $(1-x)^{\Omega_{13}+1}$.
The finite spin spaces are preserved because the lower and upper neighboring entries vanish at their boundaries.
Orthonormality therefore gives \eqref{eq:channel-common-equation} with
\begin{equation}
 \mathcal K^{(1234)}_{JJ'}
       =-\int_0^1\frac{\phi_J^{a,b}(x)\phi_{J'}^{a,b}(x)}x\,\dd x,
 \qquad \Omega_{14}>0.
 \label{eq:channel-common-integral}
\end{equation}
The endpoint factors in \eqref{eq:channel-jacobi-basis} give an integrand proportional to $x^{\Omega_{14}-1}$ near zero, so this overlap converges, including at $\Omega_{14}=1$.
The positivity bound \eqref{eq:channel-common-uniqueness} makes it the unique physical solution.

To evaluate this overlap, take $\alpha=a-b\ge0$, $\beta=a+b>0$, $m=J_>-a$, and $n=J_<-a$.
Here $m$ and $n$ denote nonnegative polynomial degrees, with $m\ge n$.
We write $N_J=N_J(a,b)>0$ for the normalization in \eqref{eq:channel-jacobi-basis}.
Substituting the Jacobi representation into \eqref{eq:channel-common-integral} gives
\begin{equation}
 \begin{aligned}
 \mathcal K^{(1234)}_{JJ'}
 &=-\sqrt{(2J+1)(2J'+1)}\,N_JN_{J'}\\
 &\quad\times\int_0^1x^{\beta-1}(1-x)^\alpha
 P_m^{(\alpha,\beta)}(2x-1)P_n^{(\alpha,\beta)}(2x-1)\,\dd x.
 \end{aligned}
 \label{eq:channel-common-jacobi-overlap}
\end{equation}
The common phase $(-1)^{a-b}$ occurs twice and cancels.

For $n\ge1$, we separate the value of the lower-degree polynomial at $x=0$:
\begin{equation}
 P_n^{(\alpha,\beta)}(2x-1)
 =P_n^{(\alpha,\beta)}(-1)+xR_{n-1}(x).
 \label{eq:channel-common-polynomial-division}
\end{equation}
The quotient in this decomposition is
\begin{equation}
 R_{n-1}(x)=\frac{P_n^{(\alpha,\beta)}(2x-1)-P_n^{(\alpha,\beta)}(-1)}{x}.
 \label{eq:channel-common-polynomial-quotient}
\end{equation}
The numerator vanishes at $x=0$, so $R_{n-1}$ is a polynomial of degree $n-1$.
It is therefore a linear combination of $P_j^{(\alpha,\beta)}(2x-1)$ with $0\le j\le n-1<m$.
The factor $x$ in \eqref{eq:channel-common-polynomial-division} restores the Jacobi weight, and orthogonality gives
\begin{equation}
 \int_0^1x^\beta(1-x)^\alpha
 P_m^{(\alpha,\beta)}(2x-1)R_{n-1}(x)\,\dd x=0.
 \label{eq:channel-common-quotient-orthogonality}
\end{equation}
For $n=0$, the polynomial is constant and the quotient term is absent.
The remaining integral contains only $P_m^{(\alpha,\beta)}$ and is multiplied by the endpoint value $P_n^{(\alpha,\beta)}(-1)=(-1)^n(\beta+1)_n/n!$.

To evaluate this integral, we use Rodrigues' formula in the variable $x$:
\begin{equation}
 x^\beta(1-x)^\alpha P_m^{(\alpha,\beta)}(2x-1)
 =\frac{(-1)^m}{m!}\frac{\dd^m}{\dd x^m}
 \bigl[x^{m+\beta}(1-x)^{m+\alpha}\bigr].
 \label{eq:channel-common-rodrigues}
\end{equation}
After $m$ integrations by parts, the derivatives act on $1/x$.
The boundary terms vanish as $x^\beta$ at zero and at least as $(1-x)^{\alpha+1}$ at one, since $\beta>0$ and $\alpha\ge0$.
Using $\dd^m(x^{-1})/\dd x^m=(-1)^m m!x^{-m-1}$, we obtain
\begin{equation}
 \begin{aligned}
 &\int_0^1x^{\beta-1}(1-x)^\alpha P_m^{(\alpha,\beta)}(2x-1)\,\dd x\\
 &\quad=\frac1{m!}\int_0^1\left(\frac{\dd^m}{\dd x^m}\frac1x\right)
 x^{m+\beta}(1-x)^{m+\alpha}\,\dd x\\
 &\quad=(-1)^m\int_0^1x^{\beta-1}(1-x)^{m+\alpha}\,\dd x\\
 &\quad=(-1)^m\mathrm B(\beta,m+\alpha+1),
 \end{aligned}
 \label{eq:channel-common-single-moment}
\end{equation}
where $\mathrm B$ is the Euler beta function.
Multiplying by the endpoint value of $P_n^{(\alpha,\beta)}$ gives
\begin{equation}
 \int_0^1x^{\beta-1}(1-x)^\alpha
 P_m^{(\alpha,\beta)}(2x-1)P_n^{(\alpha,\beta)}(2x-1)\,\dd x
 =(-1)^{m+n}\frac{(\beta+1)_n}{n!}\mathrm B(\beta,m+\alpha+1).
 \label{eq:channel-common-bilinear-moment}
\end{equation}

To restore the normalization factors, we first express this coefficient in Gamma functions:
\begin{equation}
 \frac{(\beta+1)_n}{n!}\mathrm B(\beta,m+\alpha+1)
 =\frac1\beta
 \frac{\Gamma(J_<+b+1)}{\Gamma(J_<-a+1)}
 \frac{\Gamma(J_>-b+1)}{\Gamma(J_>+a+1)}.
 \label{eq:channel-common-gamma-moment}
\end{equation}
The first Gamma ratio, multiplied by $N_{J_<}$, gives $\sqrt{\mathsf w_{J_<}}$, with $\mathsf w_J$ defined below.
The second ratio, multiplied by $N_{J_>}$, gives $1/\sqrt{\mathsf w_{J_>}}$.
The phase satisfies $(-1)^{m+n}=(-1)^{m-n}=(-1)^{J-J'}$, since $n$ is an integer.
Using $\beta=\Omega_{14}$ in \eqref{eq:channel-common-jacobi-overlap}, we obtain
\begin{equation}
 \begin{aligned}
 \mathcal K^{(1234)}_{JJ'}
 &=-\frac{(-1)^{J-J'}}{\Omega_{14}}\sqrt{(2J+1)(2J'+1)}
             \sqrt{\frac{\mathsf w_{J_<}}{\mathsf w_{J_>}}},\\
 \mathsf w_J&=\frac{\Gamma(J+a+1)\Gamma(J+b+1)}
                 {\Gamma(J-a+1)\Gamma(J-b+1)}.
 \end{aligned}
 \label{eq:channel-common-green}
\end{equation}
The Casimir matrices in \eqref{eq:channel-crossed-matrix-entries} and the source in \eqref{eq:channel-source-target-arrays} are invariant under $a\leftrightarrow b$ and $(a,b)\mapsto(-a,-b)$.
For $\Omega_{14}=a+b\ne0$, these symmetries take $(a,b)$ to $(J_0,|\Omega_{14}|-J_0)$ in the range $a\ge |b|$ used above.
The solution is unique by \eqref{eq:channel-common-uniqueness}, so \eqref{eq:common-nonzero} holds for either sign of the transfer.

\subsubsection{Zero transfer}
\label{sec:channel-zero}

At $\Omega_{14}=0$, one has $k_1=k_4$, $k_2=k_3$, and $b=-a$.
We first take $a\ge0$ and write $n=|a|$ for the fixed spin difference.
The Jacobi representation \eqref{eq:channel-jacobi-basis} gives
\begin{equation}
 N_J(a,-a)=1,\qquad
 v_J:=\phi_J^{a,-a}(0)=(-1)^{J+n}\sqrt{2J+1},
 \label{eq:channel-zero-endpoint}
\end{equation}
since $P_{J-n}^{(2n,0)}(-1)=(-1)^{J-n}$.
Taking the product of two endpoint values gives
\begin{equation}
 \Xi_{JJ'}:=v_Jv_{J'}=(-1)^{J-J'}\sqrt{(2J+1)(2J'+1)},\qquad
 \mathbb Q_{14}\Xi=0.
 \label{eq:channel-null-array}
\end{equation}
The differential operator \eqref{eq:channel-differential-crossed-casimir} vanishes at $x=0$ on these regular rotation functions.
Its matrix representation \eqref{eq:channel-matrix-function-dictionary} therefore annihilates the endpoint vector.
The spectrum \eqref{eq:channel-pair-spectrum} has only one zero eigenvalue at zero transfer, namely $U=U'=0$.
Thus $\Xi$ represents the constant scalar in the $12|34$ basis.

The physical source now includes the $P_0$ term in \eqref{eq:channel-common-local-channel}.
The constant harmonic is $Y_0=1/(\sqrt2\pi)$, and the norm \eqref{eq:modes} gives a factor $k_i$ for each matching incoming and outgoing spatial mode.
Expanding the resulting mode Kronecker deltas in the singlets \eqref{eq:invariant} gives
\begin{equation}
 \begin{aligned}
 \langle H_{14},P_0H_{23}\rangle
 &=\frac1{2\pi^2}
   \left(\int_{S^3}H_{14}\,\dd V\right)
   \left(\int_{S^3}H_{23}\,\dd V\right)\\
 &=\frac{\cc k_1k_2}{2\pi^2}
   \sum_{JJ'}\Xi_{JJ'}\mathcal T^{12\mid34}_{JJ'}.
 \end{aligned}
 \label{eq:channel-zero-scalar-overlap}
\end{equation}
Since $k_1k_2=s^2-a^2$, its coefficients $Z_0$, with normalization $\cc/\pi^2$, obey
\begin{equation}
 Z_0=\frac{s^2-a^2}{2}\Xi,\qquad
 \frac{4(s^2+ab)}{k_1k_2k_3k_4}Z_0=2\Xi.
 \label{eq:channel-combined-constant-correction}
\end{equation}
Retaining the projector $P_0$ in \eqref{eq:channel-common-local-channel} changes \eqref{eq:channel-crossed-source-array} to
\begin{equation}
 \mathbb Q_{14}f^{14|23}
 =4s(MT_R-T_LM)+4(s^2+ab)(M-Z_0).
 \label{eq:channel-zero-crossed-source}
\end{equation}
The ordered kernel in \eqref{eq:channel-ordered-array} subtracts $f^{14|23}$, so the $Z_0$ term enters with a positive sign.
The remaining terms give $\mathcal S$ as defined in \eqref{eq:channel-source-definition}, hence
\begin{equation}
 \mathbb Q_{14}\mathcal K^{(1234)}
 =\mathcal S+\frac{4(s^2+ab)}{k_1k_2k_3k_4}Z_0.
 \label{eq:channel-zero-source-correction}
\end{equation}
Using \eqref{eq:channel-combined-constant-correction}, we obtain the zero-transfer channel equation
\begin{equation}
 \mathbb Q_{14}\mathcal K^{(1234)}=\mathcal S+2\Xi.
 \label{eq:channel-projected-equation}
\end{equation}

The overlap \eqref{eq:channel-common-integral} has a logarithmic divergence at zero transfer.
Subtracting its endpoint value defines the finite part
\begin{equation}
 \mathcal K^{\rm fp}_{JJ'}
 =-\int_0^1\frac{\phi_J^{a,-a}(x)\phi_{J'}^{a,-a}(x)-\Xi_{JJ'}}x\,\dd x.
 \label{eq:channel-common-finite-part}
\end{equation}
The same integration by parts now has a nonzero lower boundary term.
With $u=\phi_J^{a,-a}$ and $\psi=\phi_{J'}^{a,-a}$, it is
\begin{equation}
 2\left[x^2(1-x)\left\{
 u'\left(-\frac\psi x\right)-u\left(-\frac\psi x\right)'\right\}\right]_0^1
 =2\Xi_{JJ'}.
 \label{eq:channel-zero-boundary-term}
\end{equation}
The expression inside the brackets tends to $-\Xi_{JJ'}$ at zero and vanishes at one.
Since $\mathbb Q_{14}\Xi=0$, subtracting the logarithmic term does not change the action of the pair operator.
The differential identity therefore gives $\mathbb Q_{14}\mathcal K^{\rm fp}=\mathcal S+2\Xi$, as required by the physical source.
The symmetry of $\mathbb Q_{14}$ then implies that the total source is orthogonal to its zero mode $\Xi$.

To evaluate the finite integral, use the polynomial division and orthogonality in \eqref{eq:channel-common-polynomial-division}--\eqref{eq:channel-common-quotient-orthogonality}, now with $\beta=0$.
Only the endpoint value $(-1)^{J_<-n}$ of the lower-degree polynomial contributes.
With $m=J_>-n$ and $N_J=1$, the overlap reduces to
\begin{equation}
 \begin{aligned}
 \mathcal K^{\rm fp}_{JJ'}
 &=-(-1)^{J_<-n}\sqrt{(2J+1)(2J'+1)}\\
 &\quad\times\int_0^1
 \frac{(1-x)^{2n}P_m^{(2n,0)}(2x-1)-(-1)^m}{x}\,\dd x.
 \end{aligned}
 \label{eq:channel-zero-moment-reduction}
\end{equation}
We keep the second Jacobi parameter equal to zero and first integrate with weight $x^{\nu-1}$, where $\nu>0$.
Applying Rodrigues' formula \eqref{eq:channel-common-rodrigues} and integrating by parts transfers $m$ derivatives onto $x^{\nu-1}$.
These derivatives give $(-1)^m(1-\nu)_m x^{\nu-m-1}$, so
\begin{equation}
 \begin{aligned}
 &\int_0^1x^{\nu-1}(1-x)^{2n}P_m^{(2n,0)}(2x-1)\,\dd x\\
 &\quad=(-1)^m\frac{(1-\nu)_m}{m!}\mathrm B(\nu,m+2n+1).
 \end{aligned}
 \label{eq:channel-zero-regulated-moment}
\end{equation}
As $\nu\to0^+$, the two factors have the expansions
\begin{equation}
 \begin{aligned}
 \frac{(1-\nu)_m}{m!}&=1-\nu H_m+O(\nu^2),\\
 \mathrm B(\nu,m+2n+1)&=\frac1\nu-H_{m+2n}+O(\nu).
 \end{aligned}
 \label{eq:channel-zero-regulator-expansion}
\end{equation}
The endpoint term in \eqref{eq:channel-zero-moment-reduction} integrates to $(-1)^m/\nu$ with the same weight.
Subtracting it cancels the pole and makes the integral convergent at $\nu=0$, giving
\begin{equation}
 \int_0^1\frac{(1-x)^{2n}P_m^{(2n,0)}(2x-1)-(-1)^m}{x}\,\dd x
 =-(-1)^m(H_m+H_{m+2n}).
 \label{eq:channel-zero-jacobi-moment}
\end{equation}
The expansions also hold at $m=0$, with $H_0=0$ as in \eqref{eq:harmonic-numbers}.
Since $m=J_>-n$ and the endpoint phases combine to $(-1)^{J-J'}$, the finite part is $\mathcal K^{\rm fp}_{JJ'}=\Xi_{JJ'}L_{J_>}$.
The one-dimensional null space leaves a single constant undetermined:
\begin{equation}
 \mathcal K^{(1234)}_{JJ'}(C)
 =\Xi_{JJ'}[L_{\max(J,J')}-C],\qquad
 L_J=H_{J+n}+H_{J-n}.
 \label{eq:channel-common-zero-family}
\end{equation}

To determine $C$, we project the original $14|23$ channel onto zero left spin, $U=0$.
A scalar harmonic would then have $U'=0$, but this constant mode is excluded.
For transverse vectors, \eqref{eq:spins} gives $|U-U'|=1$, so only $U'=1$ remains.
We select $U=0$ by contracting the rows with the endpoint vector $v_J$, which obeys $T_Lv=0$.
For any coefficient array $F$, define
\begin{equation}
 \widehat F_{J'}:=\sum_{J=n}^{s-2}v_JF_{JJ'},\qquad
 N_L:=\sum_{J=n}^{s-2}v_J^2=(s-1)^2-n^2.
 \label{eq:channel-zero-left-projection}
\end{equation}
The surviving right spin has Casimir eigenvalue $U'(U'+1)=2$, hence
\begin{equation}
 \widehat f^{14|23}T_R=2\widehat f^{14|23}.
 \label{eq:channel-zero-projected-crossed}
\end{equation}

Consider the highest column, $J'=s$.
The direct-channel coefficients \eqref{eq:channel-common-direct-bands} have only three bands and $J\le s-2$, so $f^{12|34}_{J,s}=0$.
The diagonal source also vanishes in this column, while $\max(J,s)=s$ throughout the projected kernel.
Using \eqref{eq:channel-common-zero-family} and projecting \eqref{eq:channel-projected-equation} therefore gives
\begin{equation}
 \widehat f^{12|34}_s=0,\qquad
 \widehat{\mathcal K}_s=N_Lv_s(L_s-C),\qquad
 (\widehat{\mathcal K}T_R)_s=N_Lv_s.
 \label{eq:channel-zero-highest-column}
\end{equation}
Substituting the channel difference \eqref{eq:channel-ordered-array}, with $k_1k_2k_3k_4=(s^2-n^2)^2$, into \eqref{eq:channel-zero-projected-crossed} now yields
\begin{equation}
 (\widehat f^{12|34}T_R)_s
 =(s^2-n^2)^2N_Lv_s[1-2(L_s-C)].
 \label{eq:channel-zero-endpoint-balance}
\end{equation}
Only the entry $f^{12|34}_{s-2,s-1}$ contributes on the left, because $T_R$ is tridiagonal.
The band formula \eqref{eq:channel-common-direct-bands} and the Casimir entries \eqref{eq:channel-crossed-matrix-entries} both apply at zero transfer.
Setting $b=-a$ gives
\begin{equation}
 \begin{aligned}
 f^{12|34}_{s-2,s-1}
 &=-4s^2N_L\sqrt{\frac{2s-1}{2s-3}},\\
 (T_R)_{s-1,s}
 &=\frac{s^2-n^2}{2s}\sqrt{\frac{2s+1}{2s-1}}.
 \end{aligned}
 \label{eq:channel-zero-endpoint-entries}
\end{equation}
Since $v_{s-2}/v_s=\sqrt{(2s-3)/(2s+1)}$, the square roots cancel:
\begin{equation}
 \begin{aligned}
 (\widehat f^{12|34}T_R)_s
 &=v_{s-2}f^{12|34}_{s-2,s-1}(T_R)_{s-1,s}\\
 &=-2s(s^2-n^2)N_Lv_s.
 \end{aligned}
 \label{eq:channel-zero-endpoint-product}
\end{equation}
Equating this result with \eqref{eq:channel-zero-endpoint-balance} fixes the constant:
\begin{equation}
 \begin{aligned}
 L_s-C&=\frac12+\frac{s}{s^2-n^2},\\
 C_s(a)&=H_{s+a}+H_{s-a}-\frac12-\frac{s}{s^2-a^2}.
 \end{aligned}
 \label{eq:channel-zero-constant}
\end{equation}
At $b=-a$, the channel coefficients depend on $a^2$, so the result extends to either sign of $a$.
The physical kernel is therefore
\begin{equation}
 \mathcal K^{(1234)}_{JJ'}
 =\Xi_{JJ'}\bigl[H_{\max(J,J')+|a|}
                  +H_{\max(J,J')-|a|}-C_s(a)\bigr].
 \label{eq:channel-common-zero-fixed}
\end{equation}

\subsection{The BCJ-like relation}
\label{sec:channel-bcj}

We now derive the BCJ-like relation \eqref{eq:bcj-amplitudes} directly from the complete channels.
On a four-point invariant, the total left and right angular momenta vanish.
Together with frequency conservation, this gives
\begin{equation}
 \sum_{r=2}^4(\mathbf L_1+\mathbf L_r)^2=\sum_i\mathbf L_i^2,
 \qquad \sum_{r=2}^4\Omega_{1r}^2=\sum_i\omega_i^2.
 \label{eq:channel-bcj-conservation-identities}
\end{equation}
The first identity also holds in the right $SU(2)$ factor.
Using the external spins in \eqref{eq:spins}, we obtain
\begin{equation}
 \begin{aligned}
 \mathbb Q_{12}+\mathbb Q_{13}+\mathbb Q_{14}
 &=\sum_{i=1}^4\left[2j_i(j_i+1)+2j'_i(j'_i+1)-\omega_i^2\right]\\
 &=0.
 \end{aligned}
 \label{eq:channel-bcj-kinetic-sum}
\end{equation}
The ordered-channel combinations in \eqref{eq:ddm} then give
\begin{equation}
 \begin{aligned}
 &\mathbb Q_{12}A(1234)-\mathbb Q_{13}A(1324)\\
 &\qquad=-\tfrac12\bigl(\mathbb Q_{12}\mathcal F_{12|34}-\mathbb Q_{13}\mathcal F_{13|24}
  +\mathbb Q_{14}\mathcal F_{14|23}\bigr).
 \end{aligned}
 \label{eq:channel-bcj-channel-reduction}
\end{equation}

To evaluate the three terms, define
\begin{equation}
 \begin{aligned}
 D_{ij|kl}&=(h_i+h_j)(h_k+h_l)+\Omega_{ij}^2,\\
 W_{ij|kl}&=(\omega_j-\omega_i)(\omega_l-\omega_k)
                       -(h_i-h_j)(h_k-h_l).
 \end{aligned}
 \label{eq:channel-channel-coefficients}
\end{equation}
Applying the pair kinetic operator to the complete channel and using the Hodge identity gives
\begin{equation}
 \begin{aligned}
 \frac{\mathbb Q_{ij}\mathcal F_{ij|kl}}{\pi g^2}
 ={}&\left(\sum_r h_r\right)\langle B_{ij},CB_{kl}\rangle
       +D_{ij|kl}\langle B_{ij},B_{kl}\rangle\\
 &+W_{ij|kl}\langle H_{ij},(1-P_0)H_{kl}\rangle.
 \end{aligned}
 \label{eq:channel-local-channel}
\end{equation}
The cancellation of the exchange denominators and scalar Green function is shown in appendix~\ref{app:channel-local-proof}.
The remaining terms involve only local contractions and the constant-scalar projector $P_0$.

We first consider the curl terms and identify one-forms with their metric-dual vectors.
For two divergence-free fields, the curl of their cross product is minus their Lie bracket:
\begin{equation}
 C(u\times v)=-[u,v],\qquad
 [u,v]=(u\cdot\nabla)v-(v\cdot\nabla)u.
 \label{eq:channel-bcj-vector-bracket}
\end{equation}
For the three pairings, define
\begin{equation}
 \begin{aligned}
 \mathcal V={}&\mathcal E_2\times CB_{34}
       -\mathcal E_3\times CB_{24}
       +\mathcal E_4\times CB_{23},\\
 C\mathcal V={}&[\mathcal E_2,[\mathcal E_3,\mathcal E_4]]
       -[\mathcal E_3,[\mathcal E_2,\mathcal E_4]]
       +[\mathcal E_4,[\mathcal E_2,\mathcal E_3]]=0.
 \end{aligned}
 \label{eq:channel-bcj-curl-jacobi}
\end{equation}
The last equality is the Jacobi identity.
Integrating curl by parts on $S^3$ and using $C\mathcal E_1=h_1\mathcal E_1$, with $h_1=\lambda_1k_1\ne0$ by \eqref{eq:modes}, gives
\begin{equation}
 \begin{aligned}
 &\langle B_{12},CB_{34}\rangle
 -\langle B_{13},CB_{24}\rangle
 +\langle B_{14},CB_{23}\rangle\\
 &\quad=\langle\mathcal E_1,\mathcal V\rangle
 =\frac1{h_1}\langle C\mathcal E_1,\mathcal V\rangle
 =\frac1{h_1}\langle\mathcal E_1,C\mathcal V\rangle=0.
 \end{aligned}
 \label{eq:channel-bcj-integrated-jacobi}
\end{equation}
The coefficient $\sum_rh_r$ is the same in all three channels, so their curl contributions cancel.

For the algebraic terms, the cross-product identity
\begin{equation}
 (u\times v)\cdot(w\times z)
 =(u\cdot w)(v\cdot z)-(u\cdot z)(v\cdot w)
 \label{eq:channel-bcj-cross-product}
\end{equation}
expresses each vector contraction as a difference of scalar contractions.
In \eqref{eq:channel-bcj-channel-reduction}, the coefficients of $\langle H_{12},H_{34}\rangle$, $\langle H_{13},H_{24}\rangle$, and $\langle H_{14},H_{23}\rangle$ vanish separately:
\begin{equation}
 \begin{aligned}
 W_{12|34}-D_{13|24}+D_{14|23}&=0,\\
 D_{12|34}-W_{13|24}-D_{14|23}&=0,\\
 -D_{12|34}+D_{13|24}+W_{14|23}&=0.
 \end{aligned}
 \label{eq:channel-bcj-algebraic-jacobi}
\end{equation}
These equalities follow by substituting \eqref{eq:channel-channel-coefficients} and using $\sum_i\omega_i=0$.
Only the constant-scalar projector remains:
\begin{equation}
 \begin{aligned}
 &\mathbb Q_{12}A(1234)-\mathbb Q_{13}A(1324)\\
 &\quad=-\frac{\pi g^2}{2}\Big[
      -W_{12|34}\langle H_{12},P_0H_{34}\rangle
      +W_{13|24}\langle H_{13},P_0H_{24}\rangle
      -W_{14|23}\langle H_{14},P_0H_{23}\rangle\Big].
 \end{aligned}
 \label{eq:channel-bcj-projector-remainder}
\end{equation}
For $\epsilon=(+,+,-,-)$, orthogonality gives
\begin{equation}
 \begin{aligned}
 \langle H_{13},P_0H_{24}\rangle
 &=\frac{k_1k_2}{V_{S^3}}\delta^{\rm mode}_{13}\delta^{\rm mode}_{24},\\
 \langle H_{14},P_0H_{23}\rangle
 &=\frac{k_1k_2}{V_{S^3}}\delta^{\rm mode}_{14}\delta^{\rm mode}_{23}.
 \end{aligned}
 \label{eq:channel-bcj-projector-overlaps}
\end{equation}
On their respective supports, $W_{13|24}=W_{14|23}=4k_1k_2$.
The $12|34$ average can be nonzero only when $k_1=k_2$ and $\lambda_1=\lambda_2$, which makes $W_{12|34}=0$.
Using $V_{S^3}=2\pi^2$ gives \eqref{eq:bcj-amplitudes}, including both zero-transfer sectors and their intersection.

\begingroup
\def\be{\begin{equation}}
\def\ee{\end{equation}}
\newcommand{\TomChange}[1]{{#1}}
\section{Flat limit: coordinates and wavefunctions}
\label{sec:joint-flat-waves}
We choose the observer located at the North pole. We are interested in the scattering processes probing her neighborhood with the wavefunctions of  colliding particles characterized by high frequencies and short wavelengths, as measured in the units of de Sitter radius $\ell$. In addition, the wavefunctions should be localized in observer's neighborhood, within invariant distances much smaller than $\ell$, i.e.\ they should carry low angular momenta. We want to show that for the low angular momentum pulses
consisting of high frequency and large wavenumber Fourier components, these processes can be described by the gluon scattering amplitudes evaluated in flat Minkowski spacetime.  To some extent, this problem has been discussed before in Ref.\cite{Lindsay:2025chz}. In this section, we address it in a systematic way. We use Cartesian normal coordinates to describe the neighborhood of the North pole. Then we compare the large radius limit of a one form describing gauge bosons on the three-sphere with a Cartesian wave. Finally, we construct the wavepackets corresponding to spherical waves describing the angular momentum eigenstates in flat space.

In the Hopf coordinates of \eqref{eq:hopf}, the North pole is at $\chi=\theta=0$. With the origin chosen at the North pole, the Cartesian normal coordinates $x^i$ cover the entire $S^3$ minus the South pole. Explicit expressions  for ${\bm x}(\Omega)=(x^1(\Omega),x^2(\Omega),x^3(\Omega))$  can be found in Appendix~\TomChange{\hyperref[eq:flat-limit-exact-hopf-rnc]{\ref*{app:hopf-normal-coordinates}}}. Close to the origin,
\begin{equation}
 x^1=\ell\chi\cos\varphi+O(r^3/\ell^2),\qquad
 x^2=\ell\chi\sin\varphi+O(r^3/\ell^2),\qquad
 x^3=-\ell\theta+O(r^3/\ell^2).
 \label{eq:flat-limit-rnc-hopf-frame}
\end{equation}
Thus $\varphi$ becomes the azimuth in the local $(x^1,x^2)$ plane,
whereas increasing $\theta$ points along negative $x^3$ \cite{Lindsay:2025chz}.  The first
corrections are of order $r^3/\ell^2$, where $r$ is the geodesic distance to the origin.

Writing the inverse map as $\Omega_{\ell}(\bm x)=(\chi(x),\theta(x),\varphi(x))$, see Appendix~\TomChange{\hyperref[eq:flat-limit-rnc-hopf-inverse]{\ref*{app:hopf-normal-coordinates}}}, the one-form  fields compared
with Cartesian waves are
\begin{equation}
 E^{\lambda}_{klm,a}(\bm x)
 =\frac{\partial\Omega^i_\ell}{\partial x^a}
 E^{\lambda}_{klm,i}\big(\Omega_\ell(\bm x)\big).
 \label{eq:flat-limit-mode-pullback}
\end{equation}
\renewcommand{\dd}{d}
In the physical orthonormal Hopf coframe
$e^{\hat\chi}_\ell=\ell\dd\chi$,
$e^{\hat\theta}_\ell=\ell\cos\chi\dd\theta$,
$e^{\hat\varphi}_\ell=\ell\sin\chi\dd\varphi$, their component
conversion is
\begin{equation}
 \begin{pmatrix}E_1\\E_2\\E_3\end{pmatrix}
 =
 \left[
 \begin{pmatrix}
  \cos\varphi&0&-\sin\varphi\\
  \sin\varphi&0& \cos\varphi\\
  0&-1&0
 \end{pmatrix}
 +O(r^2/\ell^2)
 \right]
 \begin{pmatrix}E_{\hat\chi}\\E_{\hat\theta}\\E_{\hat\varphi}\end{pmatrix}.
 \label{eq:flat-limit-hopf-cartesian-components}
\end{equation}

At finite radius, the vector wavenumbers are
\be q=\frac{k}{\ell}\ee
In the first step, starting from the harmonic one-forms $E_{klm}^\lambda$, we will construct the wavefunctions describing polarized gluon plane waves (pulled back to Cartesian normal coordinates) with fixed ``linear momentum'' $\bm q$, in the limit of $\ell\to\infty$, $k\to\infty$, while keeping $q$ fixed. In order to introduce  momentum directions $\bm n$, we transform one-forms from the $SU(2)\times SU(2)'$ basis to the $SU(2)$ angular momentum basis:
\be {\cal E}^\lambda_{qLM}(\bm x)\,=\TomChange{\frac1{\sqrt{k}}}\sum_{\TomChange{\nu,\nu'}}U_{LM,\nu\nu'}^{k,\lambda}E^\lambda_{k\TomChange{,\,\nu+\nu',\,\nu-\nu'}}(\Omega_\ell(\bm x))\ ,\label{hang1}\ee\vskip -2mm
\noindent where
 \be U_{LM,\nu\nu'}^{k,\lambda}=
 \ii^{L-M}(-1)^{j'-\nu'}
 \langle j\nu,j'(-\nu')|LM\rangle\qquad\Big(j=\frac{k-1-\lambda}{2},\quad
 j'=\frac{k-1+\lambda}{2}\Big).\label{hang2}
\ee
Note that the angular momentum is constrained by $1\le L\le k-1$, while $-L
\le M\le L$. Next, we construct the linear combination
\begin{equation}
\Psi^\lambda_{\bm q}(\bm x)
 =\frac1q\sum_{LM}\ii^L
 C^\lambda_{LM}(\bm n)\,{\cal E}^\lambda_{qLM}(\bm x),
 \label{eq:joint-flat-directional-sum}
\end{equation}
with the coefficients
\begin{equation}
 C^\lambda_{LM}(\bm n)
 =\sqrt{\frac{2L+1}{4\pi}}
 D^{L}_{M\lambda}(\phi_q,\vartheta_q,0)
 =\sqrt{\frac{2L+1}{4\pi}}
 e^{-\ii M\phi_q}d^L_{M\lambda}(\vartheta_q),
 \label{eq:flat-limit-directional-coefficient}
\end{equation}
with the Wigner matrices $D^L_{M\lambda}$ depending on the azimuthal and polar angles  $\phi_q$ and $\vartheta_q$ of $\bm n$, respectively.
By using explicit expressions for the harmonic one-forms, one can show that in the limit of $\ell\to\infty$, $k\to\infty$,
\begin{equation} \Psi^\lambda_{\bm q}(\bm x)\to
 \frac{\bm\epsilon^\lambda(\bm n)
 e^{\ii\bm q\cdot\bm x}}{(2\pi)^{3/2}},
 \label{eq:flat-limit-vector-plane-wave}
\end{equation}
with the polarization vectors
\be \bm\epsilon^\lambda=(\bm e_{\vartheta_q}+\ii\lambda\bm e_{\phi_q})/\sqrt2 \qquad~~
(\ii\bm q\times\bm\epsilon^\lambda=\lambda q\bm\epsilon^\lambda).\ee
In this limit, $q$ is quantized, with dense spacing $\Delta q=\ell^{-1}$.

Starting from the plane waves, we can construct localized wavepackets with low angular momentum content. The wavepacket is defined by choosing the profile function $F^\lambda(\bm q)=F^\lambda(q,\bm n)$, or alternatively by
\begin{equation}
 F^{\lambda}_{LM}(q)
 =\int d\Omega_q\,
      C^{\lambda}_{LM}(\bm n)F^\lambda(q,\bm n),\ee
      The inverse relation is
      \be
 F^\lambda(\bm{ q})
 =\sum_{LM}F^{\lambda}_{LM}(q)
                  C^{\lambda*}_{LM}(\bm n).\label{fq}
\ee
We also define
\be
F^{\lambda}_{klm}
 =\sqrt{\Delta q}\,q
 \sum_{L=1}^{k-1}\sum_{M=-L}^{L}\ii^{L}
 F^\lambda_{LM}(q) 
 \,U_{LM,\nu\nu'}^{k,\lambda} \qquad (l=\nu+\nu',\,
 m=\nu-\nu')\ .\label{eq:joint-flat-packet}\ee
 The function describing a wavepacket with the angular momentum content controlled by $F^{\lambda}_{LM}(q)$ is
\be
\Psi^\lambda_{F({\bm q})}(\bm x)=\sum_{klm}F^{\lambda}_{klm}\TomChange{\frac1{\sqrt{\ell k}}}E^\lambda_{klm}(\Omega_\ell(\bm x)).
\ee
In the  $\ell\to\infty$, $k\to\infty$ limit,
\begin{equation} \Psi^\lambda_{F({\bm q})}(\bm x)\to
 \int\!\!\frac{d^3q}{(2\pi)^{3/2}}F({\bm q}){\bm\epsilon^\lambda(\bm n)
 \, e^{\ii\bm q\cdot\bm x}},
\ee
with the sum over $k$ replaced by the integration over the magnitude $|\bm q|=q$.

To discuss the flat limit, we form packet  amplitudes by multiplying each external leg $a$, labeled by $k_a,l_a,m_a$, by $F^{a}_{k_al_am_a}$ or its complex conjugate, depending whether it is an \TomChange{incoming or outgoing} one, and summing over the labels. 
\section{Flat limit of the three-gluon amplitude}
\label{sec:joint-flat-three}
Three-gluon amplitudes factorize as
\be {\cal M}_3=\TomChange{-\ii g f^{a_1a_2a_3}}A_3^{\bm\lambda,\bm\varepsilon}[(j_a,\nu_a)(j'_a,\nu'_a)]\,T_3(K)\ ,\label{fact}\ee
where 
 \be A_3^{\bm\lambda,\bm\varepsilon}[(j_a,\nu_a)(j'_a,\nu'_a)]=\frac{\TomChange{2\eta^\lambda_{123}\eta^{\rm cc}_{123}\Lambda_{123}}\mathsf{S}_{\TomChange{123}}}{\pi}\sqrt{\TomChange{\Lambda_{123}}^2-1}
\left( {j_1\atop\TomChange{\mu_1}}\,  {j_2\atop\TomChange{\mu_2}} \, {j_3\atop\TomChange{\mu_3}}\right)
\left( {j'_1\atop\TomChange{\mu'_1}}\,  {j'_2\atop\TomChange{\mu'_2}} \, {j'_3\atop\TomChange{\mu'_3}}\right)\ \label{ire}\ee
originates from the spatial integral over $S^3$\TomChange{ in Eqs.(\ref{eq:cubic}) and (\ref{eq:vector-overlap})} and
\be T_3(K)=\TomChange{\int_{-\pi/2}^{\pi/2}dt\,e^{-\ii Kt}=\begin{cases}2\sin(\pi K/2)/K,&K\ne0,\\ \pi,&K=0,\end{cases}\qquad K=\sum_a\omega_a}\label{eq:joint-flat-strip-time}\ee
originates from the time integration. As shown in \TomChange{Eq.(\ref{eq:three-zero})}, there is no common support for the two factors in the allowed set of quantum numbers, therefore all three-gluon amplitudes vanish in global de Sitter spacetime. The same result holds in flat Minkowski spacetime: three-gluon amplitudes vanish as a consequence of kinematic constraints. For that reason, we will  discuss the flat limit of two factors separately. We will examine how  $A_3$ depends on the spatial momentum components and explain how it enforces momentum conservation. Later, we will show that $T_3$ enforces energy conservation. We will extend the energy-momentum to complex values and show that the flat limit of de Sitter amplitudes agrees with the well known MHV expressions.

To study the flat limit of $A_3$, we spread the angular momenta with three \TomChange{incoming} packet functions 
$F^{a}_{k_al_am_a}$, $a=1,2,3$:
\be A_3^{\bm\lambda,\bm\varepsilon}[F_1,F_2,F_3]=\TomChange{\frac{1}{\ell}}\sum_{k_a,\nu_a,\nu'_a}A_3^{\bm\lambda,\bm\varepsilon}[(j_a,\nu_a)(j'_a,\nu'_a)]\prod_{a=1,2,3} F^{a}_{k_al_am_a}\TomChange{\frac{1}{\sqrt{2}\,k_a}}\ . \label{a3}
\ee
The sum can be performed by using
\begin{equation}
 \sum_{\nu_a,\nu'_a} \left( {j_1\atop\nu_1}\,  {j_2\atop\nu_2} \, {j_3\atop\nu_3}\right)
\left( {j'_1\atop\nu'_1}\,  {j'_2\atop\nu'_2} \, {j'_3\atop\nu'_3}\right)
 \prod_a\left[\ii^{L_a}
 U^{k_a,\lambda_a}_{L_aM_a,\nu_a\nu'_a}\right]
=-\sqrt{d_{L_1}d_{L_2}d_{L_3}}\,
 \mathcal W_{\bm k,\boldsymbol\lambda}^{\bm L}
 \begin{pmatrix}L_1&L_2&L_3\\M_1&M_2&M_3\end{pmatrix}.
 \label{eq:paired-threej-exact-recoupling}
\end{equation}
where $d_L=2L+1$ and
\begin{equation}
 \mathcal W_{\bm k,\boldsymbol\lambda}^{\bm L}
 :=\begin{Bmatrix}
 j_1&j_2&j_3\\j'_1&j'_2&j'_3\\L_1&L_2&L_3
 \end{Bmatrix}\qquad\Big(j=\frac{k-1-\lambda}{2},\quad
 j'=\frac{k-1+\lambda}{2}\Big).
 \label{eq:paired-threej-ninej-definition}
\end{equation}
is the $9j$ symbol~\cite{Varshalovich:1988}. In the flat limit, with $k$'s scaling
as $k_a=\ell q_a$ $(\ell\to\infty)$,
the first two rows grow with the radius, while the third row is
held fixed. After decomposing the $9j$ symbol into a sum of products of three $6j$ symbols and taking their asymptotic limits~\cite{Edmonds:1955,Ponzano:1968,Flude:1998}, we obtain
\begin{equation}
 \sqrt{k_1k_2k_3}\,
 \mathcal W_{\bm k,\boldsymbol\lambda}^{\bm L}
 =-H^{\boldsymbol\lambda}_{\bm L}(\bm q)+O(\ell^{-1}),
 \qquad  q_a=k_a/\ell\TomChange{,\quad k_1+k_2+k_3\in2\mathbb Z} ,
 \label{eq:paired-threej-normalized-asymptotic}
\end{equation}
where
\begin{equation}
 H^{\boldsymbol\lambda}_{\bm L}(\bm q)
 =\sum_{m=-L_2}^{L_2}
 \begin{pmatrix}L_1&L_2&L_3\\\lambda_1&m&-\lambda_1-m\end{pmatrix}
 d^{L_2}_{m\lambda_2}(\beta_2)
 d^{L_3}_{-\lambda_1-m,\lambda_3}(-\beta_3).
 \label{eq:paired-threej-finite-angular-invariant}
\end{equation}
Here, $ d^{L}_{m\lambda}(\beta)$ are the reduced Wigner $D$-matrices, with the angles determined by
\be
  \cos\beta_2=\frac{q_3^2-q_1^2-q_2^2}{2q_1q_2}\ , \quad
 \cos\beta_3=\frac{q_2^2-q_1^2-q_3^2}{2q_1q_3}
 \qquad (0<\beta_2,\beta_3<\pi ).\label{angles}\ee
Assuming that the three wave packets consist of high $k$ modes, we can replace  their sums in Eq.(\ref{a3}) by integrals over $q_a=k_a/\ell$. With the magnetic sums performed in Eq.(\ref{eq:paired-threej-exact-recoupling}), we obtain
\begin{equation}
 \begin{aligned}
 \lim_{\ell\to\infty}
A_3^{\bm\lambda,\bm\varepsilon}[F_1,F_2,F_3]
 =\frac1{8\sqrt2\pi}\int_{\mathscr T}d q_1d q_2d q_3\,&
 \frac{\chi_q^2S_q}{\sqrt{q_1q_2q_3}}
 \sum_{\bm L,\bm M}\sqrt{d_{L_1}d_{L_2}d_{L_3}}
 \begin{pmatrix}L_1&L_2&L_3\\M_1&M_2&M_3\end{pmatrix}
 \\[1mm]
 &\times H^{\boldsymbol\lambda}_{\bm L}(\bm q)
 \prod_a F^{\lambda_a}_{L_aM_a}(q_a),
 \end{aligned}
 \label{eq:paired-threej-smeared-limit}
\end{equation}
where
\be\chi_q=\sum_{a=1}^{3}\lambda_aq_a,\qquad s_q=\frac{q_1+q_2+q_3}{2},\qquad
 S_q=\sqrt{s_q(s_q-q_1)(s_q-q_2)(s_q-q_3)}\ee
 and the integration domain
\be
 {\mathscr T}=\{(q_1,q_2,q_3):q_a>0,\ |q_1-q_2|<q_3<q_1+q_2\}\ee
follows from the triangle condition for the angular momenta.

In Eq.(\ref{eq:paired-threej-finite-angular-invariant}), the momenta  satisfy  the conservation constraint
$\bm q_1+\bm q_2+\bm q_3=0$, with $\beta_2$ and $\beta_3$ specifying the directions of $\bm q_2$ and $\bm q_3$ relative to  $\bm q_1$. To see this, we introduce a coordinate system shown in Figure \TomChange{\ref{fig:triangle}}, with  $\bm q_1$ pointing along the $z$ axis, and  $\bm q_2$, $\bm q_3$ lying in the $xz$ plane. Then $ \bm q_a=q_a\bm n^0_a$, with the directions determined by the unit vectors
\be
 \bm n_1^0=(0,0,1),\qquad
 \bm n_2^0=(\sin\beta_2,0,\cos\beta_2),\qquad
 \bm n_3^0=(-\sin\beta_3,0,\cos\beta_3).\label{nvecs}\ee
Indeed, with the angles given in Eq.(\ref{angles}),
\be
 q_1\bm n_1^0+q_2\bm n_2^0+q_3\bm n_3^0=0.
\ee
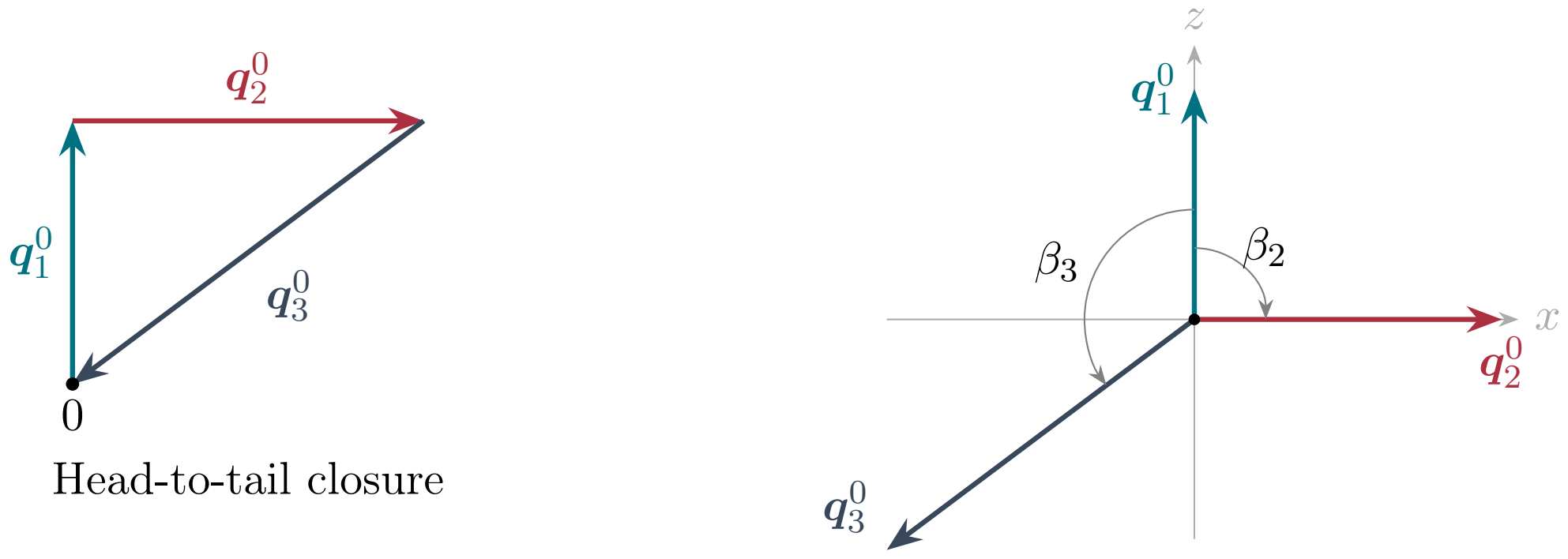
\begin{figure}[htbp]
\centering
\begin{minipage}{0.46\textwidth}
\centering
\begin{tikzpicture}[scale=1.05,>=Stealth]
 \draw[->,very thick,momentumone] (0,0)--(0,2.1)
  node[midway,left] {$ \bm q_1^0$};
 \draw[->,very thick,momentumtwo] (0,2.1)--(2.8,2.1)
  node[midway,above] {$ \bm q_2^0$};
 \draw[->,very thick,momentumthree] (2.8,2.1)--(0,0)
  node[midway,below right] {$ \bm q_3^0$};
 \fill (0,0) circle (1.5pt);
 \node[below] at (0,0) {$0$};
 \node at (1.4,-0.75) {Head-to-tail closure};
\end{tikzpicture}
\end{minipage}\hfill
\begin{minipage}{0.50\textwidth}
\centering
\begin{tikzpicture}[scale=.92,>=Stealth]
 \draw[->,gray!65] (-2.8,0)--(2.95,0) node[right] {$x$};
 \draw[->,gray!65] (0,-2.0)--(0,2.5) node[above] {$z$};
 \draw[->,very thick,momentumone] (0,0)--(0,2.1)
  node[left] {$ \bm q_1^0$};
 \draw[->,very thick,momentumtwo] (0,0)--(2.8,0)
  node[below] {$ \bm q_2^0$};
 \draw[->,very thick,momentumthree] (0,0)--(-2.8,-2.1)
  node[above left] {$ \bm q_3^0$};
 \draw[->,gray] (0,.65) arc (90:0:.65);
 \node at (.64,.65) {$\beta_2$};
 \draw[->,gray] (0,1.0) arc (90:216.87:1.0);
 \node at (-1.25,.52) {$\beta_3$};
 \fill (0,0) circle (1.5pt);
\end{tikzpicture}
\end{minipage}
\caption{The same reference triangle, drawn as a closed path and as three
vectors with a common origin. The example has $(q_1,q_2,q_3)=(3,4,5)$:
$ \bm q_1^0=(0,0,3)$, $ \bm q_2^0=(4,0,0)$, and
$ \bm q_3^0=(-4,0,-3)$. These are vectors in momentum space.}
\label{fig:triangle}
\end{figure}
The momenta form a triangle. For fixed $q_1,q_2,q_3$, momentum conservation leaves the orientation (or the coordinate system) to choose, but  the triangle shape is determined by the angles $\beta_2,\beta_3$. 
Any other ordered set of three momenta with these lengths and zero sum
is obtained by one spatial rotation $R$:
\begin{equation}
 \bm n_a=R\bm n_a^0,\qquad R^{\mathsf T}R=\mathbf1,\qquad \det R=1.
\label{eq:orbit}
\end{equation}

In the next step, we want to express the integrand on the r.h.s.\ of Eq.(\ref{eq:paired-threej-smeared-limit}) in terms of the packet functions  $F^{\lambda_a}(q_a,\bm{n}_a)$. From Eqs.(\ref{eq:flat-limit-directional-coefficient}) and  (\ref{fq}), it follows that they can be written as
      \be
 F^\lambda(q,\bm{ n})
 =\sum_{LM}F^{\lambda}_{LM}(q)\sqrt{\frac{d_L}{4\pi}}
 D^{L*}_{M\lambda}(R_{\bm n})\ ,\quad ~\bm n=R_{\bm n}\bm e_z\  ,\quad~R_{\bm n}=R_z(\phi_{\bm n})R_y(\theta_{\bm n})R_z(0)\ .
\ee
Since $n_a^0=R_{\bm n_a^0}\bm e_z$,
with
\begin{equation}
 R_{\bm n_1^0}=\mathbf1,\qquad  R_{\bm n_2^0}=R_y(\beta_2),\qquad
  R_{\bm n_3^0}\TomChange{R_z(\pi)}=R_y(-\beta_3)
\label{eq:reference-frames}
\end{equation}
the rotations are related:
\be
 RR_{\bm n_a^0}\TomChange{R_z(\pi\delta_{a3})}=R_{\bm n_a}R_z(\psi_a),\qquad
 \TomChange{R_z(\pi\delta_{a3})=
   \begin{cases}
    \mathbf 1, & a=1,2,\\
    R_z(\pi), & a=3,
   \end{cases}}
\ee
where \TomChange{$\delta_{a3}$ is the Kronecker delta for the leg label $a$ and }$R_z(\psi_a)$ are  rotations about the $z$ axis -- they leave $\bm e_z$ invariant, therefore the operators on the l.h.s.\ and r.h.s.\ yield the same $\bm n_a$. The angles $\psi_a$ depend on $R$. For example, at the reference orientation $R=\bm 1$, choosing
$\phi_1=\phi_2=0$, $\phi_3=\pi$ as in Figure \TomChange{\ref{fig:triangle}}, yields
$ (\psi_1,\psi_2,\psi_3)=(0,0,\pi)$. In particular,
\begin{equation}
 R_y(-\beta_3)=R_z(\pi)R_y(\beta_3)R_z(\pi).
\end{equation}
By using the properties of Wigner matrices, one can show that
\be D^{L_a*}_{M_a\lambda_a}(RR_{\bm n^0_a}\TomChange{R_z(\pi\delta_{a3})})
 =D^{L_a*}_{M_a\lambda_a}(R_{\bm n_a})e^{\ii\lambda_a\psi_a},\ee
 therefore
\begin{equation}
 e^{\ii\lambda_a\psi_a}F_a^{\lambda_a}(q_a,R\bm n_a^0)
 =\sum_{L_aM_a}F^{\lambda_a}_{L_aM_a}(q_a)
 \sqrt{\frac{d_{L_a}}{4\pi}}D^{L_a*}_{M_a\lambda_a}(RR_{
 \bm n^0_a}\TomChange{R_z(\pi\delta_{a3})}),
\label{eq:one-leg-reconstruction}
\end{equation}
with $R_{\bm n^0_a}$ written in Eq.(\ref{eq:reference-frames}). Integrating the product of three such functions over the rotations $R$, and using 
\begin{equation}
 \int d R\,\prod_{a=1}^{3}D^{L_a*}_{M_a\lambda_a}(RR_{\bm n^0_a}\TomChange{R_z(\pi\delta_{a3})})
 =8\pi^2
 \begin{pmatrix}L_1&L_2&L_3\\M_1&M_2&M_3\end{pmatrix}
 H^{\bm\lambda}_{\bm L}(\bm q),
\label{eq:rotation-average}
\end{equation}
we can reproduce the sum in the integrand on the r.h.s.\ of Eq.(\ref{eq:paired-threej-smeared-limit}):
\begin{equation}
\begin{aligned}
 &\int\dd R\,\mathfrak p_{\bm\lambda}(R)
       \prod_{a=1}^{3}F_a^{\lambda_a}(q_a,R\bm n_a^0)\\
 &\quad=\sqrt\pi\sum_{\bm L,\bm M}\sqrt{d_{L_1}d_{L_2}d_{L_3}}
 \begin{pmatrix}L_1&L_2&L_3\\M_1&M_2&M_3\end{pmatrix}
 H^{\bm\lambda}_{\bm L}(\bm q	)
 \prod_{a=1}^{3}F^{\lambda_a}_{L_aM_a}(q_a),
\end{aligned}
\label{eq:inverse-profiles}
\end{equation}
where the phase factor
\begin{equation}
 \mathfrak p_{\bm\lambda}(R)=\exp\left(\ii\sum_{a=1}^{3}\lambda_a\psi_a\right), \qquad~~~~ \mathfrak p_{\bm\lambda}(\bm 1)=-1.
\label{eq:frame-phase}
\end{equation}

We conclude that the integral on the r.h.s.\ of Eq.(\ref{eq:paired-threej-smeared-limit}) integrates over the momentum conserving configurations of 
$\bm q_1,\bm q_2,\bm q_3$, constrained by
  $\bm q_1+\bm q_2+\bm q_3=0$. Indeed, by using
  \begin{equation}
\begin{aligned}
&\frac1{q_1q_2q_3}
 \int d R\,f(R\bm n_1^0,R\bm n_2^0,R\bm n_3^0)
 \qquad\qquad(q_1,q_2,q_3)\in\mathscr T\\
 &\qquad\qquad=\int\prod_{a=1}^{3}d\Omega_a\,
 \delta^{(3)}\left(\sum_{a=1}^{3}q_a\bm n_a\right)
 f(\bm n_1,\bm n_2,\bm n_3),
 \end{aligned}
\label{eq:jacobian-final}
\end{equation}
the integral over the rotations $R$ of the momentum triangle can be converted into the integral constrained  by the insertion of the delta function. In this way, we obtain
\begin{equation}
\lim_{\ell\to\infty}
A_3^{\bm\lambda}[F_1,F_2,F_3]
 =\int\prod_{a=1}^{3}
 \left[\frac{d^3\bm q_a\,F_a^{\lambda_a}(\bm q_a)}{(2\pi)^{3/2}\sqrt{2q_a}}\right]
 (2\pi)^3\delta^{(3)}\left(\sum_a\bm q_a\right)
 \mathcal A_3^{\bm\lambda}(\bm q_1,\bm q_2,\bm q_3),\ee
 with the ``flat'' amplitude
\be \mathcal A_3^{\bm\lambda}(\bm q_1,\bm q_2,\bm q_3)=\mathfrak p_{\bm\lambda}(R)\frac{\chi_q^2S_q}{\sqrt2\,q_1q_2q_3}.\label{eq:final}
\ee

When Minkowski amplitudes are written in the helicity notation, expressed in terms of the momentum spinors, they exhibit remarkable simplicity.
We will show that (\ref{eq:final})  agrees with the  three-gluon helicity amplitude.
The momentum spinors associated to the reference momentum four-vectors $(q_a, \bm q=q_a\bm n^0_a)$ are given by
\begin{equation}
 |a\rangle=\sqrt{2q_a}z_a\ ,
\label{eq:spinor-scales}
\ee
with
\begin{equation}
 z_1=e^{\ii\gamma_1}\binom10,\qquad
 z_2=e^{\ii\gamma_2}\binom{\cos(\beta_2/2)}{\sin(\beta_2/2)},\qquad
 z_3=e^{\ii\gamma_3}\binom{\cos(\beta_3/2)}{-\sin(\beta_3/2)},
\label{eq:reference-spinors}
\end{equation}
where $\gamma_a$ are the (arbitrary) little-group phases. Their spinor products are
\begin{equation}\begin{aligned}
 &\langle 12\rangle=2\sqrt{q_1q_2}e^{\ii(\gamma_1+\gamma_2)}\sin\frac{\beta_2}{2},\\[.5mm]
 &\langle 23\rangle=-2\sqrt{q_2q_3}e^{\ii(\gamma_2+\gamma_3)}\sin\frac{\beta_2+\beta_3}{2},\\[.5mm]
 &\langle 31\rangle=2\sqrt{q_3q_1}e^{\ii(\gamma_3+\gamma_1)}\sin\frac{\beta_3}{2},
 \end{aligned}
\label{eq:determinants}
\end{equation}
with
\begin{equation}
 \sin\frac{\beta_2}{2}
 =\sqrt\frac{s_q(s_q-q_3)}{q_1q_2},\quad
 \sin\frac{\beta_3}{2}=\sqrt\frac{s_q(s_q-q_2)}{q_1q_3},\quad
 \sin\frac{\beta_2+\beta_3}{2}=\sqrt\frac{s_q(s_q-q_1)}{q_2q_3}.
\label{eq:other-half-angles}
\end{equation}
as follows from Eq.(\ref{angles}).
We first consider the $\bm\lambda=\TomChange{(++-)}$ MHV helicity configuration. In this case, 
\begin{equation}
 \chi_q=q_1+q_2-q_3=2(s_q-q_3).
\label{eq:chi}
\end{equation}
After taking into account $\mathfrak p_{\bm\lambda}(\bm 1)=-1$, and adjusting the phases of the polarization vectors to the MHV helicity configuration, we can rewrite Eq.(\ref{eq:final}) as
\begin{equation}\mathcal A_3^{\rm MHV}(\bm q_1,\bm q_2,\bm q_3)
 =\sqrt2\frac{(s_q-q_1)(s_q-q_2)(s_q-q_3)}{q_1q_2q_3}
 \frac{\langle12\rangle^3}{\langle23\rangle\langle31\rangle}
\label{eq:regular-coefficient}
\end{equation}
Recall that the full amplitude (\ref{fact}) contains also the factor
\begin{equation}
 \TomChange{\ell\,}T_3(K)
 =\frac{2\sin(\pi\ell E/2)}{ E}\, \qquad \TomChange{K=\ell E,\quad} E=q_1+q_2+q_3=2s_q.\label{eq:joint-flat-time-kernel}\ee
 In the large $\ell$ limit
 \be \TomChange{\ell\,}T_3(K)\rightarrow2\pi\delta(E),
\end{equation}
which enforces the energy conservation in the flat limit. {}For real momenta, with energies $q_a\ge 0$, the constraint $E=0$ sets all momenta and momentum spinors to zero and implies a vanishing amplitude, in agreement with the well known properties of MHV amplitudes. This can be avoided by considering complex momenta, which admit $E=
s_q=0$ with nonzero momentum spinors. Then
\begin{equation}\mathcal A_3^{\rm MHV}(\bm q_1,\bm q_2,\bm q_3)
 =-\sqrt2
 \frac{\langle12\rangle^3}{\langle23\rangle\langle31\rangle}
\label{eq:joint-flat-bare-three}
\end{equation}
in agreement with the flat MHV amplitude\TomChange{ $A_3^{\rm flat}(1^-,2^-,3^+)=-g\,\mathcal A_3^{\rm MHV}/\sqrt2$ in the convention of Eq.(\ref{eq:joint-trace-decomposition})}. This is also true for the anti-MHV configurations because the only difference from MHV \TomChange{is parity, which interchanges angle and square brackets and conjugates the} little-group phase factors   from the polarization vectors. For the remaining all plus and all minus configurations,   the prefactor $\chi_q^2=E^2$, see  Eq.(\ref{eq:final}),
therefore the amplitudes vanish in the $E=0$ limit, even if the momenta are complexified. We conclude that in the case of three gluons, de Sitter amplitudes
have the correct flat limits.
\section{Flat limit of the four-gluon amplitude}
\label{sec:joint-flat-four}
The case of four gluons is technically more complicated than three gluons, but the flat limit is nonvanishing in four dimensions, therefore there is no need for analytic continuation to match the limit. Furthermore, four-gluon amplitudes obey similar selection rules, in particular $k_1+k_2=k_3+k_4=2s$ for the process with two incoming and two outgoing gluons, which becomes the energy conservation constraint in the flat limit. In this section, we discuss the (partial)  MHV amplitude for such a process, with $\bm\epsilon=(+,+,-,-)$ and $\bm\lambda=(+,+,+,+)$. In this amplitude, two three-gluon vertices are linked by the intermediate states carrying all $J$ and $J'$ that are allowed by the angular momentum conservation:
\be J_0\leq J\leq s-2\ ,\qquad J_0\leq J'\leq s\ ,\qquad J_0={\rm{max}}\Big(\frac{|k_1-k_2|}{2},\frac{|k_3-k_4|}{2}\Big)\ .\ee
We define the intermediate ``momentum magnitude''
\be Q=\frac{J+J'+1}{\ell}\,\qquad Q_{\rm min}={\rm{max}}\big(|q_{12}|,|q_{34}|\big)<Q<q_1+q_2=Q_{\rm max}\ee
where \be q_{ij}=q_i-q_j\ ,\ee
and (integer) ``helicity''
\be d=J'-J\ .\ee
After transforming external wavefunctions from the $SU(2)\times SU(2)'$ to the  $SU(2)$ angular momentum basis, cf. Eqs.(\ref{hang1},\ref{hang2}), one finds that
\be |d|\leq {\rm min}\big(L_1+L_2,L_3+L_4\big).\label{dlimi}\ee
Note that
\begin{equation}
 J=\frac{\ell Q-1-d}{2},\qquad J'=\frac{\ell Q-1+d}{2},
\end{equation}

We begin in the same way as in the case of three gluons, by constructing  external wavepackets with the angular momentum content described
by the functions $F_{a,L_aM_a}(q_a)$, $a=1,2,3,4$, as in Eq.(\ref{fq}) with $\lambda={+}1$. We take the flat limit $\ell\to\infty$ with fixed $q_a$ and $Q$, which corresponds to large $J$ and $J'$ of the intermediate state. Since we focus on finite angular momenta $L_a$, its spin is kept fixed, i.e.\ $|d|\ll J,J'$, see Eq.(\ref{dlimi}). In this limit, the link factor (kernel)
\be
 \mathcal K^{(1234)}_{JJ'}
 =-\frac{(-1)^{J-J'}\sqrt{(2J+1)(2J'+1)}}{|\Omega_{14}|}
             \sqrt{\frac{\mathsf w_{J_<}}{\mathsf w_{J_>}}}\mathrel{\TomChange{\longrightarrow}}-(-1)^d\frac{Q}{|q_{14}|}\left[{(Q-eq_{12})(Q-eq_{34})\over (Q+eq_{12})(Q+eq_{34})}\right]^{\frac{|d|}{2}},
 \ee
where $e={\rm sgn}(q_{12}+q_{34})$ \TomChange{ and the wavepackets have support away from $q_{14}=0$}.
{}From this point, we proceed in exactly that same way as in the three-gluon case, therefore we limit ourselves to describing the most important steps. After changing the basis of both three-gluon vertices to the $SU(2)$ angular momentum basis and taking the large $\ell$ limit, we obtain two momentum triangles with the same resultant ``intermediate'' momentum $\bm Q$:
\be \bm q_1+\bm q_2=\bm q_3+\bm q_4=\bm Q.\ee
This is shown in Fig.\TomChange{~\ref{fig:pairs}}, for $\bm Q=Q\bm e_z$. The planes of two triangles intersect along the $z$-axis, at the dihedral (azimuthal) angle $\phi$.
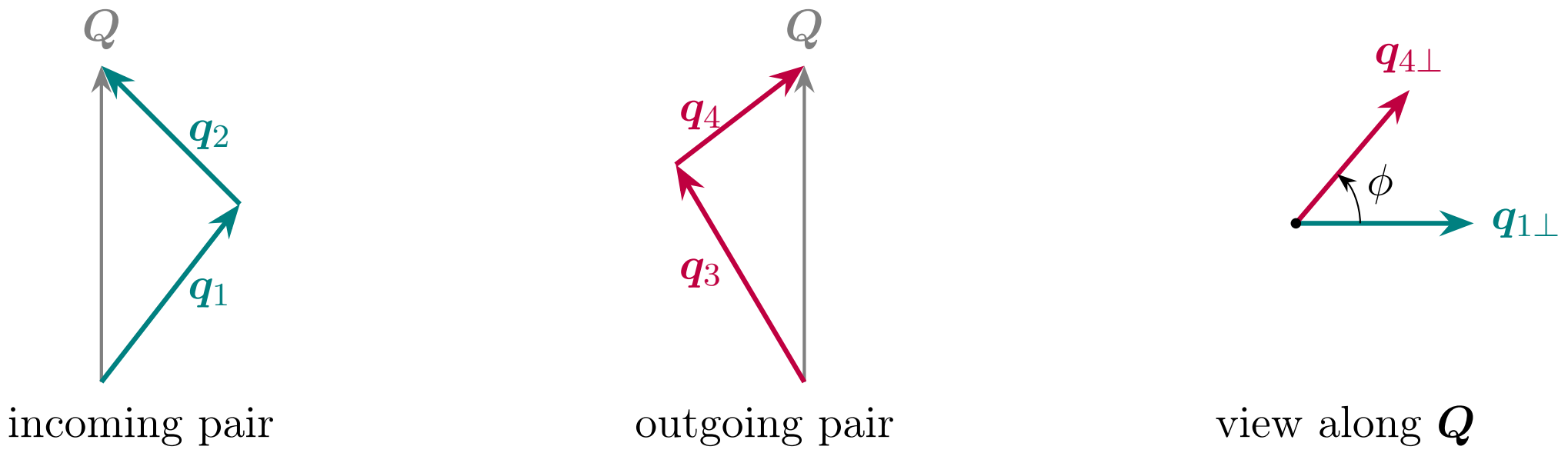
\begin{figure}[htbp]
\centering
\begin{minipage}[t]{.31\textwidth}\centering
\begin{tikzpicture}[>=Stealth,scale=.85]
 \draw[->,gray,thick] (0,0)--(0,3.2) node[above] {$\bm Q$};
 \draw[->,teal,very thick] (0,0)--(1.4,1.8) node[midway,right] {$\bm q_1$};
 \draw[->,teal,very thick] (1.4,1.8)--(0,3.2) node[midway,right] {$\bm q_2$};
 \node at (.4,-.45) {incoming pair};
\end{tikzpicture}
\end{minipage}\hfill
\begin{minipage}[t]{.31\textwidth}\centering
\begin{tikzpicture}[>=Stealth,scale=.85]
 \draw[->,gray,thick] (0,0)--(0,3.2) node[above] {$\bm Q$};
 \draw[->,purple,very thick] (0,0)--(-1.3,2.2) node[midway,left] {$\bm q_3$};
 \draw[->,purple,very thick] (-1.3,2.2)--(0,3.2) node[midway,left] {$\bm q_4$};
 \node at (-.4,-.45) {outgoing pair};
\end{tikzpicture}
\end{minipage}\hfill
\begin{minipage}[t]{.31\textwidth}\centering
\begin{tikzpicture}[>=Stealth,scale=.85]
 \draw[->,teal,very thick] (0,1.6)--(1.8,1.6) node[right] {$\bm q_{1\perp}$};
 \draw[->,purple,very thick] (0,1.6)--(1.15,2.95) node[above] {$\bm q_{4\perp}$};
 \draw[->] (.65,1.6) arc (0:50:.65);
 \node at (.85,2) {$\phi$};
 \fill (0,1.6) circle (1.5pt);
 \node at (.5,-.45) {view along $\bm Q$};
\end{tikzpicture}
\end{minipage}
\caption{Each pair forms a triangle with the same resultant $\bm Q$.
The first two panels show the vectors head to tail in their respective planes.
The last panel shows the relative azimuth, measured from the incoming leg 1 to the outgoing leg 4.}
\label{fig:pairs}
\end{figure}
As in the three-gluon case, the amplitude can be expressed as the integral over all triangle configurations: the length of the common side $Q$, the relative angle $\phi$ and the rotation $R$ of the coordinate system. Furthermore, the continuum limit of the constraint imposing the selection rule $k_1+k_2=k_3+k_4$ can be written as
\begin{equation}
 \sum_{\bm k}\delta^{\mathbb Z}_{k_1+k_2,k_3+k_4}
 \ \longrightarrow\
 \ell^3\int_0^\infty\prod_i\dd q_i\,
 \delta(q_1+q_2-q_3-q_4).
 \label{eq:external-density}
\end{equation}
In this way, \TomChange{writing $A_4[F_i]$ for the coefficient of $c_s$ in $\ii{\cal M}_4[F_i]$ as in Eq.(\ref{eq:ddm}),} we obtain
\begin{equation} \lim_{\ell\to\infty}
A_4[F_i]
 =-\frac{\ii g^2}{8\pi^2}
 \int_0^\infty\prod_i\dd q_i\,
 \delta\!\left(\sum_i\epsilon_iq_i\right)\sqrt{\prod_iq_i}
 \int\dd Q\,\dd R\,\dd\phi\,
 \prod_i F_i^{(\epsilon_i)}\,\frac{q_1\cdot q_2}{q_1\cdot q_4}.
 \label{eq:canonical-functional}
\end{equation}
where \TomChange{$F_i^{(+)}=F_i$, $F_i^{(-)}=F_i^*$, and} the dot products denote Lorentzian scalar products of four-vectors $(q_i,\bm q_i)$. This expression can be converted to the standard form by using
\begin{equation}
 \begin{aligned}
 &\int\prod_id\Omega_i\,
 \delta^{(3)}(\bm q_1+\bm q_2-\bm q_3-\bm q_4)\,f\\
 &\hspace{10mm}=\frac1{\prod_iq_i}
 \int_{Q_{\min}}^{Q_{\rm max}}d Q\int\dd R\int_0^{2\pi}d\phi\,
 f(R\bm n_i^0(Q,\phi)).
 \end{aligned}\label{eq:spatial-delta}
\end{equation}
The final result is
\begin{equation}
\lim_{\ell\to\infty}
A_4[F_i]
 =\int\prod_{a=1}^{4}
 \left[\frac{d^3\bm q_a\,F_a^{\TomChange{(\epsilon_a)}}(\bm q_a)}{(2\pi)^{3/2}\sqrt{2q_a}}\right]
 (2\pi)^4\delta^{(4)}\left(\sum_i\epsilon_i\TomChange{(q_i,\bm q_i)} \right)
 \mathcal A_4^{\rm MHV},\ee
 with the flat amplitude
\be \mathcal A_4^{\rm MHV}(q_i)=-2\ii g^2\frac{q_1\cdot q_2}{q_1\cdot q_4}.\label{eq:final4}
\ee
Note that \be \frac{q_1\cdot q_2}{q_1\cdot q_4}=\left|\frac{\langle 12\rangle^3}{\langle 23\rangle\langle 34\rangle\langle 41\rangle}\right|,\ee
therefore, upon adjusting the phases of  external polarization vectors, the result agrees with the MHV amplitude. Other partial amplitudes can be discussed in a similar way, to show that they have correct flat limits.

\endgroup

\section{Outlook and conclusions}
This work was motivated by several factors. The first, most obvious one,  is that the scattering processes, as observed in nature, occur in curved spacetime. De Sitter spacetime with constant curvature offers a natural arena for developing the S-matrix formalism of Yang-Mills theory which underlies the standard model of particle physics. The second motivating  factor stems from the infrared problems of quantum field theory in flat spacetime. In perturbative Yang-Mills theory, the amplitudes for producing or absorbing  zero energy gluons are infinite. Furthermore, in any four-dimensional quantum field theory, transition amplitudes have the generic form  $\langle {\rm out}|{\rm in}\rangle=\ii(2\pi)^4\delta^{(4)}(\sum p_{\rm out}-\sum p_{\rm in}){\cal M}$, with the Dirac delta functions enforcing the energy-momentum conservation law. The probabilities obtained by taking the squared modulus of the amplitudes contain infinite $\delta^{(4)}(0)$ which ``measures'' the volume of spacetime. Both problems can be avoided by scattering wavepackets and taking into account the limited energy-momentum resolution of physical detectors (Bloch--Nordsieck theorem~\cite{Bloch:1937pw}), or by modifying the Hilbert space~\cite{Kulish:1970ut}, but it is still worrisome that the most fundamental observables are ill-defined. The fact that the S-matrix elements are distribution-valued creates an even more serious problem in the context of celestial holography~\cite{Strominger:2017zoo,Donnay:2023mrd,Pasterski:2021raf,Zhu:2026ofh} because it complicates the operator formulation of two-dimensional celestial conformal field theory.

In de Sitter spacetime, the amplitudes are functions of integer and half-integer quantum (angular momentum) numbers of external particles. The conservation laws are enforced by Kronecker delta functions, therefore no distributions are ever encountered. The lowest frequency states have $\lvert\omega\rvert=k=2$ and,  as explained in section 4, they are related to the Killing vectors of $S^3$. When one of the four gluons is absorbed or produced with this lowest frequency, the amplitudes remain finite, see Eqs.~\eqref{eq:one-killing-ordered-nonzero} and~\eqref{eq:one-killing-ordered-zero}. There are no infrared divergences in de Sitter spacetime. The curvature resolves infrared singularities. In flat spacetime, the zero energy limits of amplitudes are described by so-called soft theorems~\cite{Strominger:2017zoo}. It is clear that these theorems need modifications to include the curvature effects. They will be investigated in the future.

It is puzzling why de Sitter Yang-Mills amplitudes, for instance Eq.(\ref{i1}), are so simple, at least at the tree level. This puzzle is similar to the one encountered forty years ago, when MHV amplitudes were discovered. To unravel this mystery, a better understanding of the role of conformal symmetry would be very helpful. The simplicity of amplitudes indicates a connection between de Sitter Yang-Mills theory and integrable systems.

\section*{Acknowledgements}
\phantomsection
\addcontentsline{toc}{section}{Acknowledgements}
This work was supported in part by NSF PHY-2609835, the Simons Collaboration on Celestial Holography, and by the MAESTRO grant no.\ 2024/54/A/ST2/00009 funded by the National Science Centre, Poland.
Any opinions, findings, and conclusions or recommendations expressed in this material are those of the authors and do not necessarily reflect the views of the National Science Foundation.
B.Z. is supported in part by the National Natural Science Foundation of China under Grant No.~12605131 and by the Fundamental Research Funds for the Central Universities (010-63263123).

\appendix
\addtocontents{toc}{\protect\setcounter{tocdepth}{2}}
\section{Harmonics and overlap coefficients}
\label{app:harmonic-data}

\subsection{Scalar and vector harmonics on the three-sphere}
\label{app:harmonics}

The coordinate harmonics and reduced overlaps below make the spatial calculation reproducible with the phases and norms used in the main text.
All one-form components refer to the coordinate basis $(\chi,\theta,\varphi)$, rather than an orthonormal frame.

\subsubsection{Scalar harmonics}
\label{app:scalar}

Take integer $p\ge0$ and integer Hopf weights $l,m$, and set $d=(p-|l|-|m|)/2$.
Regularity requires $d\in\mathbb Z_{\ge0}$.
Using the radial function of ref.~\cite{Lehoucq:2002E}, we write the scalar harmonic in our phase convention as
\begin{equation}
 \begin{aligned}
 Y_{plm}(x)={}&
 \frac{\ii^{|m|}}{\ii^m}\frac{1}{2\pi}
 \left[\frac{2(p+1)d!(|l|+|m|+d)!}
                 {(|l|+d)!(|m|+d)!}\right]^{1/2}\\
 &\times\cos^{|l|}\chi\,\sin^{|m|}\chi\,
 P_d^{(|m|,|l|)}(\cos2\chi)e^{\ii l\theta+\ii m\varphi}.
 \label{eq:scalar-explicit}
 \end{aligned}
\end{equation}
Here $P_d^{(\alpha,\beta)}$ is a Jacobi polynomial.
With the volume measure in \eqref{eq:hopf}, the scalar harmonics $Y_{plm}$ satisfy
\begin{equation}
 \begin{gathered}
 -\Delta_0Y_{plm}=p(p+2)Y_{plm},\qquad
 \int Y_{plm}^*Y_{p'l'm'}\,\dd V
       =\delta_{pp'}\delta_{ll'}\delta_{mm'},\\
 Y_{plm}^*=(-1)^mY_{p,-l,-m},\qquad
 Y_{000}=\frac1{\sqrt2\pi}.
 \label{eq:scalar-normalization}
 \end{gathered}
\end{equation}
The projected inverse \eqref{eq:scalar-green} satisfies $G_0Y_{000}=0$.
The scalar representation $(p/2,p/2)$ has magnetic labels $((l+m)/2,(l-m)/2)$.

\subsubsection{Vector harmonics}
\label{app:vector}

Differentiating the scalar seed $Y_{klm}:=Y_{plm}|_{p=k}$ gives the coexact vectors~\cite{Taylor:2026ase,BenAchour:2015aah}:
\begin{equation}
 E^\lambda_{klm}=\mathcal N^\lambda_{klm}e^\lambda_a\dd x^a,
 \qquad \mathcal N^\lambda_{klm}
 =[2(k+1)(k^2-(l+\lambda m)^2)]^{-1/2},
 \label{eq:vector-components-normalization}
\end{equation}
\begin{equation}
 \begin{aligned}
 e^\lambda_\chi&=\ii(l+\lambda m)\partial_\chi Y_{klm}
       +\ii k(l\tan\chi-\lambda m\cot\chi)Y_{klm},\\
 e^\lambda_\theta&=-k\sin\chi\cos\chi\,\partial_\chi Y_{klm}
       +[k^2\cos^2\chi-l(l+\lambda m)]Y_{klm},\\
 e^\lambda_\varphi&=\lambda k\sin\chi\cos\chi\,\partial_\chi Y_{klm}
       +[\lambda k^2\sin^2\chi-m(l+\lambda m)]Y_{klm}.
 \end{aligned}
 \label{eq:vector-components}
\end{equation}
The seed choice does not change the scalar eigenvalue $p(p+2)$.

The vector-weight ranges \eqref{eq:spins} keep all denominators nonzero.
The resulting one-forms obey \eqref{eq:modes} and have $\Delta_{\rm H}E^\lambda_{klm}=k^2E^\lambda_{klm}$.

The Killing profile with $q=0$ checks the lowest-level norm:
\begin{equation}
 E^+_{200}=\frac1\pi
       (\cos^2\chi\,\dd\theta-\sin^2\chi\,\dd\varphi),
 \qquad \int (E^+_{200})^*\wedge *E^+_{200}=2.
 \label{eq:killing-example}
\end{equation}
This norm agrees with the propagator and canonical-state conventions.

\subsubsection{Spatial overlap coefficients}
\label{app:overlaps}

The overlap formulas evaluate the spatial integrals of \eqref{eq:complete-channel} independently of the time calculation.
For three vector modes $a,b,c$ with incoming or outgoing signs $\epsilon_r$ as in \eqref{eq:external}, define
\begin{equation}
 \begin{gathered}
 s_{abc}=\frac{k_a+k_b+k_c}{2},\qquad
 \mathsf S_{abc}=\sqrt{s_{abc}(s_{abc}-k_a)(s_{abc}-k_b)(s_{abc}-k_c)},\\
 \Lambda_{abc}=\frac{\lambda_ak_a+\lambda_bk_b+\lambda_ck_c}{2},\qquad
 \eta_{abc}^{\lambda}=(-1)^{N_-(N_--1)/2},\qquad
 \eta_{abc}^{\rm cc}=\prod_{r\in\{a,b,c\}:\epsilon_r=-1}(-1)^{m_r},
 \label{eq:cubic-overlap-data}
 \end{gathered}
\end{equation}
where $N_-$ counts the legs with negative helicity.
The factor $\eta_{abc}^{\rm cc}$ comes from taking the complex conjugate of each outgoing spatial harmonic as in \eqref{eq:outgoing}.
With these phases, the cubic overlap of ref.~\cite{Taylor:2026ase} is
\begin{equation}
 \begin{aligned}
 I_{abc}={}&
 \eta_{abc}^{\rm cc}\eta_{abc}^{\lambda}
 \frac{\ii\mathsf S_{abc}}{\pi}\sqrt{\Lambda_{abc}^2-1}\\
 &\times\tj{j_a}{j_b}{j_c}{\mu_a}{\mu_b}{\mu_c}
         \tj{j'_a}{j'_b}{j'_c}{\mu'_a}{\mu'_b}{\mu'_c}.
 \label{eq:vector-overlap}
 \end{aligned}
\end{equation}
On physical support the square root is the nonnegative magnitude.
$\eta^\lambda$ fixes its signed branch.
For the internal line, we use $\bar\alpha=(-1,\lambda_\alpha;k_\alpha,l_\alpha,m_\alpha)$ at the $ij$ vertex and $\alpha_+=(+1,\lambda_\alpha;k_\alpha,l_\alpha,m_\alpha)$ at the $kl$ vertex.
The two vector overlaps in \eqref{eq:pair-vector-overlaps} are then
\begin{equation}
 I_{ij|\alpha}=I_{ij\bar\alpha},\qquad
 I_{\alpha|kl}=I_{\alpha_+kl}.
 \label{eq:vector-orientation}
\end{equation}
The $ij$ vertex contains $E_\alpha^*$ and the $kl$ vertex contains $E_\alpha$, so the internal magnetic labels have opposite signs at the two vertices and both harmonics have helicity $\lambda_\alpha$.

For scalar label $\zeta=(p,l,m)$ define $J=p/2$, $q=(l+m)/2$, and $q'=(l-m)/2$.
The first scalar overlap in \eqref{eq:pair-scalar-overlaps} is
\begin{equation}
 \begin{aligned}
 S_{ij|\zeta}&=\eta_{ij;\zeta}\mathcal R^0_{ij;p}
   \tj{j_i}{j_j}{J}{\mu_i}{\mu_j}{-q}
   \tj{j'_i}{j'_j}{J}{\mu'_i}{\mu'_j}{-q'},\\
 \eta_{ij;\zeta}&=(-1)^{l+k_i+k_j+(1+\lambda_i\lambda_j)/2}
                 \prod_{r\in\{i,j\}:\epsilon_r=-1}(-1)^{m_r},\\
 \mathcal R^0_{ij;p}&=\frac{(-1)^{j'_i+j_j+1+J}}{\pi}
 \left[\frac{k_ik_j}{2}(2j_i+1)(2j'_i+1)
                       (2j_j+1)(2j'_j+1)(p+1)\right]^{1/2}
 \sj{j_i}{j'_i}{1}{j'_j}{j_j}{J}.
 \label{eq:scalar-overlap}
 \end{aligned}
\end{equation}
When the external legs are permuted, the phase $\eta_{ij;\zeta}$ is evaluated with the permuted labels.
At the $kl$ vertex the scalar harmonic is $Y_\zeta$, so \eqref{eq:scalar-normalization} gives
\begin{equation}
 S_{\zeta|kl}=(-1)^mS_{kl|\bar\zeta},\qquad
 \bar\zeta=(p,-l,-m).
 \label{eq:scalar-orientation}
\end{equation}
Equations~\eqref{eq:vector-overlap}--\eqref{eq:scalar-orientation} turn the complete channel into a finite Wigner sum, with every spatial integral evaluated.
They also give the independent representation resummed by the closed kernels of section~\ref{sec:mhv}.

\begingroup
\subsection{Hopf and Cartesian normal coordinates}
\label{app:hopf-normal-coordinates}

In the Hopf coordinates of \eqref{eq:hopf}, the embedding of the three-sphere of radius $\ell$ in $\mathbb R^4$~\cite{Lehoucq:2002E} and the position of the North pole are
\begin{equation}
 \begin{aligned}
 \bm Y(\chi,\theta,\varphi)
 &=\ell\big(\cos\chi\cos\theta,\cos\chi\sin\theta,
  \sin\chi\cos\varphi,\sin\chi\sin\varphi\big),\\
 \bm Y_o&=\ell(1,0,0,0),
 &\cos\gamma&=\frac{\bm Y_o\cdot\bm Y}{\ell^2}
 =\cos\chi\cos\theta.
 \end{aligned}
 \label{eq:flat-limit-hopf-embedding}
\end{equation}
Here $\gamma$ is the geodesic angle from the North pole, with $0\le\gamma<\pi$.
Choose the $x^1,x^2,x^3$ axes at $\bm Y_o$ along $Y^3,Y^4,-Y^2$, respectively.
The projection $(Y^3,Y^4,-Y^2)$ gives the initial direction of the geodesic and has length $\ell\sin\gamma$.
Rescaling it to the geodesic distance $\ell\gamma$ gives the Cartesian normal coordinates
\begin{equation}
 \begin{aligned}
 x^1&=\ell\frac{\gamma}{\sin\gamma}\sin\chi\cos\varphi,
 &x^2&=\ell\frac{\gamma}{\sin\gamma}\sin\chi\sin\varphi,\\
 x^3&=-\ell\frac{\gamma}{\sin\gamma}\cos\chi\sin\theta,
 &r&:=|\bm x|=\ell\gamma.
 \end{aligned}
 \label{eq:flat-limit-exact-hopf-rnc}
\end{equation}
The ratio $\gamma/\sin\gamma$ tends to one at the origin, and expanding the map there gives \eqref{eq:flat-limit-rnc-hopf-frame}.

Let $\rho_\perp=\sqrt{(x^1)^2+(x^2)^2}$.
For $0\le r<\pi\ell$, the inverse map $\Omega_\ell(\bm x)$ is
\begin{equation}
 \begin{aligned}
 \chi&=\arcsin\!\left[\frac{\rho_\perp}{r}
                 \sin\!\left(\frac r\ell\right)\right],
 &\varphi&=\operatorname{atan2}(x^2,x^1),\\
 \theta&=\operatorname{atan2}\!\left[-\frac{x^3}{r}
                 \sin\!\left(\frac r\ell\right),
                 \cos\!\left(\frac r\ell\right)\right].
 \end{aligned}
 \label{eq:flat-limit-rnc-hopf-inverse}
\end{equation}
Here $0\le\chi\le\pi/2$, and $\operatorname{atan2}(y,x)=\operatorname{Arg}(x+\ii y)$ gives $\theta$ and $\varphi$ modulo $2\pi$.
At $r=0$ the factor $\sin(r/\ell)/r$ takes its limiting value $1/\ell$.
The angle $\varphi$ is arbitrary at $\chi=0$, and $\theta$ is arbitrary at $\chi=\pi/2$.
\par
\endgroup

\section{Boost Ward identity and chirality selection}
\label{app:boost-boundary}

We now study how the four-gluon amplitudes transform under a de Sitter boost.
Restoring Coulomb gauge after the boost can induce a spatially constant temporal field.
Its coupling to the total color charge supplies the source in the boost Ward identity.
We first identify this source and determine when it vanishes.
We then derive the identity with the vacuum boundary terms included and show how restoring $c=0$ changes the endpoint color data.
Finally, we apply the identity to the single-opposite-chirality cancellation in section~\ref{sec:four-point}.

\subsection{The boost and the constant temporal field}
\label{app:boost-source}
Section~\ref{sec:propagator} separated the temporal field as $A_0=c(t)+A_{0,\perp}$ in \eqref{eq:global-variable}.
Varying $c$ imposes the global Gauss constraint.
To obtain the transformation law of amplitudes with explicit external color indices, we retain $c$ as an independent background during the variation and set it to zero afterwards.

To see this coupling explicitly, substitute $A_0=c+A_{0,\perp}$ into \eqref{eq:coulomb-action}.
The quadratic term contains no $c$, since $\Delta_0c=0$ and the spatial integral of $\Delta_0A_{0,\perp}$ vanishes on $S^3$.
The displayed cubic term becomes
\begin{equation}
 \begin{aligned}
 g\int_{S^3}A_0^a\rho^a\dd V
 &=g\int_{S^3}A_{0,\perp}^a\rho^a\dd V
   +gc^a(t)\int_{S^3}\rho^a\dd V\\
 &=g\int_{S^3}A_{0,\perp}^a\rho^a\dd V+gc^a(t)Q^a(t).
 \end{aligned}
 \label{eq:boost-constant-coupling}
\end{equation}
Here we used the spatial constancy of $c$ and the definition of $Q$ in \eqref{eq:coulomb-action}.
Let $A_\mu^{(0)}$ denote the superposition of the prescribed free external waves, with $A_0^{(0)}=0$.
At leading order in the transverse field, we evaluate the charge on $A^{(0)}$ and obtain the action term
\begin{equation}
 S_c[A^{(0)},c]=g\int_{t_{\rm i}}^{t_{\rm f}}c^a(t)Q^a[A^{(0)}](t)\dd t.
 \label{eq:boost-constant-action}
\end{equation}
The charge $Q[A^{(0)}]$ is quadratic in the free field, so this term contains two external fields for a fixed background $c$.
To obtain its four-field variation, we must compute the constant temporal field induced by the boost.

We first show that the compensated boost preserves $A_0=0$ for a free external wave.
We then compute the constant temporal component generated by the quadratic Coulomb response and its contribution to the Ward identity.

A de Sitter boost is specified by a degree-one scalar harmonic $n$ on the spatial three-sphere.
In the Hopf coordinates of \eqref{eq:hopf}, four independent real choices are
\begin{equation}
 \begin{aligned}
 n_1&=\cos\chi\cos\theta,& n_2&=\cos\chi\sin\theta,\\
 n_3&=\sin\chi\cos\varphi,& n_4&=\sin\chi\sin\varphi.
 \end{aligned}
 \label{eq:boost-real-harmonics}
\end{equation}
These are the four coordinate functions of the unit sphere embedded in $\mathbb R^4$.
They span the $p=1$ scalar harmonics of appendix~\ref{app:scalar} and obey $\nabla_i\nabla_jn=-\gamma_{ij}n$ and $-\Delta_0n=3n$.

A real linear combination specifies a boost, with its overall scale absorbed into the boost parameter.
The corresponding vector field is $\xi_n=\cos t\,n\partial_t+\sin t\,\nabla^in\partial_i$.

The gauge potential is a spacetime one-form.
Its Lie derivative along a vector field $\xi$ is
\begin{equation}
 (\mathcal L_\xi A)_\mu
 =\xi^\nu\partial_\nu A_\mu+A_\nu\partial_\mu\xi^\nu
 =\xi^\nu\nabla_\nu A_\mu+A_\nu\nabla_\mu\xi^\nu.
 \label{eq:boost-one-form-lie-derivative}
\end{equation}
Here $\nabla_\mu$ is the Levi--Civita covariant derivative, and color indices are suppressed.

The boost must be accompanied by a gauge transformation that restores $\nabla^iA_i=0$.
With $[X,Y]^a=f^{abc}X^bY^c$ and $D_\mu=\nabla_\mu+g[A_\mu,\,\cdot\,]$, the combined transformation is
\begin{subequations}
 \label{eq:selection-compensator}
\begin{equation}
 \bar\delta_n A_\mu=(\mathcal L_{\xi_n}A)_\mu-D_\mu\Lambda_n.
 \label{eq:selection-compensator-transformation}
\end{equation}
We determine $\Lambda_n$ by requiring the transformed field to remain in Coulomb gauge.
Define
\begin{equation}
 \mathsf M_C=-\nabla^iD_i.
 \label{eq:selection-compensator-operator}
\end{equation}
Taking the spatial divergence of \eqref{eq:selection-compensator-transformation} then gives
\begin{equation}
 0=\nabla^i\bar\delta_nA_i
  =\nabla^i(\mathcal L_{\xi_n}A)_i+\mathsf M_C\Lambda_n.
 \label{eq:selection-compensator-gauge-condition}
\end{equation}
A spatial divergence has zero average on $S^3$.
We choose $P_0\Lambda_n=0$ and invert $\mathsf M_C$ on mean-zero scalars:
\begin{equation}
 \Lambda_n=-\mathsf M_C'^{-1}\nabla^i(\mathcal L_{\xi_n}A)_i.
 \label{eq:selection-compensator-parameter}
\end{equation}
\end{subequations}
The prime denotes this restriction.
The inverse is defined perturbatively about $-\Delta_0$.

\paragraph*{Free external wave.}
We first evaluate the compensated boost of one free external wave, denoted $A_r^{(0)}$, from \eqref{eq:external}:
\begin{equation}
 A^{(0)}_{r0}=0,\qquad
 A^{(0)}_{ri}=e^{-\ii\omega_rt}\mathcal E_{ri}.
 \label{eq:selection-free-external-wave}
\end{equation}
The purpose is to show that its transformed temporal component also vanishes.
An individual free external gluon therefore does not generate the constant temporal mode that supplies the Ward source.
Define its scalar contraction with the boost direction by
\begin{equation}
 F_r:=\nabla^in\,\mathcal E_{ri}.
 \label{eq:selection-compensator-profile}
\end{equation}
Using \eqref{eq:boost-one-form-lie-derivative} and $\nabla_i\nabla_jn=-\gamma_{ij}n$, the spatial Lie derivative is
\begin{equation}
 \begin{aligned}
 (\mathcal L_{\xi_n}A^{(0)}_r)_i
 ={}&\cos t\,n\,\dot A^{(0)}_{ri}\\
 &+\sin t\bigl(\nabla^jn\,\nabla_jA^{(0)}_{ri}-nA^{(0)}_{ri}\bigr).
 \end{aligned}
 \label{eq:selection-free-boost}
\end{equation}
To take its divergence, use transversality and the curvature $R_{ij}=2\gamma_{ij}$ of the unit sphere.
The spatial term satisfies
\begin{equation}
 \begin{aligned}
 \nabla^i\bigl(\nabla^jn\,\nabla_j\mathcal E_{ri}
                  -n\mathcal E_{ri}\bigr)
 &=\nabla^jn\,\nabla^i\nabla_j\mathcal E_{ri}-F_r\\
 &=\nabla^jn\,R_j{}^l\mathcal E_{rl}-F_r=F_r.
 \end{aligned}
 \label{eq:selection-spatial-boost-divergence}
\end{equation}
In the first line, the Hessian term is $-n\nabla^i\mathcal E_{ri}=0$.
In the second, commuting the covariant derivatives gives the Ricci tensor because $\nabla^i\mathcal E_{ri}=0$.
The time derivative in \eqref{eq:selection-free-boost} contributes $-\ii\omega_r\cos t$, so
\begin{equation}
 \nabla^i(\mathcal L_{\xi_n}A^{(0)}_r)_i
 =(\sin t-\ii\omega_r\cos t)e^{-\ii\omega_rt}F_r.
 \label{eq:selection-free-boost-divergence}
\end{equation}

At free-field order $\mathsf M_C=-\Delta_0$.
To apply its inverse, we need the scalar Laplacian of $F_r$.
Writing $\nabla^2=\nabla^j\nabla_j$, the degree-one scalar equation and the curl equation in \eqref{eq:modes} give
\begin{subequations}
 \label{eq:selection-compensator-laplacians}
\begin{align}
 \nabla^2\nabla^in
 &=\nabla^i\Delta_0n+R^i{}_j\nabla^jn=-\nabla^in,
 \label{eq:selection-compensator-gradient-laplacian}\\
 \nabla^2\mathcal E_{ri}
 &=2\mathcal E_{ri}-\bigl((*\dd)^2\mathcal E_r\bigr)_i
  =(2-k_r^2)\mathcal E_{ri}.
 \label{eq:selection-compensator-vector-laplacian}
\end{align}
\end{subequations}
The second identity uses coexactness.
The product rule now yields
\begin{equation}
 \begin{aligned}
 \Delta_0F_r
 ={}&(\nabla^2\nabla^in)\mathcal E_{ri}
     +2(\nabla^j\nabla^in)\nabla_j\mathcal E_{ri}\\
 &+\nabla^in\,\nabla^2\mathcal E_{ri}\\
 ={}&-F_r-2n\nabla^i\mathcal E_{ri}+(2-k_r^2)F_r\\
 ={}&-(k_r^2-1)F_r.
 \end{aligned}
 \label{eq:selection-compensator-scalar-eigenvalue}
\end{equation}
The same transversality condition also gives
\begin{equation}
 \int F_r\dd V
 =\int\nabla^in\,\mathcal E_{ri}\dd V
 =-\int n\nabla^i\mathcal E_{ri}\dd V=0.
 \label{eq:selection-compensator-profile-mean}
\end{equation}
Thus $F_r$ belongs to the mean-zero subspace.
Substituting \eqref{eq:selection-free-boost-divergence} and \eqref{eq:selection-compensator-scalar-eigenvalue} into \eqref{eq:selection-compensator-parameter}, with $k_r^2=\omega_r^2$, gives
\begin{equation}
 \Lambda_n[A^{(0)}_r]
 =\frac{\ii\omega_r\cos t-\sin t}{\omega_r^2-1}
       e^{-\ii\omega_rt}F_r.
 \label{eq:selection-compensator-free}
\end{equation}
The denominator is nonzero for the physical levels $k_r\ge2$.

Differentiating \eqref{eq:selection-compensator-free} gives
\begin{equation}
 \partial_t\Lambda_n[A^{(0)}_r]
 =\cos t\,e^{-\ii\omega_rt}F_r
 =\cos t\,\nabla^in\,A^{(0)}_{ri}.
 \label{eq:selection-compensator-derivative}
\end{equation}
Since $A^{(0)}_{r0}=0$, the temporal Lie derivative contains only $A^{(0)}_{ri}\partial_t\xi_n^i$.
Hence
\begin{equation}
 \begin{aligned}
 \bar\delta_nA^{(0)}_{r0}
 &=A^{(0)}_{ri}\partial_t\xi_n^i-\partial_t\Lambda_n[A^{(0)}_r]\\
 &=\cos t\,\nabla^in\,A^{(0)}_{ri}-\partial_t\Lambda_n[A^{(0)}_r]=0.
 \end{aligned}
 \label{eq:selection-free-temporal-cancellation}
\end{equation}
The Ward source therefore comes from the interaction-generated field, whose temporal average we now compute.

\paragraph*{Interaction-generated temporal field.}
We expand the full field $A_\mu$ about the free field $A_\mu^{(0)}$:
\begin{equation}
 \begin{aligned}
 A_i&=A_i^{(0)}+g A_i^{(1)}+g^2A_i^{(2)}+\cdots,\\
 A_0&=c(t)+A_{0,\perp},\qquad c=P_0A_0,\\
 A_{0,\perp}&=g A_0^{(1)}+O(g^2),\qquad c=0\quad\text{before the boost}.
 \end{aligned}
 \label{eq:selection-perturbative-fields}
\end{equation}
The superscript $(r)$ labels the coefficient of $g^r$ in the field expansion.
The first nonlinear response $A_\mu^{(1)}$ is quadratic in $A^{(0)}$, and its Coulomb component $A_0^{(1)}$ has zero spatial average.
We ask whether the boost of this response can have a nonzero temporal average.
It can, because $\xi_n$ contains the degree-one harmonic $n$ and its gradient and thus mixes spherical-harmonic sectors.
The condition $P_0A_0^{(1)}=0$ therefore does not require $P_0(\mathcal L_{\xi_n}A^{(1)})_0$ to vanish.

To find the induced constant field, first expand the temporal component of the Lie derivative:
\begin{equation}
 \begin{aligned}
 (\mathcal L_{\xi_n}A)_0
 ={}&\xi_n^\mu\partial_\mu A_0+A_\mu\partial_t\xi_n^\mu\\
 ={}&\cos t\,n\,\dot A_0
     +\sin t\,\nabla^in\,\nabla_iA_0\\
 &-\sin t\,nA_0+\cos t\,\nabla^in\,A_i.
 \end{aligned}
 \label{eq:selection-temporal-lie-derivative}
\end{equation}
The compensated transformation in \eqref{eq:selection-compensator-transformation} also contains $-\partial_t\Lambda_n-g[A_0,\Lambda_n]$.
Since $P_0\Lambda_n=0$, the spatial average of $\partial_t\Lambda_n$ vanishes.
Thus
\begin{equation}
 \bar\delta_nc
 =P_0(\mathcal L_{\xi_n}A)_0-gP_0[A_0,\Lambda_n].
 \label{eq:selection-temporal-mean-transformation}
\end{equation}
At $c=0$, the temporal field starts at order $g$ and is quadratic in $A^{(0)}$, while the leading compensator is linear in $A^{(0)}$.
The commutator term in \eqref{eq:selection-temporal-mean-transformation} is therefore of order $g^2$ and cubic in the free field.
Multiplication by $gQ[A^{(0)}]$ gives a term of order $g^3$ containing five external fields, beyond the four-field tree identity.
We write the leading temporal mean as
\begin{equation}
 \bar\delta_nc^a=g m_n^a+O\bigl(g^2(A^{(0)})^3\bigr).
 \label{eq:selection-mean-variation-background}
\end{equation}

Insert the perturbative fields into \eqref{eq:selection-temporal-mean-transformation}, using the Lie derivative in \eqref{eq:selection-temporal-lie-derivative}.
The free contribution vanishes by the calculation above, leaving
\begin{equation}
 \begin{aligned}
 \bar\delta_nc^a
 =\frac{g}{V_{S^3}}\Bigg[&
 \cos t\,\partial_t\int nA_0^{(1)a}\dd V
 +\sin t\int\nabla^in\,\nabla_i A_0^{(1)a}\dd V\\
 &-\sin t\int nA_0^{(1)a}\dd V
 +\cos t\int\nabla^in\,A_i^{(1)a}\dd V\Bigg]
 +O\bigl(g^2(A^{(0)})^3\bigr).
 \end{aligned}
 \label{eq:selection-temporal-mean-expanded}
\end{equation}
Integration by parts evaluates the spatial transport term:
\begin{equation}
 \int\nabla^in\,\nabla_i A_0^{(1)a}\dd V
 =-\int(\Delta_0n)A_0^{(1)a}\dd V
 =3\int nA_0^{(1)a}\dd V.
 \label{eq:selection-temporal-transport-average}
\end{equation}
Coulomb gauge holds at each order, so the term containing the spatial response vanishes:
\begin{equation}
 \int\nabla^in\,A_i^{(1)a}\dd V
 =-\int n\nabla^iA_i^{(1)a}\dd V=0.
 \label{eq:selection-spatial-response-average}
\end{equation}
The spatial transport term contributes a factor of three, while the temporal covector term contributes minus one.
Combining them and using \eqref{eq:selection-mean-variation-background} gives
\begin{equation}
 m_n^a=\frac1{V_{S^3}}\left[
 \cos t\,\partial_t\int nA_0^{(1)a}\dd V
 +2\sin t\int nA_0^{(1)a}\dd V\right].
 \label{eq:selection-mean-variation-projection}
\end{equation}

\paragraph*{The Coulomb moment from Gauss' law.}
The boost calculation has reduced the temporal average to the weighted moment $\int nA_0^{(1)a}\dd V$.
Gauss' law now fixes this moment.
At first nonlinear order, the projected Poisson equation \eqref{eq:temporal-gauss} gives
\begin{equation}
 (-\Delta_0)A_0^{(1)a}=-(1-P_0)\rho^a[A^{(0)}].
 \label{eq:selection-quadratic-temporal-poisson}
\end{equation}
The mean-zero inverse in \eqref{eq:scalar-green} gives
\begin{equation}
 A_0^{(1)}=-G_0\rho[A^{(0)}],\qquad G_0n=\frac{n}{3},
 \label{eq:selection-coulomb-response-inverse}
\end{equation}
since $n$ is a degree-one harmonic with $-\Delta_0n=3n$.
Define the corresponding moment of the color density by
\begin{equation}
 N_n^a(t)=\int n\rho^a[A^{(0)}]\dd V.
 \label{eq:selection-mean-variation-moment}
\end{equation}
Using $-\Delta_0n=3n$ and integrating by parts on $S^3$ gives
\begin{equation}
 \begin{aligned}
 \int nA_0^{(1)a}\dd V
 &=\frac13\int(-\Delta_0n)A_0^{(1)a}\dd V
  =\frac13\int n(-\Delta_0)A_0^{(1)a}\dd V\\
 &=-\frac13\int n(1-P_0)\rho^a[A^{(0)}]\dd V
  =-\frac{N_n^a}{3}.
 \end{aligned}
 \label{eq:selection-mean-variation-temporal-moment}
\end{equation}
There is no spatial boundary term, and the constant part of the source drops out because the degree-one harmonic has zero spatial average.

Substituting this result into \eqref{eq:selection-mean-variation-projection} gives
\begin{equation}
 m_n^a=-\frac{\cos t\,\dot N_n^a+2\sin t\,N_n^a}{3V_{S^3}}.
 \label{eq:selection-mean-variation-source}
\end{equation}

The variation of the coupling in \eqref{eq:boost-constant-action} now gives the four-field source.
At $c=0$, the term containing $c^a\bar\delta_nQ^a$ vanishes, leaving
\begin{equation}
 \begin{aligned}
 \left.\bar\delta_n\!\left(g\int c^aQ^a[A^{(0)}]\dd t\right)\right|_{c=0}
 &=g\int(\bar\delta_nc^a)Q^a[A^{(0)}]\dd t\\
 &=g^2\int m_n^aQ^a[A^{(0)}]\dd t+O\bigl(g^3(A^{(0)})^5\bigr).
 \end{aligned}
 \label{eq:selection-background-coupling-variation}
\end{equation}
Both $m_n$ and $Q$ are quadratic in $A^{(0)}$, so the induced variation has the required four-field order:
\begin{equation}
 \bar\delta_nc=O\bigl(g(A^{(0)})^2\bigr),\quad
 Q=O\bigl((A^{(0)})^2\bigr)
 \quad\Longrightarrow\quad
 gQ\,\bar\delta_nc=O\bigl(g^2(A^{(0)})^4\bigr).
 \label{eq:selection-source-order-counting}
\end{equation}
The factor of $\ii$ from varying $e^{\ii S}$ cancels the overall $\ii$ in $\ii\mathcal M_4$, leaving the source \eqref{eq:selection-background-coupling-variation} in the Ward identity for the four-gluon amplitude.

For the stated vacuum prescription, subsection~\ref{app:boost-endpoints} derives the full functional identity and shows that the nonlinear endpoint difference vanishes at this order in \eqref{eq:boundary-quartic-cancellation}.
Combining that result with \eqref{eq:selection-background-coupling-variation} gives
\begin{equation}
 W^{(0)}_{\xi_n}\mathcal M_4
 +g^2\left[\int_{-\pi/2}^{\pi/2}Q^am_n^a\,\dd t\right]_{1234}=0.
 \label{eq:boost-identity}
\end{equation}
Here $\mathcal M_4$ is the full multilinear four-point coefficient, and $W_{\xi_n}^{(0)}$ acts by replacing one external wave at a time by its compensated free boost.
The nontrivial components of this Ward relation are evaluated on unshifted labels with $K=\pm1$.
Each replacement shifts one signed frequency by $\pm1$, so the surviving terms are a sum of amplitudes with shifted labels satisfying $K=0$.
The selection rule \eqref{eq:frequency-selection} applies to each shifted amplitude.
It sets $\mathcal M_4$ on the original $K=\pm1$ labels to zero, but does not set this sum to zero.
The brackets $[\,\cdot\,]_{1234}$ extract the coefficient of the four distinct external fields, with their colors retained.
We next determine when this source vanishes.

\subsection{When the source vanishes}
\label{app:boost-homogeneous}
To determine when \eqref{eq:boost-identity} is homogeneous, we express its source directly in terms of the external modes.

\paragraph*{Conditions on the external modes.}
The free total charge $Q[A^{(0)}]$ is time independent.
Integrating \eqref{eq:selection-mean-variation-source} by parts, with $\cos t=0$ at both endpoints, gives
\begin{subequations}
 \label{eq:boost-integrated-source}
\begin{align}
 X_n^a&:=\int_{-\pi/2}^{\pi/2}\sin t\,N_n^a(t)\,\dd t,
 \label{eq:boost-integrated-source-moment}\\
 \int_{-\pi/2}^{\pi/2}m_n^a\,\dd t&=-\frac{X_n^a}{V_{S^3}},
 \label{eq:boost-integrated-source-integral}\\
 W_{\xi_n}^{(0)}\mathcal M_4&=\frac{g^2}{V_{S^3}}[Q^aX_n^a]_{1234}.
 \label{eq:boost-integrated-source-ward}
\end{align}
\end{subequations}
Since $Q^a$ and $X_n^a$ are quadratic in the fields, the four-field coefficient consists of six assignments:
\begin{equation}
 \begin{aligned}
 [Q^aX_n^a]_{1234}
 ={}&[Q^a]_{12}[X_n^a]_{34}
     +[Q^a]_{34}[X_n^a]_{12}\\
 &+[Q^a]_{13}[X_n^a]_{24}
     +[Q^a]_{24}[X_n^a]_{13}\\
 &+[Q^a]_{14}[X_n^a]_{23}
     +[Q^a]_{23}[X_n^a]_{14}.
 \end{aligned}
 \label{eq:boost-source-pairings}
\end{equation}
Each of the three pair partitions has two assignments to $Q$ and $X_n$, and the repeated color index $a$ is summed.
Each bilinear coefficient $[\,\cdot\,]_{ij}$ includes both assignments of its two external fields.
We now take legs $1,2$ incoming and $3,4$ outgoing.
Other assignments follow by relabeling.

The source is evaluated on the unshifted labels entering \eqref{eq:boost-identity}.
The frequency shifts in \eqref{eq:selection-free-boost} preserve the incoming or outgoing character of each leg, since $|\omega|=k\ge2$.

We evaluate both source factors from the density in \eqref{eq:coulomb-action}, evaluated on the free field $A^{(0)}$.
Its spatial integral gives $Q^a$, while its integral weighted by $n$ gives $N_n^a$ in \eqref{eq:selection-mean-variation-moment}.
Insert the external waves $A_i=e^{-\ii\omega_it}\mathcal E_i$ from \eqref{eq:external}.
The coefficient containing legs $i,j$ receives two contributions, according to which leg is time differentiated.
Using $f^{aa_ja_i}=-f^{aa_ia_j}$ gives
\begin{equation}
 \begin{aligned}
 [\rho^a]_{ij}
 &=\bigl(-\ii\omega_j f^{aa_ia_j}
          -\ii\omega_i f^{aa_ja_i}\bigr)
       e^{-\ii(\omega_i+\omega_j)t}\,
       \mathcal E_i\cdot\mathcal E_j\\
 &=\ii(\omega_i-\omega_j)f^{aa_ia_j}
       e^{-\ii(\omega_i+\omega_j)t}\,
       \mathcal E_i\cdot\mathcal E_j.
 \end{aligned}
 \label{eq:boost-pair-density}
\end{equation}
For an incoming leg $i$ and an outgoing leg $j$, write $E_i=E^{\lambda_i}_{k_il_im_i}$ and $\alpha_i=(\lambda_i,k_i,l_i,m_i)$.
The outgoing wave is $\mathcal E_j=E_j^*$.
The normalization in \eqref{eq:modes} then gives
\begin{equation}
 \begin{aligned}
 [Q^a]_{ij}
 &=\ii(k_i+k_j)f^{aa_ia_j}e^{-\ii(k_i-k_j)t}
       \int E_i\cdot E_j^*\dd V\\
 &=2\ii k_i^2 f^{aa_ia_j}\delta_{\alpha_i\alpha_j}.
 \end{aligned}
 \label{eq:boost-pair-charge}
\end{equation}
The delta requires all four spatial labels to match and sets the time phase to one.
The colors can differ.
A zero pair transfer only fixes $k_i=k_j$ and does not ensure the other spatial labels match.
For two incoming or two outgoing legs, a nonzero spatial overlap also requires $k_i=k_j$, but then $\omega_i-\omega_j=0$.
Thus $[Q^a]_{12}=[Q^a]_{34}=0$, leaving four candidate terms in \eqref{eq:boost-source-pairings}.
For each matching incoming--outgoing pair in $Q$, we need only evaluate $X_n$ on its complementary pair.

For that remaining pair, the same density gives
\begin{equation}
 \begin{aligned}
 [X_n^a]_{ij}
 &=\ii(k_i+k_j)f^{aa_ia_j}
       \left(\int n E_i\cdot E_j^*\dd V\right)\\
 &\quad\times\int_{-\pi/2}^{\pi/2}
       \sin t\,e^{-\ii(k_i-k_j)t}\dd t.
 \end{aligned}
 \label{eq:boost-pair-moment}
\end{equation}
The scalar $n$ transforms with spins $(1/2,1/2)$.
Writing $r=k_j-k_i$, a helicity flip would require the spin differences in \eqref{eq:spins} to be
\begin{equation}
 \left(j_{-\lambda}(k+r)-j_\lambda(k),
       j'_{-\lambda}(k+r)-j'_\lambda(k)\right)
 =\left(\frac{r+2\lambda}{2},\frac{r-2\lambda}{2}\right).
 \label{eq:no-flip}
\end{equation}
Both differences would have to have magnitude at most $1/2$.
This is impossible because they differ by $2\lambda$.
For equal helicities the triangle and parity conditions allow only $r=\pm1$.
For these two values,
\begin{equation}
 \begin{aligned}
 \int_{-\pi/2}^{\pi/2}\sin t\,e^{\ii rt}\dd t
 &=\int_{-\pi/2}^{\pi/2}\sin t\cos t\,\dd t
   +\ii r\int_{-\pi/2}^{\pi/2}\sin^2t\,\dd t\\
 &=\frac{\ii r\pi}{2},\qquad r=\pm1.
 \end{aligned}
 \label{eq:boost-pair-time-integral}
\end{equation}
The first integrand is odd, while the second integral is $\pi/2$.
Thus the time factor is nonzero for every allowed level difference.
The remaining test is the spatial overlap with the chosen harmonic $n$.

To obtain the ordered Ward identities, collect the four candidate terms according to their color factors in \eqref{eq:colors}:
\begin{subequations}
 \label{eq:boost-source-channel-coefficients}
\begin{align}
 c_t S_t&=[Q^a]_{13}[X_n^a]_{24}+[Q^a]_{24}[X_n^a]_{13},
 \label{eq:boost-source-channel-t}\\
 c_u S_u&=[Q^a]_{14}[X_n^a]_{23}+[Q^a]_{23}[X_n^a]_{14}.
 \label{eq:boost-source-channel-u}
\end{align}
\end{subequations}
Here $S_t,S_u$ are the kinematic coefficients obtained by factoring out the indicated color tensors.
Using $c_u=c_t-c_s$ gives
\begin{equation}
 [Q^aX_n^a]_{1234}=c_tS_t+c_uS_u
                 =-c_sS_u+c_t(S_t+S_u).
 \label{eq:boost-source-color-projection}
\end{equation}
Comparing the coefficients of $c_s,c_t$ in \eqref{eq:ddm} and \eqref{eq:boost-integrated-source-ward} gives the two ordered sources,
\begin{equation}
 \begin{aligned}
 W^{(0)}_{\xi_n}A(1234)&=\frac{g^2}{2V_{S^3}}S_u,\\
 W^{(0)}_{\xi_n}A(1324)&=-\frac{g^2}{2V_{S^3}}(S_t+S_u).
 \end{aligned}
 \label{eq:joint-boost-ordered-sources}
\end{equation}
For a specified boost, apply the following tests to the unshifted external labels before the boost acts on any leg.
\begin{itemize}
\item If no incoming spatial mode matches an outgoing one in all four labels $(\lambda,k,l,m)$, every $Q$ coefficient vanishes.
Both ordered Ward identities are then homogeneous.
\item For each matching pair, check the complementary pair.
Its contribution vanishes if the helicities differ, $|k_i-k_j|\ne1$, or the overlap $\int n E_i\cdot E_j^*\dd V$ is zero.
If every matching pair has a vanishing complementary contribution, both ordered sources vanish.
\item If nonzero contributions survive, evaluate their sums.
The source for $A(1234)$ vanishes if and only if $S_u=0$.
The source for $A(1324)$ vanishes if and only if $S_t+S_u=0$.
Both vanish precisely when $S_t=S_u=0$, including any cancellations between nonzero pairings.
\end{itemize}
For a homogeneous identity under all de Sitter boosts, the corresponding condition must hold for each of the four real harmonics in \eqref{eq:boost-real-harmonics}.

\paragraph*{An example with a nonzero source.}
We use the complex combination of the first two real boosts:
\begin{equation}
 n=n_1+\ii n_2=\cos\chi\,e^{\ii\theta}=\pi Y_{1,1,0}.
 \label{eq:boost-complex-harmonic}
\end{equation}
The last equality follows from \eqref{eq:scalar-explicit} and fixes the normalization used below.
Choose the external modes entering the Ward relation as follows:
\begin{subequations}
 \label{eq:boost-matching-example-modes}
\begin{align}
 (\epsilon_1,\epsilon_2,\epsilon_3,\epsilon_4)&=(+,+,-,-),
 \label{eq:boost-matching-example-modes-directions}\\
 \lambda_i&=+1,
 \label{eq:boost-matching-example-modes-helicities}\\
 \bigl((k_i,l_i,m_i)\bigr)_{i=1}^{4}
 &=\bigl((2,0,0),(2,1,-1),(3,1,0),(2,1,-1)\bigr).
 \label{eq:boost-matching-example-modes-labels}
\end{align}
\end{subequations}
Denote this unshifted external configuration by $\boldsymbol{\mathsf a}$.
Here $K=2+2-3-2=-1$.
The only identical incoming--outgoing pair is $2,4$, so $[Q^a]_{ij}=0$ for every other pair.
The remaining pair $1,3$ has equal helicities and satisfies $k_3-k_1=1$, $l_3-l_1=1$, and $m_3-m_1=0$, as required by the chosen boost $n=\cos\chi\,e^{\ii\theta}$.
Its boost overlap is nonzero.
In our harmonic convention,
\begin{subequations}
 \label{eq:boost-matching-example-overlaps}
\begin{align}
 \int\mathcal E_2\cdot\mathcal E_4\,\dd V&=2,
 \label{eq:boost-matching-example-overlaps-charge}\\
 \int n\,\mathcal E_1\cdot\mathcal E_3\,\dd V&=\sqrt2.
 \label{eq:boost-matching-example-overlaps-boost}
\end{align}
\end{subequations}
For \eqref{eq:boost-matching-example-modes}, the signed frequencies are $(\omega_1,\omega_2,\omega_3,\omega_4)=(2,2,-3,-2)$.
Thus the $2,4$ pair has frequency sum zero and difference four, whereas the $1,3$ pair has frequency sum $-1$ and difference five.
Applying the spatial integrals and using \eqref{eq:boost-matching-example-overlaps} gives
\begin{subequations}
 \label{eq:boost-matching-example-density}
\begin{align}
 [Q^a]_{24}
 &=\ii(2-(-2))f^{aa_2a_4}
       \int\mathcal E_2\cdot\mathcal E_4\dd V
   =8\ii f^{aa_2a_4},
 \label{eq:boost-matching-example-density-charge}\\
 [N_n^a(t)]_{13}
 &=\ii(2-(-3))e^{\ii t}f^{aa_1a_3}
       \int n\mathcal E_1\cdot\mathcal E_3\dd V
   =5\ii\sqrt2\,e^{\ii t}f^{aa_1a_3}.
 \label{eq:boost-matching-example-density-moment}
\end{align}
\end{subequations}
Equation~\eqref{eq:boost-pair-time-integral} with $r=k_3-k_1=1$ then gives
\begin{equation}
 [X_n^a]_{13}=5\ii\sqrt2\,f^{aa_1a_3}
       \frac{\ii\pi}{2}
       =-\frac{5\pi}{\sqrt2}f^{aa_1a_3}.
 \label{eq:boost-matching-example-source-moment}
\end{equation}
Only the $Q_{24}X_{13}$ assignment survives, so there is no cancellation between pairings.
The source is
\begin{equation}
 [Q^aX_n^a]_{1234}
 =[Q^a]_{24}[X_n^a]_{13}
 =-20\ii\sqrt2\,\pi\,c_t,
 \label{eq:boost-example-color-source}
\end{equation}
where $f^{aa_2a_4}f^{aa_1a_3}=c_t$ by \eqref{eq:colors}.
Thus $S_t=-20\ii\sqrt2\,\pi$ and $S_u=0$.
By \eqref{eq:joint-boost-ordered-sources}, the Ward relation for $A(1234)$ is homogeneous and that for $A(1324)$ has a nonzero source.
Using $V_{S^3}=2\pi^2$ in \eqref{eq:boost-integrated-source-ward} gives
\begin{subequations}
 \label{eq:boost-matching-example-ward}
\begin{align}
 \frac{g^2}{V_{S^3}}[Q^aX_n^a]_{1234}&=-\frac{10\ii\sqrt2\,g^2}{\pi}c_t,
 \label{eq:boost-matching-example-ward-source}\\
 \bigl(W_{\xi_n}^{(0)}A(1234)\bigr)[\boldsymbol{\mathsf a}]&=0,
 \label{eq:boost-matching-example-ward-1234}\\
 \bigl(W_{\xi_n}^{(0)}A(1324)\bigr)[\boldsymbol{\mathsf a}]&=\frac{5\ii\sqrt2\,g^2}{\pi}.
 \label{eq:boost-matching-example-ward-1324}
\end{align}
\end{subequations}

\paragraph*{Checking the shifted amplitudes.}
The source calculation predicts a nonzero Ward sum for $A(1324)$ and a vanishing sum for $A(1234)$.
We now verify both predictions by evaluating the amplitudes with one boosted external wave.
The boost acts on each external wave separately, so we first find its expansion in the transverse harmonics of \eqref{eq:modes}.
Here $A_r$ denotes the free wave $A_r^{(0)}$ used in subsection~\ref{app:boost-source}.
For a wave on leg $r$, write
\begin{equation}
 \bar\delta_n A_{ri}(t,x)
 =\sum_\beta c_{\beta r}e^{-\ii\omega_\beta t}
       \mathcal E_{\beta i}(x).
 \label{eq:boost-example-mode-expansion}
\end{equation}
Here $\beta$ labels the target spatial mode, with the same incoming or outgoing assignment as leg $r$.
Its signed frequency is $\omega_\beta=\epsilon_r k_\beta$.
The boost preserves the free equations, and its factors $\cos t$ and $\sin t$ allow only $\omega_\beta=\omega_r\pm1$.
Thus each allowed target harmonic has a definite frequency, and its coefficient can be extracted at $t=0$.

At free-field order, \eqref{eq:selection-compensator-transformation} is the Lie derivative minus the gradient of the compensating gauge parameter.
Setting $t=0$ in \eqref{eq:selection-free-boost} removes the spatial transport term.
Using $\dot A_r=-\ii\omega_r A_r$ gives
\begin{equation}
 \bar\delta_n A_{ri}(0,x)
 =-\ii\omega_r n(x)\mathcal E_{ri}(x)
   -\nabla_i\Lambda_n[A_r](0,x).
 \label{eq:boost-example-initial-variation}
\end{equation}
To extract $c_{\beta r}$, multiply by $\mathcal E_\beta^{*i}$ and integrate over $S^3$.
The gauge term has zero projection because the target harmonic is transverse and the sphere has no boundary:
\begin{equation}
 \int_{S^3}\mathcal E_\beta^{*i}\nabla_i\Lambda_n[A_r]\dd V
 =-\int_{S^3}\Lambda_n[A_r]\nabla_i\mathcal E_\beta^{*i}\dd V=0.
 \label{eq:boost-example-gradient-projection}
\end{equation}
All time phases in \eqref{eq:boost-example-mode-expansion} equal one at $t=0$.
Orthogonality and the norm $k_\beta$ in \eqref{eq:modes} therefore give
\begin{equation}
 \begin{aligned}
 \int_{S^3}\mathcal E_\beta^{*i}\bar\delta_n A_{ri}(0,x)\dd V
 &=\sum_\gamma c_{\gamma r}
       \int_{S^3}\mathcal E_\beta^*\!\cdot\mathcal E_\gamma\dd V\\
 &=k_\beta c_{\beta r}.
 \end{aligned}
 \label{eq:boost-example-normalized-projection}
\end{equation}
Projecting \eqref{eq:boost-example-initial-variation} then yields
\begin{equation}
 c_{\beta r}
 =-\frac{\ii\omega_r}{k_\beta}
       \int_{S^3}n\,\mathcal E_\beta^*\!\cdot\mathcal E_r\dd V.
 \label{eq:boost-example-projection-coefficient}
\end{equation}
The numerator contains the frequency of the original wave.
The denominator is the norm of the target harmonic.
For an outgoing leg, \eqref{eq:external} gives $\omega_r=-k_r$, $\mathcal E_r=E_r^*$ and $\mathcal E_\beta=E_\beta^*$.
The overlap in \eqref{eq:boost-example-projection-coefficient} therefore contains $E_\beta\cdot E_r^*$.

For the unshifted configuration $\boldsymbol{\mathsf a}$, the frequency sum is $K=-1$.
A contributing term must therefore raise one signed frequency by one to reach $K=0$.
Let $\beta_r$ be this target mode on leg $r$ and set $c_r=c_{\beta_r r}$.
The three nonzero possibilities are listed below.
The incoming and outgoing assignments remain $(+,+,-,-)$, and all four helicities remain $+1$.
\begin{center}
\begin{tabular}{c c c}
\hline
Leg $r$ & $\bigl((k_i,l_i,m_i)\bigr)_{i=1}^4$ & $c_r$ \\
\hline
$1$ & $\bigl((3,1,0),(2,1,-1),(3,1,0),(2,1,-1)\bigr)$
    & $-2\ii\sqrt2/3$ \\[4pt]
$2$ & $\bigl((2,0,0),(3,2,-1),(3,1,0),(2,1,-1)\bigr)$
    & $-2\ii/\sqrt3$ \\[4pt]
$3$ & $\bigl((2,0,0),(2,1,-1),(2,0,0),(2,1,-1)\bigr)$
    & $3\ii/\sqrt2$ \\[2pt]
\hline
\end{tabular}
\end{center}
The first two terms raise an incoming level from $2$ to $3$.
The third lowers the outgoing level on leg $3$ from $3$ to $2$.
A contribution from leg $4$ would require a transverse harmonic with $k_4=1$, which is absent.
Thus only the third configuration has all four levels equal to $2$.
In the first and third configurations, the incoming and outgoing spatial modes match pairwise.
The colors remain independent external labels.

Using the harmonics of appendix~\ref{app:harmonics} and $n=\cos\chi\,e^{\ii\theta}$, the three spatial projections are
\begin{equation}
 \left(\int_{S^3}n\,\mathcal E_{\beta_r}^*\!\cdot
       \mathcal E_r\dd V\right)_{r=1,2,3}
 =(\sqrt2,\sqrt3,\sqrt2).
 \label{eq:boost-example-target-overlaps}
\end{equation}
The first and third entries are the overlap already evaluated in \eqref{eq:boost-matching-example-overlaps-boost}.
Substituting $(\omega_1,\omega_2,\omega_3)=(2,2,-3)$ and $(k_{\beta_1},k_{\beta_2},k_{\beta_3})=(3,3,2)$ into \eqref{eq:boost-example-projection-coefficient} gives the coefficients listed in the table.
In particular, the sign of $c_3$ follows from the negative signed frequency of the outgoing wave.

Let $A^{[r]}$ denote the amplitude on the shifted configuration in row $r$, without the coefficient $c_r$.
For either color ordering, the free-leg Ward operator is the weighted sum
\begin{equation}
 \bigl(W_{\xi_n}^{(0)}A\bigr)[\boldsymbol{\mathsf a}]
 =c_1A^{[1]}+c_2A^{[2]}+c_3A^{[3]}.
 \label{eq:boost-example-ward-sum}
\end{equation}
The argument on the left denotes the original configuration with $K=-1$.
Each amplitude on the right has one shifted external wave and total signed frequency $K=0$.

For each shifted configuration, the finite sums in \eqref{eq:complete-channel} give the three channel values below.
The last two columns use the channel combinations and the factor $-1/2$ in \eqref{eq:ddm}.
All entries are in units of $g^2/\pi$.
\begin{center}
\begin{tabular}{c r r r r r}
\hline
$r$ & $\mathcal F_{12|34}$ & $\mathcal F_{13|24}$
 & $\mathcal F_{14|23}$ & $A^{[r]}(1234)$ & $A^{[r]}(1324)$ \\
\hline
$1$ & $-10$ & $-11$ & $-10$ & $0$ & $21/2$ \\
$2$ & $-5\sqrt6$ & $11\sqrt6$ & $-11\sqrt6$ & $-3\sqrt6$ & $0$ \\
$3$ & $-8$ & $0$ & $-16$ & $-4$ & $8$ \\
\hline
\end{tabular}
\end{center}
Multiplying by the boost coefficients $c_r$ in \eqref{eq:boost-example-ward-sum} gives both Ward sums:
\begin{equation}
 \frac1{g^2}
 \begin{pmatrix}
 (W_{\xi_n}^{(0)}A(1234))[\boldsymbol{\mathsf a}]\\
 (W_{\xi_n}^{(0)}A(1324))[\boldsymbol{\mathsf a}]
 \end{pmatrix}
 =\frac{\ii\sqrt2}{\pi}
 \begin{pmatrix}0+6-6\\-7+0+12\end{pmatrix}
 =\begin{pmatrix}0\\5\ii\sqrt2/\pi\end{pmatrix}.
 \label{eq:boost-example-expanded-ward}
\end{equation}
The three terms in each row correspond to shifted legs $1,2,3$.
They reproduce \eqref{eq:boost-matching-example-ward}.

\subsection{Completeness of the sourced boost Ward identity}
\label{app:boost-endpoints}
Subsection~\ref{app:boost-source} computed the temporal-background response $m_n$, and subsection~\ref{app:boost-homogeneous} determined when its source vanishes.
It remains to show that this is the complete source at order $g^2$ with four external fields.
We do this by collecting the endpoint contributions into one term and showing that it vanishes for the stated Feynman prescription.

\paragraph*{The tree functional.}
We use the free field $A^{(0)}$ and its first nonlinear response $A^{(1)}$ from \eqref{eq:selection-perturbative-fields}.
The cubic interaction generates this response, which is quadratic in $A^{(0)}$.
The vertices in \eqref{eq:vertices} include their couplings, so write $\mathscr S_3=S_3/g$ and $\mathscr S_4=S_4/g^2$.
The four-field tree functional combines the quartic contact interaction with exchange through this response:
\begin{align}
 \mathcal T_4[A^{(0)}]&=\underbrace{\mathscr S_4[A^{(0)}]}_{\text{contact}}
 +\underbrace{\frac12\langle J,A^{(1)}\rangle}_{\text{exchange}},
 \label{eq:selection-current-tree-functional}\\
 \mathcal M_4&=g^2[\mathcal T_4]_{1234}.
 \label{eq:selection-current-amplitude}
\end{align}
Here $J$ is the cubic current, defined before imposing Coulomb gauge, and the pairing is bilinear:
\begin{align}
 J^\mu[A^{(0)}]&:=\frac{\delta\mathscr S_3}{\delta A_\mu^{(0)}},
 \label{eq:selection-cubic-current}\\
 \langle j,u\rangle&:=\int_{t_{\rm i}}^{t_{\rm f}}\dd t\int_{S^3}\dd V\,j^{a\mu}u_\mu^a.
 \label{eq:selection-current-pairing}
\end{align}
There is no complex conjugation in this action pairing.
The quadratic current $J[A^{(0)}]$ produces the response $A^{(1)}=\ii G_{\rm F}J$.
Here $G_{\rm F}$ contains both the transverse propagator \eqref{eq:transverse-propagator} and the instantaneous temporal propagator \eqref{eq:g00}, whose scalar inverse acts on fields of zero spatial average.
The constant temporal field $c$ is retained separately as in B.1.
Consequently, the exchange contribution is
\begin{equation}
 \frac12\langle J,A^{(1)}\rangle
 =\frac{\ii}{2}\langle J,G_{\rm F}J\rangle.
 \label{eq:selection-current-exchange-graphs}
\end{equation}
For example, the current $J_{12}$ generated by legs 1 and 2 produces $A_{12}^{(1)}=\ii G_{\rm F}J_{12}$, which couples to the current $J_{34}$ at the other vertex.
Extracting the coefficient of all four external waves gives the three pairings $12|34$, $13|24$ and $14|23$, each with transverse and instantaneous exchange.
The factor $1/2$ removes the double counting of the two cubic insertions, since interchanging the currents gives the same graph.

The linear Maxwell operator, with $f_{\mu\nu}[u]=2\nabla_{[\mu}u_{\nu]}$, is
\begin{equation}
 (\mathsf Ku)^\mu=\nabla_\nu f^{\nu\mu}[u].
 \label{eq:selection-maxwell-operator}
\end{equation}
Varying the cubic vertex in \eqref{eq:cubic-action} gives the current explicitly:
\begin{equation}
 J^\mu[A^{(0)}]
 =\nabla_\nu[A^{(0)\nu},A^{(0)\mu}]
   +[A_\nu^{(0)},f^{\nu\mu}[A^{(0)}]].
 \label{eq:selection-cubic-current-explicit}
\end{equation}
The bracket is $[X,Y]^a=f^{abc}X^bY^c$, as in B.1.
The response satisfies
\begin{equation}
 \mathsf K A^{(1)}+J=R,\qquad
 R^\mu=\left(\frac{Q}{V_{S^3}},0\right).
 \label{eq:selection-current-response}
\end{equation}
Indeed, $J^0=\rho[A^{(0)}]$ and $A_0^{(1)}=-G_0\rho[A^{(0)}]$ leave only the constant temporal remainder.
The spatial residual has zero transverse projection by the propagator equation and zero divergence by current conservation and $\dot Q=0$, so it vanishes on $S^3$.
Multiplying the exchange term in \eqref{eq:selection-current-exchange-graphs} by $\ii g^2$ gives the exchange diagram $(\ii g)^2\langle J,G_{\rm F}J\rangle/2$.
\paragraph*{Varying the external waves.}
We vary the external legs directly.
Write $L=\mathcal L_{\xi_n}$ and denote the free compensator $\Lambda_n[A^{(0)}]$ from B.1 by $\Lambda_n$.
The free transformation and its first nonlinear gauge correction are
\begin{equation}
 \delta_n^{(0)}A^{(0)}=L A^{(0)}-\dd\Lambda_n,
 \qquad C_\mu:=[A_\mu^{(0)},\Lambda_n],\qquad C_0=0.
 \label{eq:selection-current-compensator}
\end{equation}
The nonlinear correction is $-gC$.
At quartic order, its action on $\mathscr S_3$ cancels the free variation of $\mathscr S_4$, giving
\begin{equation}
 \delta_n^{(0)}\mathscr S_4=\langle J,C\rangle.
 \label{eq:selection-current-quartic-identity}
\end{equation}
The cubic boundary term is zero because $A_0^{(0)}=0$, and the conformal boundary flux is zero because $\xi_n^0=0$ at both endpoints.

The exchange term varies through its two currents:
\begin{equation}
 \begin{aligned}
 \delta_n^{(0)}\!\left(\frac12\langle J,\ii G_{\rm F}J\rangle\right)
 &=\frac12\langle\delta_n^{(0)}J,\ii G_{\rm F}J\rangle
 +\frac12\langle J,\ii G_{\rm F}\delta_n^{(0)}J\rangle\\
 &=\langle\delta_n^{(0)}J,A^{(1)}\rangle.
 \end{aligned}
 \label{eq:selection-current-exchange-variation}
\end{equation}
The two terms are equal because the fixed Feynman propagator is symmetric under the bilinear pairing.

To evaluate this exchange variation, we need the boost variation of $J$.
Write $J'[u]$ for its variation in the direction $u$.
The Yang--Mills equation $D_\nu F^{\nu\mu}$ transforms in the adjoint representation under $\delta_{\Lambda_n}A=\dd\Lambda_n+g[A,\Lambda_n]$.
Expanding this covariance to first order in $g$, with $\Lambda_n$ held fixed, gives
\begin{equation}
 J'[\dd\Lambda_n]+\mathsf K[A^{(0)},\Lambda_n]
       =[\mathsf K A^{(0)},\Lambda_n]=0.
 \label{eq:selection-current-gauge-covariance}
\end{equation}
The last equality uses the free Maxwell equation.
Thus the gauge part $-\dd\Lambda_n$ of the compensated boost contributes $+\mathsf KC$ to $\delta_n^{(0)}J$.

For the conformal part, the cubic action varies only by a boundary term.
Differentiate this statement with respect to a variation $v$ with compact support inside the strip.
The symmetry of the cubic Hessian and integration by parts give
\begin{equation}
 \begin{aligned}
 0&=\langle J'[v],L A^{(0)}\rangle+\langle J,Lv\rangle\\
  &=\langle v,J'[L A^{(0)}]+L^{\rm T}J\rangle.
 \end{aligned}
 \label{eq:selection-current-conformal-covariance}
\end{equation}
Here $L^{\rm T}$ is the formal transpose under \eqref{eq:selection-current-pairing}.
Since $v$ is arbitrary in the interior, this gives $J'[L A^{(0)}]=-L^{\rm T}J$.
Combining the gauge and conformal parts yields
\begin{equation}
 \delta_n^{(0)}J=-L^{\rm T}J+\mathsf KC.
 \label{eq:selection-current-variation}
\end{equation}
These identities apply to the full color tensor and use the color Jacobi identity.
The compactly supported variation establishes the local current identity without imposing endpoint conditions on the sourced field $A^{(1)}$.

\paragraph*{Bulk and boundary contributions.}
We insert \eqref{eq:selection-current-variation} into the exchange variation \eqref{eq:selection-current-exchange-variation} and add the contact variation \eqref{eq:selection-current-quartic-identity}.
Transferring $L$ and $\mathsf K$ by integration by parts produces boundary terms, which we keep explicitly.
Define $e_u^i=\dot u^i-\nabla^iu_0$ and $\mathcal L_2[A^{(1)}]=-f_{\mu\nu}[A^{(1)}]f^{\mu\nu}[A^{(1)}]/4$.
The Maxwell Green identity gives
\begin{equation}
 \langle\mathsf KC,A^{(1)}\rangle-\langle\mathsf K A^{(1)},C\rangle
 =\left[\int(e_{A^{(1)}}^iC_i-e_C^iA_i^{(1)})\dd V\right]_{t_{\rm i}}^{t_{\rm f}}.
 \label{eq:selection-current-green-identity}
\end{equation}
The cylinder boost is conformal Killing, and four-dimensional Maxwell theory is conformally invariant.
Its quadratic action therefore varies by $[\int\xi_n^0\mathcal L_2[A^{(1)}]\dd V]_{t_{\rm i}}^{t_{\rm f}}$.
Separating the Euler variation from its electric surface term yields
\begin{equation}
 \langle\mathsf K A^{(1)},L A^{(1)}\rangle
 =\left[\int\left(\xi_n^0\mathcal L_2[A^{(1)}]-e_{A^{(1)}}^i(L A^{(1)})_i\right)\dd V\right]_{t_{\rm i}}^{t_{\rm f}}.
 \label{eq:selection-current-maxwell-boundary}
\end{equation}
This identity expresses the bulk integral as a boundary contribution for the sourced response $A^{(1)}$, even though $\mathsf K A^{(1)}$ is generally nonzero.
Using $J=R-\mathsf K A^{(1)}$ in the bulk terms gives
\begin{equation}
 \begin{aligned}
 &\langle J,C-L A^{(1)}\rangle
       +\langle\mathsf K A^{(1)},C\rangle\\
 &\qquad=\langle R,C-L A^{(1)}\rangle
       +\langle\mathsf K A^{(1)},L A^{(1)}\rangle,
 \end{aligned}
 \label{eq:selection-current-bulk-cancellation}
\end{equation}
The last term is a boundary contribution by \eqref{eq:selection-current-maxwell-boundary}.
Together with the surface terms from the transpose and \eqref{eq:selection-current-green-identity}, this gives
\begin{equation}
 \begin{aligned}
 \delta_n^{(0)}\mathcal T_4
 &=\langle J,C\rangle+\langle-L^{\rm T}J+\mathsf KC,A^{(1)}\rangle\\
 &=\langle R,C-L A^{(1)}\rangle+B_{\rm end}.
 \end{aligned}
 \label{eq:selection-current-bulk-identity}
\end{equation}
The terms proportional to $\xi_n^0$ vanish at both endpoints.
We will show below that $A_i^{(1)}=\dot A_i^{(1)}=0$, which also implies $(L A^{(1)})_i=0$ there.
These conditions leave only the Coulomb boundary term in the full surface contribution
\begin{equation}
 B_{\rm end}:=\left[\int\dd V\left\{
 \xi_n^0\bigl(J^\mu A_\mu^{(1)}+\mathcal L_2[A^{(1)}]\bigr)
 +e_{A^{(1)}}^i\bigl(C_i-(L A^{(1)})_i\bigr)-e_C^iA_i^{(1)}
 \right\}\right]_{t_{\rm i}}^{t_{\rm f}}.
 \label{eq:selection-current-endpoint-total}
\end{equation}
Since $R^i=C_0=0$, the bulk term is $-\int\dd t\,Q^aP_0(L A^{(1)})^a_0$.
Subsection~\ref{app:boost-source} identified this temporal mean with $m_n$ in \eqref{eq:selection-mean-variation-projection}.
We have therefore obtained
\begin{equation}
 \delta_n^{(0)}\mathcal T_4
 =-\int_{t_{\rm i}}^{t_{\rm f}}Q^am_n^a\dd t+B_{\rm end}.
 \label{eq:selection-current-master-identity}
\end{equation}
It remains to evaluate $B_{\rm end}$.

\paragraph*{The endpoint difference.}
First consider the transverse response to a pair of external waves, with $\Omega=\omega_i+\omega_j$.
For a fixed transverse harmonic $\mathcal E_k$ of level $k$, let $A_k^{(1)}$ denote its coefficient in the response.
The harmonic has norm squared $k$, so the corresponding current coefficient is
\begin{equation}
 J_k(t):=\frac1k\int_{S^3}\mathcal E_k^*(x)\!\cdot J(t,x)\dd V.
 \label{eq:selection-current-mode-coefficient}
\end{equation}
Consequently, \eqref{eq:transverse-propagator} gives a factor $1/(2k)$ in the response to $J_k$.
Suppressing the time-independent coefficient in $J_k(t)\propto e^{-\ii\Omega t}$, we obtain the endpoint values
\begin{align}
 A_k^{(1)}(t_{\rm i})&=\frac{\ii}{2k}e^{\ii kt_{\rm i}}T(\Omega+k),
 \label{eq:selection-first-response-initial}\\
 A_k^{(1)}(t_{\rm f})&=\frac{\ii}{2k}e^{-\ii kt_{\rm f}}T(\Omega-k).
 \label{eq:selection-first-response-final}
\end{align}
Here $T$ is the time integral in \eqref{eq:T(K)}.
The cubic support below \eqref{eq:cubic} requires
\begin{equation}
 |k_i-k_j|+1\le k\le k_i+k_j-1,\qquad k_i+k_j+k\in2\mathbb Z.
 \label{eq:selection-endpoint-cubic-rules}
\end{equation}
Hence $\Omega\pm k$ are nonzero even integers, and both time integrals vanish.
Differentiating the Feynman integral gives
\begin{equation}
 \dot A_k^{(1)}(t_{\rm i})=\ii k A_k^{(1)}(t_{\rm i}),\qquad
 \dot A_k^{(1)}(t_{\rm f})=-\ii k A_k^{(1)}(t_{\rm f}).
 \label{eq:selection-first-response-derivatives}
\end{equation}
Thus
\begin{equation}
 A_i^{(1)}=\dot A_i^{(1)}=0\qquad(t=t_{\rm i},t_{\rm f}).
 \label{eq:selection-first-response-endpoints}
\end{equation}
Together with $\xi_n^0=\partial_i\xi_n^0=0$, this also gives $(L A^{(1)})_i=0$ at each endpoint.
Every term in \eqref{eq:selection-current-endpoint-total} then vanishes separately except the longitudinal electric contribution:
\begin{equation}
 B_{\rm end}=-\left[\int\nabla^iA_0^{(1)}\,C_i\dd V\right]_{t_{\rm i}}^{t_{\rm f}}.
 \label{eq:selection-current-coulomb-boundary}
\end{equation}

At each endpoint, the compensator in \eqref{eq:selection-compensator-free} is proportional to $\sin t\,e^{-\ii\omega_rt}$.
Each four-field contribution therefore has time dependence $\sin t\,e^{-\ii Kt}$ and contains one degree-one harmonic $n$ in its spatial integral.
The antipodal parities of $n$ and the external vectors are $-1$ and $(-1)^{k_r}$, while $G_0$ and covariant differentiation preserve parity.
A nonzero integral requires $\sum_rk_r$, and hence $K$, to be odd.
Consequently
\begin{equation}
 [\sin t\,e^{-\ii Kt}]_{-\pi/2}^{\pi/2}
 =2\cos(\pi K/2)=0\qquad(K\text{ odd}).
 \label{eq:selection-quartic-endpoint-parity}
\end{equation}
Here $K=\sum_r\omega_r$ is evaluated on the unshifted labels, as in \eqref{eq:boost-identity}.
The nontrivial Ward relations start from $K=\pm1$ and involve shifted amplitudes with $K=0$, so \eqref{eq:selection-quartic-endpoint-parity} applies to both cases.
The boundary integral can be nonzero at either endpoint, but its two values agree.
This proves
\begin{equation}
 B_{\rm end}=0.
 \label{eq:boundary-quartic-cancellation}
\end{equation}
The free Ward operator acts on each external leg.
Extracting the coefficient of the four external fields in \eqref{eq:selection-current-amplitude} therefore gives
\begin{equation}
 W_{\xi_n}^{(0)}\mathcal M_4
 =g^2[\delta_n^{(0)}\mathcal T_4]_{1234}.
 \label{eq:selection-current-ward-action}
\end{equation}
Substituting \eqref{eq:selection-current-master-identity} with $B_{\rm end}=0$ yields
\begin{equation}
 W_{\xi_n}^{(0)}\mathcal M_4
 +g^2\left[\int_{t_{\rm i}}^{t_{\rm f}}Q^am_n^a\dd t\right]_{1234}=0.
 \label{eq:selection-current-complete-ward}
\end{equation}
This is the sourced identity anticipated in \eqref{eq:boost-identity}.
The endpoint calculation establishes that no additional term modifies it, so the vanishing conditions in subsection~\ref{app:boost-homogeneous} apply to the complete source.

Equivalently, restoring $c=0$ after the boost requires a spatially constant gauge parameter $g\alpha_n(t)$ with
\begin{align}
 \dot\alpha_n^a&=m_n^a,
 \label{eq:boost-color-frame-shift-parameter}\\
 \alpha_n^a(t_{\rm f})-\alpha_n^a(t_{\rm i})&=-\frac{X_n^a}{V_{S^3}}.
 \label{eq:boost-color-frame-shift-difference}
\end{align}
The second equation follows from \eqref{eq:boost-integrated-source-integral} and describes the relative rotation of the endpoint color frames.
This relative color rotation gives a classical interpretation of the Ward source.
Since $\alpha_n[A^{(0)}]$ depends on both sets of external data, it does not by itself define separate quantum incoming and outgoing boost operators.

\subsection{Single-opposite-chirality cancellation}
\label{app:single-opposite}
For $\epsilon=(+,+,-,-)$, the representative $\sigma=(+,+,+,-)$ corresponds to $\lambda=(+,+,-,+)$.
The incoming legs have equal helicities and the outgoing legs have opposite helicities.
We prove the tree-level cancellation in \eqref{eq:one-minus} using the Ward identity and the conformal representations of these two pairs.

In \eqref{eq:boost-source-pairings}, a nonzero charge $Q$ pairs one incoming leg with one outgoing leg, leaving the other such pair for $X_n$.
Both factors preserve helicity, by \eqref{eq:boost-pair-charge} and \eqref{eq:no-flip}.
The negative-helicity outgoing leg is paired with a positive-helicity incoming leg in either $Q$ or $X_n$, so every term vanishes.
The complete identity \eqref{eq:selection-current-complete-ward}, with the integrated source in \eqref{eq:boost-integrated-source-ward}, therefore gives
\begin{equation}
 W_{\xi_n}^{(0)}\mathcal M_4
 =\frac{g^2}{V_{S^3}}[Q^aX_n^a]_{1234}=0.
 \label{eq:selection-homogeneous-boost}
\end{equation}
This holds for all external mode labels in this sector and for each of the four boosts.

We next use frequency conservation to obtain the Ward identity for cylinder time translations.
On an external wave, $\partial_t A_r^{(0)}=-\ii\omega_r A_r^{(0)}$.
Summing over the four legs gives
\begin{equation}
 W_{\partial_t}^{(0)}\mathcal M_4
 =-\ii K\mathcal M_4=0.
 \label{eq:selection-time-ward}
\end{equation}
The last equality follows from \eqref{eq:frequency-selection}, without translating the integration interval.
These identities act on the full family of external coefficients.
In \eqref{eq:selection-homogeneous-boost}, the nontrivial unshifted configurations have $K=\pm1$ and relate amplitudes whose shifted labels satisfy $K=0$.

Commuting $\partial_t$ with the boost vector field gives
\begin{equation}
 \eta_n=[\partial_t,\xi_n]
 =-\sin t\,n\partial_t+\cos t\,\nabla^in\,\partial_i.
 \label{eq:selection-conformal-partner}
\end{equation}
The compensated free transformations act on Maxwell solutions modulo pure gauge.
Their spatial action in Coulomb gauge is obtained by the transverse projection, which is independent of $t$.
The commutator with $\partial_t$ therefore gives the compensated action of $\eta_n$.
Taking the commutator of the Ward operators in \eqref{eq:selection-homogeneous-boost} and \eqref{eq:selection-time-ward} then yields
\begin{equation}
 W_{\eta_n}^{(0)}\mathcal M_4=0.
 \label{eq:selection-partner-ward}
\end{equation}
The four $\xi_n$, the four $\eta_n$, $\partial_t$ and the six spatial rotations span the conformal algebra $\mathfrak{so}(2,4)$.
The boosts transform as $(1/2,1/2)$ under spatial rotations, so the spin bound in \eqref{eq:no-flip} also excludes a helicity flip in their action on a free mode.
Their frequency shifts $\omega\mapsto\omega\pm1$ preserve its sign since $|\omega|=k\ge2$.
The free conformal action therefore preserves the incoming and outgoing helicity spaces.
Together with rotational covariance, these Ward identities make the amplitude a map that commutes with the conformal action between the incoming and outgoing two-gluon spaces.

We now compare their representations.
Let $D(\Delta;j,j')$ denote a positive-energy irreducible conformal representation with lowest cylinder energy $\Delta$ and rotation spins $(j,j')$.
The one-gluon representations are $\mathscr D_-=D(2;1,0)$ and $\mathscr D_+=D(2;0,1)$.
The tensor products of these free Maxwell representations are~\cite[appendix A, eqs.~(A.2)--(A.4)]{Beccaria:2014doubletons}
\begin{align}
 \mathscr D_-\otimes\mathscr D_-
 &=\bigoplus_{r=0}^{2}D(4;r,0)
   \oplus\bigoplus_{n=1}^{\infty}D(4+n;2+n/2,n/2),
 \label{eq:modules-equal}\\
 \mathscr D_-\otimes\mathscr D_+
 &=\bigoplus_{n=0}^{\infty}D(4+n;1+n/2,1+n/2).
 \label{eq:modules-opposite}
\end{align}
For $\mathscr D_+\otimes\mathscr D_+$, the two rotation spins in \eqref{eq:modules-equal} are exchanged.
Neither equal-helicity product shares an irreducible representation with the opposite-helicity product.
An amplitude that commutes with the conformal action can connect only equivalent irreducible representations, so this block vanishes.
The conformal generators leave color unchanged, and hence both ordered amplitudes in \eqref{eq:one-minus} vanish.
Parity and permutations give the remaining single-opposite-chirality assignments.

\section{Technical details of the channel derivation}
\label{app:channel-details}

This appendix derives the local channel formula \eqref{eq:channel-local-channel} and the tangent-spin coefficients used in section~\ref{sec:channel-derivation}.
We use the conventions of sections~\ref{sec:basics}--\ref{sec:four-point}.

\subsection{Removing the exchange denominators}
\label{app:channel-local-proof}

We evaluate $\mathbb Q_{ij}\mathcal F_{ij|kl}/(\pi g^2)$ as in \eqref{eq:channel-local-channel}.
Applying the pair operator with spectrum \eqref{eq:channel-pair-spectrum} to \eqref{eq:complete-channel} cancels the vector denominator.
For an intermediate vector, write $c_\alpha=\lambda_\alpha k_\alpha$.
Using the coefficients $D_{ij|kl},W_{ij|kl}$ defined in \eqref{eq:channel-channel-coefficients}, the remaining vector numerator is

\begin{equation}
 \begin{aligned}
 &(c_\alpha+h_i+h_j)(c_\alpha+h_k+h_l)
       -(c_\alpha^2-\Omega_{ij}^2)\\
 &\qquad=\left(\sum_rh_r\right)c_\alpha+D_{ij|kl}.
 \end{aligned}
 \label{eq:channel-general-vector-numerator}
\end{equation}
Summing the transverse vector harmonics gives the projector $P_{\rm T}$ acting on $B_{ij}$.
Since $\nabla\cdot B_{ij}=(h_i-h_j)H_{ij}$, its Hodge decomposition is
\begin{equation}
 \langle B_{ij},P_{\rm T}B_{kl}\rangle
 =\langle B_{ij},B_{kl}\rangle
 -(h_i-h_j)(h_k-h_l)\langle H_{ij},G_0H_{kl}\rangle.
 \label{eq:channel-hodge-projection}
\end{equation}
As in section~\ref{sec:propagator}, $G_0$ inverts the negative scalar Laplacian on fields with zero spatial average.
The scalar sum contributes
\begin{equation}
 W_{ij|kl}\langle H_{ij},(1-P_0-\Omega_{ij}^2G_0)H_{kl}\rangle.
 \label{eq:channel-scalar-channel-source}
\end{equation}
Together with the longitudinal term in \eqref{eq:channel-hodge-projection}, its coefficient of $G_0$ is minus the following expression:
\begin{equation}
 \begin{aligned}
 &D_{ij|kl}(h_i-h_j)(h_k-h_l)+\Omega_{ij}^2W_{ij|kl}\\
 &\quad=(h_i^2-h_j^2)(h_k^2-h_l^2)
 +\Omega_{ij}^2(\omega_j-\omega_i)(\omega_l-\omega_k)=0.
 \end{aligned}
 \label{eq:channel-green-cancellation}
\end{equation}
This uses $h_i^2=\omega_i^2$ and $\omega_k+\omega_l=-\Omega_{ij}$, without dividing by $\Omega_{ij}$.
The cancellation uses the transverse projection, Coulomb exchange, and contact contribution together.
The remaining terms give \eqref{eq:channel-local-channel} for general helicities at both zero and nonzero transfer.

\subsection{The tangent-spin coefficients}
\label{app:channel-tangent-coefficients}
\label{sec:channel-local-source}

The local channel contains products of two vector harmonics at the same point on $S^3$.
Each vector has tangent spin one, so their product separates into a scalar, an antisymmetric tensor, and a symmetric traceless tensor.
These have tangent spins $S=0,1,2$, respectively.
We normalize their contractions between the pairs $12$ and $34$ by
\begin{equation}
 \begin{aligned}
 \mathcal U_0&=\tfrac13\langle H_{12},H_{34}\rangle,\\
 \mathcal U_1&=\tfrac12\bigl(\langle H_{13},H_{24}\rangle
                              -\langle H_{14},H_{23}\rangle\bigr),\\
 \mathcal U_2&=\tfrac12\bigl(\langle H_{13},H_{24}\rangle
                              +\langle H_{14},H_{23}\rangle\bigr)
                              -\mathcal U_0 .
 \end{aligned}
 \label{eq:channel-tangent-projections}
\end{equation}
The crossed products in the local source can then be expressed in this basis:
\begin{equation}
 \begin{aligned}
 \langle B_{14},B_{23}\rangle&=2\mathcal U_0-\mathcal U_1-\mathcal U_2,\\
 \langle B_{14},B_{23}\rangle+\langle H_{14},H_{23}\rangle
 &=3\mathcal U_0-2\mathcal U_1.
 \end{aligned}
 \label{eq:channel-crossed-contractions}
\end{equation}
The tangent spin $S$ labels the local tensor contraction.
The spins $J,J'$ instead label the left and right $SU(2)$ representations of the harmonic pair.
Each scalar overlap in \eqref{eq:scalar-overlap} contributes the helicity phase $-\lambda_i\lambda_j$, so all three pairings in \eqref{eq:channel-tangent-projections} carry the factor $\prod_{i=1}^4\lambda_i$.
\begin{equation}
 \begin{aligned}
 \mathcal U_S&=\frac{\cc}{\pi^2}\sum_{JJ'}(\tau_S)_{JJ'}\mathcal T_{JJ'},\\
 (\tau_S)_{JJ'}&=\Bigl(\prod_{i=1}^4\lambda_i\Bigr)\frac{2S+1}{2}
 \sqrt{k_1k_2k_3k_4\prod_i(k_i^2-1)}\sqrt{(2J+1)(2J'+1)}
 \left\{\begin{matrix}j_1&j'_1&1\\j_2&j'_2&1\\J&J'&S\end{matrix}\right\}
 \left\{\begin{matrix}j_3&j'_3&1\\j_4&j'_4&1\\J&J'&S\end{matrix}\right\}.
 \end{aligned}
 \label{eq:channel-tangent-ninej}
\end{equation}
In the first $9j$ symbol, the first two rows couple $(j_1,j'_1)$ and $(j_2,j'_2)$ to the two tangent vectors.
The first two columns couple the left spins to $J$ and the right spins to $J'$.
The last row and column couple these two descriptions to the same tangent spin $S$.
The second $9j$ symbol performs the same recoupling for the pair $34$.

The triangle condition $|J-J'|\le S\le J+J'$ shows which entries are needed.
The scalar coefficient $\tau_0$ is diagonal, $\tau_1$ has at most three bands, and $\tau_2$ has at most five.
All row and column triangle conditions, including $J+J'+S\in\mathbb Z$, are imposed when evaluating \eqref{eq:channel-tangent-ninej}.
Forbidden entries are set to zero.

For common helicity, the direct channel and the combination $M=3\tau_0-2\tau_1$ require only $S=0,1$.
Evaluating \eqref{eq:channel-tangent-ninej} gives $(\tau_0)_{JJ}=D_J/6$ and the vector overlaps used in \eqref{eq:channel-common-direct-bands} and \eqref{eq:channel-combined-array}.
The scalar identity \eqref{eq:channel-scalar-intertwiner-proof} then determines the curl contraction from the same combination.


\begin{thebibliography}{99}
\bibitem{Dixmier:1961fbm}
J.~Dixmier,
\emph{Repr{\'e}sentations int{\'e}grables du groupe de De Sitter},
Bull. Soc. Math. Fr. \textbf{89} (1961) 9--41,
\href{https://doi.org/10.24033/bsmf.1558}{doi:10.24033/bsmf.1558}.

\bibitem{RiosFukelman:2023klo}
A.~Rios Fukelman, M.~Semp\'e and G.~A.~Silva,
\emph{Notes on gauge fields and discrete series representations in
de Sitter spacetimes}, JHEP \textbf{01} (2024) 011,
\href{https://doi.org/10.1007/JHEP01(2024)011}{doi:10.1007/JHEP01(2024)011},
\href{https://arxiv.org/abs/2310.14955}{arXiv:2310.14955 [hep-th]}.

\bibitem{Lindsay:2025chz}
A.~Lindsay and T.~R.~Taylor,
\emph{Symmetries of de Sitter particles and amplitudes},
JHEP \textbf{04} (2026) 064,
\href{https://doi.org/10.1007/JHEP04(2026)064}{doi:10.1007/JHEP04(2026)064},
\href{https://arxiv.org/abs/2512.13781}{arXiv:2512.13781 [hep-th]}.

\bibitem{Penedones:2023Hilbert}
J.~Penedones, K.~Salehi Vaziri and Z.~Sun,
\emph{Hilbert space of quantum field theory in de Sitter spacetime},
Phys. Rev. D \textbf{111} (2025) 045001,
\href{https://doi.org/10.1103/PhysRevD.111.045001}{doi:10.1103/PhysRevD.111.045001},
\href{https://arxiv.org/abs/2301.04146}{arXiv:2301.04146 [hep-th]}.

\bibitem{Taylor:2024vdc}
T.~R.~Taylor and B.~Zhu,
\emph{Scattering of quantum particles in global de Sitter spacetime I:
The formalism}, Nucl. Phys. B \textbf{1018} (2025) 116999,
\href{https://doi.org/10.1016/j.nuclphysb.2025.116999}
{doi:10.1016/j.nuclphysb.2025.116999},
\href{https://arxiv.org/abs/2411.02504}{arXiv:2411.02504 [hep-th]}.

\bibitem{Taylor:2025deepIR}
T.~R.~Taylor and B.~Zhu,
\emph{Scattering of quantum particles in global de Sitter spacetime II: Scalars in deep infrared},
Nucl. Phys. B \textbf{1022} (2026) 117265,
\href{https://doi.org/10.1016/j.nuclphysb.2025.117265}{doi:10.1016/j.nuclphysb.2025.117265},
\href{https://arxiv.org/abs/2509.25407}{arXiv:2509.25407 [hep-th]}.

\bibitem{Taylor:2026ase}
T.~R.~Taylor and B.~Zhu,
\emph{Three-Gluon Scattering Amplitude in de Sitter Spacetime}, JHEP \textbf{10} (2026) 008,
\href{https://doi.org/10.1007/JHEP10(2026)008}{doi:10.1007/JHEP10(2026)008},
\href{https://arxiv.org/abs/2604.24844}{arXiv:2604.24844 [hep-th]}.

\bibitem{Taylor:2017sph}
T.~R.~Taylor,
\emph{A Course in Amplitudes},
Phys. Rept. \textbf{691} (2017) 1--37,
\href{https://doi.org/10.1016/j.physrep.2017.05.002}{doi:10.1016/j.physrep.2017.05.002},
\href{https://arxiv.org/abs/1703.05670}{arXiv:1703.05670 [hep-th]}.

\bibitem{Dolan:2003hv}
F.~A.~Dolan and H.~Osborn,
\emph{Conformal partial waves and the operator product expansion},
Nucl. Phys. B \textbf{678} (2004) 491--507,
\href{https://doi.org/10.1016/j.nuclphysb.2003.11.016}{doi:10.1016/j.nuclphysb.2003.11.016},
\href{https://arxiv.org/abs/hep-th/0309180}{arXiv:hep-th/0309180}.

\bibitem{Lehoucq:2002E}
R.~Lehoucq, J.-P.~Uzan and J.~Weeks,
\emph{Eigenmodes of lens and prism spaces},
Kodai Math. J. \textbf{26} (2003) 119--136,
\href{https://doi.org/10.2996/kmj/1050496653}{doi:10.2996/kmj/1050496653},
\href{https://arxiv.org/abs/math/0202072}{arXiv:math/0202072}.



\bibitem{DelDuca:1999rs}
V.~Del Duca, L.~J.~Dixon and F.~Maltoni,
\emph{New color decompositions for gauge amplitudes at tree and loop level},
Nucl. Phys. B \textbf{571} (2000) 51--70,
\href{https://doi.org/10.1016/S0550-3213(99)00809-3}
{doi:10.1016/S0550-3213(99)00809-3},
\href{https://arxiv.org/abs/hep-ph/9910563}{arXiv:hep-ph/9910563}.


\bibitem{Parke:1986gb}
S.~J.~Parke and T.~R.~Taylor,
\emph{Amplitude for $n$-Gluon Scattering},
Phys. Rev. Lett. \textbf{56} (1986) 2459,
\href{https://doi.org/10.1103/PhysRevLett.56.2459}{doi:10.1103/PhysRevLett.56.2459}.

\bibitem{Varshalovich:1988}
D.~A.~Varshalovich, A.~N.~Moskalev and V.~K.~Khersonskii,
\emph{Quantum Theory of Angular Momentum},
World Scientific, Singapore (1988),
\href{https://doi.org/10.1142/0270}{doi:10.1142/0270}.

\bibitem{NIST:DLMF}
\emph{NIST Digital Library of Mathematical Functions},
\href{https://dlmf.nist.gov/18.3}{section 18.3},
\href{https://dlmf.nist.gov/18.5#ii}{section 18.5(ii)}, and
\href{https://dlmf.nist.gov/5.12.E1}{Eq.~5.12.1},
\url{https://dlmf.nist.gov/}.

\bibitem{Kleiss:1988ne}
R.~Kleiss and H.~Kuijf,
\emph{Multigluon cross sections and 5-jet production at hadron colliders},
Nucl. Phys. B \textbf{312} (1989) 616--644,
\href{https://doi.org/10.1016/0550-3213(89)90574-9}
{doi:10.1016/0550-3213(89)90574-9}.

\bibitem{Bern:2008qj}
Z.~Bern, J.~J.~M.~Carrasco and H.~Johansson,
\emph{New relations for gauge-theory amplitudes},
Phys. Rev. D \textbf{78} (2008) 085011,
\href{https://doi.org/10.1103/PhysRevD.78.085011}{doi:10.1103/PhysRevD.78.085011},
\href{https://arxiv.org/abs/0805.3993}{arXiv:0805.3993 [hep-ph]}.

\bibitem{Edmonds:1955}
A.~R.~Edmonds,
\emph{Angular Momentum in Quantum Mechanics},
CERN 55-26, Geneva (1955),
\href{https://doi.org/10.5170/CERN-1955-026}{doi:10.5170/CERN-1955-026}.

\bibitem{Ponzano:1968}
G.~Ponzano and T.~Regge,
\emph{Semiclassical limit of Racah coefficients},
in \emph{Spectroscopic and Group Theoretical Methods in Physics: Racah Memorial Volume},
edited by F.~Bloch et al., North-Holland, Amsterdam (1968),
\href{https://faculty.bard.edu/hhaggard/qgsummer/resources/PonzanoReggeSemiclassicalLimitRacahCoefficients.pdf}{pp.~1--58}.

\bibitem{Flude:1998}
J.~P.~M.~Flude,
\emph{The Edmonds asymptotic formulas for the $3j$ and $6j$ symbols},
J. Math. Phys. \textbf{39} (1998) 3906--3915,
\href{https://doi.org/10.1063/1.532474}{doi:10.1063/1.532474},
\href{https://arxiv.org/abs/physics/9710037}{arXiv:physics/9710037 [math-ph]}.

\bibitem{Bloch:1937pw}
F.~Bloch and A.~Nordsieck,
\emph{Note on the Radiation Field of the Electron},
Phys. Rev. \textbf{52} (1937) 54--59,
\href{https://doi.org/10.1103/PhysRev.52.54}{doi:10.1103/PhysRev.52.54}.

\bibitem{Kulish:1970ut}
P.~P.~Kulish and L.~D.~Faddeev,
\emph{Asymptotic conditions and infrared divergences in quantum electrodynamics},
Theor. Math. Phys. \textbf{4} (1970) 745--757,
\href{https://doi.org/10.1007/BF01066485}{doi:10.1007/BF01066485}.

\bibitem{Strominger:2017zoo}
A.~Strominger,
\emph{Lectures on the Infrared Structure of Gravity and Gauge Theory},
Princeton University Press (2018),
\href{https://arxiv.org/abs/1703.05448}{arXiv:1703.05448 [hep-th]}.

\bibitem{Donnay:2023mrd}
L.~Donnay,
\emph{Celestial holography: An asymptotic symmetry perspective},
Phys. Rept. \textbf{1073} (2024) 1--41,
\href{https://doi.org/10.1016/j.physrep.2024.04.003}{doi:10.1016/j.physrep.2024.04.003},
\href{https://arxiv.org/abs/2310.12922}{arXiv:2310.12922 [hep-th]}.

\bibitem{Pasterski:2021raf}
S.~Pasterski, M.~Pate and A.-M.~Raclariu,
\emph{Celestial Holography},
Snowmass 2021 white paper (2021),
\href{https://arxiv.org/abs/2111.11392}{arXiv:2111.11392 [hep-th]}.

\bibitem{Zhu:2026ofh}
B.~Zhu,
\emph{Topics in Celestial holography: A bottom-up perspective},
Phys. Rept. \textbf{1200} (2026) 1--46,
\href{https://doi.org/10.1016/j.physrep.2026.08.001}{doi:10.1016/j.physrep.2026.08.001},
\href{https://arxiv.org/abs/2606.24285}{arXiv:2606.24285 [hep-th]}.

\bibitem{BenAchour:2015aah}
J.~Ben Achour, E.~Huguet, J.~Queva and J.~Renaud,
\emph{Explicit vector spherical harmonics on the 3-sphere},
J. Math. Phys. \textbf{57} (2016) 023504,
\href{https://doi.org/10.1063/1.4940134}{doi:10.1063/1.4940134},
\href{https://arxiv.org/abs/1505.03426}{arXiv:1505.03426 [math-ph]}.


\bibitem{Beccaria:2014doubletons}
M.~Beccaria and A.~A.~Tseytlin,
\emph{Higher spins in AdS$_5$ at one loop: vacuum energy, boundary
conformal anomalies and AdS/CFT}, JHEP \textbf{11} (2014) 114,
\href{https://doi.org/10.1007/JHEP11(2014)114}{doi:10.1007/JHEP11(2014)114},
\href{https://arxiv.org/abs/1410.3273}{arXiv:1410.3273 [hep-th]}.


\end{thebibliography}
\end{document}